\documentclass{aa}  
\usepackage{multirow}
\usepackage{graphicx}
\usepackage{xcolor}  
\usepackage{comment}
\usepackage{hyperref}
\usepackage{orcidlink}

\usepackage[normalem]{ulem}
\usepackage{txfonts}
\usepackage[]{hyperref}
\usepackage{natbib}
\bibpunct{(}{)}{;}{a}{}{,} 
\usepackage{graphicx}
\usepackage{sidecap}
\usepackage{amssymb,stackengine,graphicx,scalerel}

\usepackage{booktabs, array, makecell, threeparttable}
\begin{document}

   \title{The VLA Study at High Angular Resolution of Disc Substructures}

   \subtitle{V-SHARDS II. Characterizing the dust content in the rings of GM Aur.}

\author{
  Elena M. Viscardi\inst{1}\corrauth{Elena.Viscardi@eso.org} 
  \and Enrique Mac\'{\i}as\inst{1}
  \and Carlos Carrasco-González\inst{2}
  \and Sean Andrews\inst{3}
  \and Guillem Anglada\inst{4}
  \and Xue-Ning Bai\inst{5,6}
  \and Til Birnstiel\inst{7,8}
  \and John Carpenter\inst{9}
  \and Claire J. Chandler\inst{10}
  \and Catherine Espaillat\inst{11}
  \and Mario Flock\inst{12}
  \and Thomas K. Henning\inst{12}
  \and Jane Huang\inst{13}
  \and Andrea Isella\inst{14,15}
  \and Haochang Jiang\inst{12}
  \and Mayra Osorio\inst{4}
  \and Laura M. Pérez\inst{16}
  \and Christophe Pinte\inst{17,18}
  \and Álvaro Ribas\inst{19}
  \and Luca Ricci\inst{20}
  \and Aníbal Sierra\inst{21}
  \and David J. Wilner\inst{3}
  \and Zhaohuan Zhu\inst{22,23}
}

\institute{
  European Southern Observatory (ESO), Karl-Schwarzschild-Str. 2, Garching bei München, Germany. 
  \and
  Instituto de Radioastronomía y Astrofísica, Universidad Nacional Autónoma de México, Apartado Postal 3-72, Morelia 58090, Michoacán, México
  \and
  Center for Astrophysics | Harvard \& Smithsonian, 60 Garden Street, Cambridge, MA 02138, USA
  \and
  Instituto de Astrofísica de Andalucía, CSIC, Glorieta de la Astronomía s/n, E-18008 Granada, Spain
  \and
  Institute for Advanced Study, Tsinghua University, Beijing 100084, China
  \and
  Department of Astronomy, Tsinghua University, Beijing 100084, China
  \and
  Ludwig-Maximilians-Universität München, Universitäts-Sternwarte, Scheinerstr. 1, 81679 München, Germany
  \and
  Exzellenzcluster ORIGINS, Boltzmannstr. 2, 85748 Garching, Germany
  \and
  Joint ALMA Observatory, Avenida Alonso de Córdova 3107, Vitacura, Santiago, Chile
  \and
  National Radio Astronomy Observatory, PO Box O, Socorro, NM 87801, USA
  \and
  Department of Astronomy, Boston University, 725 Commonwealth Avenue, Boston, MA 02215, USA
  \and
  Max-Planck-Institut für Astronomie (MPIA), Königstuhl 17, D-69117 Heidelberg, Germany
  \and
  Department of Astronomy, Columbia University, 538 W. 120th Street, Pupin Hall, New York, NY, USA
  \and
  Department of Physics and Astronomy, Rice University, 6100 Main St, Houston, TX 77005, USA
  \and
  Rice Space Institute, Rice University, 6100 Main St, Houston, TX 77005, USA
  \and
  Departamento de Astronomía, Universidad de Chile, Camino El Observatorio 1515, Las Condes, Santiago, Chile
  \and
  School of Physics and Astronomy, Monash University, Clayton VIC 3800, Australia
  \and
  Univ. Grenoble Alpes, CNRS, IPAG, 38000 Grenoble, France
  \and
  Astronomy Unit, Department of Physics and Astronomy, Queen Mary University of London, Mile End Road, London E1 4NS, UK
  \and
  Julius-Maximilians-Universität Würzburg, Fakultät für Physik und Astronomie, Institut für Theoretische Physik und Astrophysik, Lehrstuhl für Astronomie, Emil-Fischer-Str. 31, D-97074 Würzburg, Germany
  \and
  Universidad Nacional Autónoma de México, Instituto de Astronomía, A.P. 70-264, 04510 Ciudad de México, México
  \and
  Nevada Center for Astrophysics, University of Nevada, Las Vegas, 4505 South Maryland Parkway, Las Vegas, NV 89154, USA
  \and
  Department of Physics and Astronomy, University of Nevada, Las Vegas, 4505 South Maryland Parkway, Las Vegas, NV 89154, USA
} 

   \date{Received 1 September 2026 / Accepted 15 December 2026}

 \abstract{Characterizing the dust content of protoplanetary disks is key to understanding the beginning stages of planet formation.}
{We characterize the dust properties in the first (B40) and second (B84) rings of the transitional disk around GM Aur by modeling previously reported ALMA and new high-resolution VLA Ka (9.1 mm) observations.}
{We inferred the radial variations in dust properties by modeling ALMA Band 6, 4, and VLA Ka observations, convolved at a common resolution of 70 mas. To better constrain the results, we incorporated informed priors from a lower-resolution (0.22") dataset including Band 3 and 7 observations. We explored refractory organics ("DSHARP") and simple amorphous carbons ("Zubko") across a porosity grid (0\%, 30\%, 50\%, 70\%, 90\%).}
{The VLA Ka data resolve B40 and B84, as well as compact free-free emission at the star position. GM Aur’s multi-wavelength observations are equally well reproduced by compact "DSHARP" and 90\% porous "Zubko" grains. The two mixtures yield different optical properties, particularly at 9 mm, where "DSHARP" 0\% predicts optical depths $\sim 1$ in B40. We measure grain sizes in the 1-10 cm range for both B40 and B84. Within individual rings, we observe uniform grain sizes, suggesting that fragmentation or bouncing, rather than radial drift, acts as the primary growth barrier in GM Aur. The "Zubko" 90\% model yields dust masses $\sim 67\,M_\oplus$ in B40 and $\sim43\,M_\oplus$ in B84. The compact "DSHARP" model yields $\sim173\,M_\oplus$ and $\sim126\,M_\oplus$, respectively. }
{}
\keywords{Protoplanetary disks – Planets and satellites: formation – Radiative transfer – Dust analysis - Interferometry \vspace{-0.3cm}
               }
            
   \maketitle
%

\section{Introduction}
To build planets, dust in protoplanetary disks must grow from sub-micrometer grains into kilometer-sized planetesimals. This process is impeded by several physical barriers. As aggregates grow, the increase in relative velocities shifts collisional outcomes from sticking to bouncing, erosion, or fragmentation \citep{blum1993experimental, 2007OrmelCuzzi,dullemond2005dust, 2008Blum, Birnstiel2010, 2024Birnstiel}. Concurrently, aerodynamic drag from the surrounding gas induces rapid inward migration with timescales that are apparently inconsistent with planet formation \citep{whipple,weidenschilling1977aerodynamics, Brauer2008,2012Birnstiel,Testi2014}. Yet, planets do form. 

This paradox is resolved by the ubiquitous detection of rings \citep{andrews2018disk, andrews2020observations} and crescents (\citealt{2018Isella}; \citealt{2018PerezL}) in high-resolution Atacama Large Millimeter/submillimeter Array (ALMA) observations of disks. Many of these substructures are interpreted as dust accumulations, caused by local gas pressure maxima which halt or slow down inward-drifting particles  (\citealt{pinilla2012ring}; \citealt{Dullemond_2018}; \citealt{2020Rosotti}; \citealt{2023Doi}; \citealt{2025bSierra}). These localized overdensities might reach the critical dust-to-gas ratios needed to trigger the streaming instability \citep{youdin2005streaming, Johansen_2007} or gravitational instability \citep{1973GI, youdin2002planetesimal}, thereby bypassing collisional growth barriers and enabling rapid planetesimal formation.

Characterizing the dust content within these substructures is therefore essential for investigating the initial stages of planet formation. In particular, by measuring the maximum grain size ($a_\mathrm{max}$), we can estimate how far grain growth has progressed and which mechanisms are hindering further growth (e.g., \citealt{2024Jiang}). The dust surface density ($\Sigma_\mathrm{dust}$) maps prime sites for planetesimal formation and reflects the overall solid budget available.

Both properties can be inferred by modeling the disk continuum emission at multiple wavelengths. Thermal disk dust emission depends on temperature and, in optically thin regions, reflects the dust surface density and the maximum grain size dominating the emission via the frequency dependence of the dust opacity (see Sect. \ref{ssec:radiative}). Simultaneous modeling of multi-frequency observations yields robust estimates of $a_\mathrm{max}$ and $\Sigma_\mathrm{dust}$ provided two conditions are met: (i) spatial resolution is high enough to resolve substructures ($\lesssim$ 0.1"), and (ii) optically thin observations are included \citep{Viscardi2025}. Because the high dust densities within substructures typically render them optically thick at short millimeter wavelengths, satisfying the second condition generally requires high-resolution centimeter observations with facilities like the Jansky Very Large Array (VLA; e.g., \citealt{carrasco2019radial}; \citealt{macias2021characterizing}; \citealt{delussu2024population}; \citealt{2025Ueda}; \citealt{2025zagaria}; \citealt{2026Yangfan}).

The few bright disks for which these requirements are met all show evidence of dust accumulations within substructures and maximum grain sizes reaching the millimeter/centimeter range \citep{carrasco2019radial, guidi2022distribution, 2025zagaria, 2025Ueda, 2026Yangfan}. However, the precise values measured for $\Sigma_\mathrm{dust}$ and $a_\mathrm{max}$ depend strongly on the assumed dust composition and porosity. By exploring different dust mixtures, recent studies suggest that more absorptive materials and non-zero porosity might better reproduce the multi-frequency continuum data \citep{2025zagaria, 2025Ueda, 2026Yangfan}.

Porous dust grains also help reconcile the $a_\mathrm{max}$ inferred from multi-wavelength analysis and ALMA polarization observations, which have traditionally yielded smaller dust sizes ($\sim  100\, \mu$m) under the assumption of compact grains (\citealt{kataoka2016submillimeter, kataoka2017evidence, stephens2017alma, stephens2023aligned}). Contrary to compact grains, porous aggregates exhibit a significantly broader scattering peak across grain sizes, enabling even millimeter- or centimeter-sized particles to produce the observed self-scattering polarization signal at (sub-)millimeter ALMA wavelengths \citep{zhang2023porous}. Observations of polarized scattered light at IR wavelengths have revealed that small micron-sized particles on disk surfaces can have several degrees of porosity \citep{ginski_2023}. Moreover, detailed analysis of polarization properties in the mm-cm wavelength range strongly suggests that the larger particles in the mid-plane also exhibit moderate porosity \citep{lin2024panchromatic}. 

\begin{figure*}[h!]
  \centering
  \includegraphics[width=1.0\textwidth]{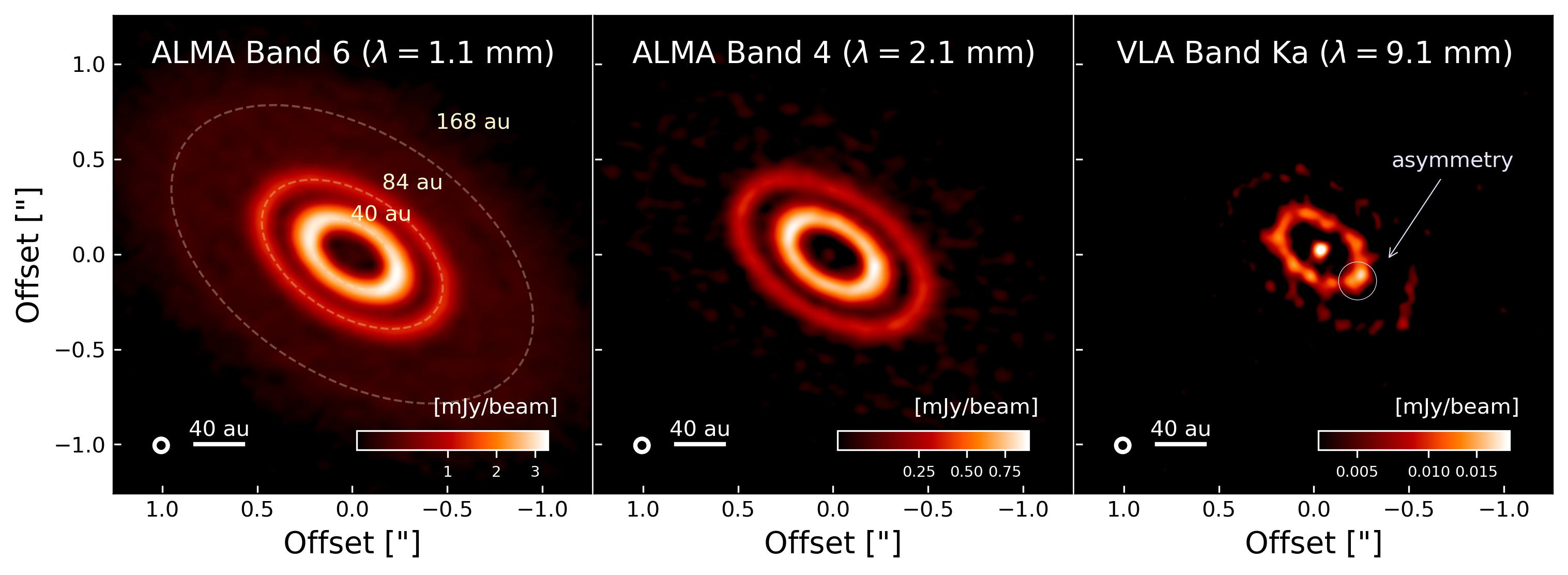}
  \caption{Cleaned images of the continuum emission of GM Aur at ALMA Band 6 (1.1 mm; left) and 4 (2.1 mm; center), from \citet{huang2020multifrequency}, and at VLA Band Ka (9.1 mm; right), from Mac\'{\i}as et al. (in prep). All the images have been smoothed to a resolution of 70 mas x 70 mas. We employed a power-law normalization for the color scale to better display the faint outer disk emission. }
    \label{fig:obs}
\end{figure*}

In this study, we characterize the dust content of the disk around GM Aur, a K6 star located at a distance of 158.1 $\pm$ 1.2 pc \citep{2023AGaiaDR3}, hosting a massive ($\sim$~0.12 M$_\odot$; \citealt{Martire_2024})substructuredd transitional disk. In high-resolution ALMA observations, the disk shows a large ($\sim$~35 au) cavity, consistent with clearing by one or more giant planets (\citealt{marsh1992evidence}), and at least three dust rings, located at $\sim$ 40 au (B40, "B" for bright), 84 au (B84), and 168 au (B168; \citealt{huang2020multifrequency}). The third ring is faint and detected only in high-frequency data (Fig. \ref{fig:obs}). Analyses of the gas pressure profile of GM Aur, as traced by $^{12}$CO, $^{13}$CO, and C$^{18}$O gas emission, have shown that B84 is co-located with a strong pressure bump \citep{2023Izquierdo}.

GM Aur has been recently observed at VLA wavelengths as part of the VLA Study at High Angular Resolution of Disc Substructures (V-SHARDS) Large Program (Mac\'{\i}as et al., in prep.). Combined with high-resolution archival ALMA observations at 1.1 mm (Band 6) and 2.1 mm (Band 4; \citealt{huang2020multifrequency}), these datasets provide the highest quality and angular resolution (70 mas) ever obtained across a broad wavelength range for a Class II disk. Here, we model these observations to characterize the dust population in the rings of GM Aur. Particularly, we measure the dust temperature ($T_\mathrm{dust}$), surface density ($\Sigma_\mathrm{dust}$), maximum grain size ($a_\mathrm{max}$) and power law of the grain size distribution ($q$; Eq. \ref{eq:inu}). To reduce degeneracies between parameters, we make use of lower-resolution ALMA archival observations with a broader wavelength coverage through a "double-resolution" technique, which uses information from a lower-resolution modeling as informative priors in higher-resolution analyses \citep{Viscardi2025, 2025zagaria}.

This paper is organized as follows. In Sec. \ref{sec:data} we introduce the ALMA archival datasets and the new VLA observations of GM Aur. We discuss their multi-wavelength morphology and GM Aur's spectral properties. In Sec. \ref{sec:multiwave} we introduce the methodology behind the multi-wavelength analysis and the "double-resolution" technique. In Sec. \ref{sec:results} we present the dust properties inferred from our datasets in the first (B40) and second (B84) rings of GM Aur. We also comment on how our choice of dust mixture affects the results. Finally, in Sec. \ref{sec:discussion} we comment on the dust reservoir and the progress of grain growth in GM Aur's ring. We draw our conclusions in Sec. \ref{sec:conclusions}.

\section{Multi-wavelength observations of GM Aur}
\label{sec:data}

To infer the dust properties of GM Aur, we modeled the radial intensity profile of our new 9.1 mm VLA observations, presented in Mac\'{\i}as et al. (in prep), together with the ALMA Band 6 (1.1 mm) and Band 4 (2.1 mm) data published in \citet{huang2020multifrequency}. These are the only archival observations of GM Aur with a resolution comparable to our new VLA data ($< 0.1$"). Since our model depends on four parameters, we make use of lower-resolution ALMA archival observations at the additional wavelengths of 0.82 mm, 1.4 mm, and 2.7 mm to derive informative priors and reduce degeneracies between dust properties. We describe the lower-resolution archival observations in Appendix \ref{app:low_res_data}.

\subsection{Observations and Calibration}
GM Aur's 9.1 mm data have been observed by the VLA in Ka Band as part of projects 20A-211 and 20B-062 (P.I.: Mac\'{\i}as). As part of project 20A-211, observations in configuration B, with a maximum baseline of 11.1 km, were obtained from July to September 2020, for a total on-source integration time of 7~h 32~m. Additional A-configuration observations, with a maximum baseline of 36.4 km, were obtained from December 2020 to September 2023, for a total on-source integration time of 23~h 55~m. Both datasets were calibrated using the standard NRAO calibration pipeline. The two datasets were then aligned, combined, and self-calibrated. The combined A- and B-configuration dataset recovers a disk-integrated flux of 0.68 $\pm$ 0.02 mJy within a 5.3" maximum recoverable scale (MRS), consistent with the total 9.1 mm flux measured with more compact arrays (e.g., VLA D configuration, MRS $\approx$ 44"; \citealt{Painter}), suggesting that no significant flux is resolved out in our observations. The full details about the data calibration and self-calibration are presented in Mac\'{\i}as et al. (in prep). Details on the observation and (self-)calibration of the ALMA Band 6 and 4 data can be found in \citet{huang2020multifrequency}.

\subsection{Imaging}
We imaged the 1.1, 2.1, and 9.1 mm observations to a common spatial resolution of 70 mas × 70 mas, which allows us to radially resolve the substructures at 9 mm with sufficient sensitivity to detect the B84 ring. Image reconstruction was performed using the task \texttt{tclean} of \texttt{CASA} v.6.5.4.9.

For the ALMA images, we adopted the \texttt{multiscale} deconvolver since their relative frequency coverage is small enough to not expect great changes in the intensity across the spectral windows. In contrast, we employed the multi-term multi-frequency synthesis algorithm for the VLA data (\texttt{mtmfs}; \citet{Rau2011}), assuming that the frequency dependence of the emission can be described by a first-order Taylor expansion (i.e., \texttt{nterms} = 2). All images were cleaned within an elliptical mask with orientation and aspect ratio matched to the continuum emission. We performed multiscale cleaning using scale sizes of 0, 1, 3, and 5 times the synthesized beam.

To approach a common resolution of 70 mas × 70 mas, we adopted \texttt{Briggs} weighting with robust parameters of 0.5 for the Band 6 and Ka observations and 0 for the Band 4 observations. Since the ALMA synthesized beams were significantly elongated along the North-South direction, we also applied a \emph{uv-taper} during the cleaning process to circularize the beam and approach the target resolution. Specifically, for Band 6 we applied a uv-taper of 15000 k$\lambda$ × 2700 k$\lambda$ (P.A. = 0 deg), which circularized the beam from 45 mas × 25 mas (axis ratio 1.8) to 69 mas × 53 mas (axis ratio 1.3). For Band 4, we adopted a uv-taper of 27000 k$\lambda$ × 1500 k$\lambda$ (P.A. = 0 deg), modifying the beam from 57 mas × 34 mas (axis ratio 1.7) to 69 mas × 64 mas (axis ratio 1.0). No uv-taper was applied to the VLA data, as the beam axis ratio was 1.3. Finally, we smoothed the images to the chosen common resolution using the \texttt{imsmooth} task of \texttt{CASA}. The peak intensity and root-mean-square (rms) noise level of the cleaned images after smoothing are reported in Table \ref{tab:highres_observations}; the disk-integrated fluxes are listed in Table \ref{tab:observations}.

\begin{table}
\caption{High-resolution (sub-)millimeter observations of GM Aur. \label{tab:highres_observations}} 
\centering
\begin{tabular}{cccc}
Band &  Freq./ Wave.  & Peak $I_\nu$  & Rms Noise \\
& [GHz/mm] & [$\mu$Jy/beam]\tablefootmark{b} &  [$\mu$Jy/beam]\tablefootmark{b}\\
\hline
ALMA 6\tablefootmark{a}     &  260  /  1.1   &922.6      &  11  \\
ALMA 4\tablefootmark{a} & 145  /  2.1 & 334.7 & 12 \\
VLA Ka & 33  /  9.1 &23.9 & 1 
\end{tabular}
\tablefoot{
\tablefoottext{a}{Project code: 2017.1.01151.S + 2018.1.01230.S \citep{huang2020multifrequency}.}  \tablefoottext{b}{With beam = 70 mas x 70 mas, 0 deg.}
}
\end{table}

\subsection{Multi-wavelength morphology}
\label{ssec:multidata}
Fig. \ref{fig:obs} shows the gallery of smoothed, cleaned images of the continuum emission of GM Aur at wavelengths 1.1 mm, 2.1 mm, and 9.1 mm. All three images exhibit similar morphology, characterized by two bright narrow rings located at $\sim$40 au and $\sim$84 au \citep{huang2020multifrequency}. At 1.1 mm, we also detect faint diffuse emission beyond $\sim$100 au until $\sim$ 270 au, along with a weak third ring at $\sim$168 au. In our 9.1 mm cleaned image (right panel of Fig. \ref{fig:obs}), B84 is noise-dominated. However, our chosen imaging sensitivity still yields a signal-to-noise ratio greater than 5 in the 9.1 mm radial intensity profile (Fig. \ref{fig:intensity}). While higher sensitivity could be achieved, it would come at the cost of reduced spatial resolution. As demonstrated by \citet{Viscardi2025}, beam smearing can significantly affect the inferred dust properties; therefore, we prioritize spatial resolution in our imaging procedure.

Beyond the overall ring morphology, two additional features are relevant for the construction of the radial intensity profiles. First, \citet{huang2020multifrequency} report a modest azimuthal asymmetry in the 40 au ring close to the major axis position angle in the South-West part of the disk, with a brightness enhancement of 8\% at 1.1 mm, which was not observed at 2.1 mm. At 9 mm, the South-West side of the ring exhibits a $\sim$18\% ($\sim$ 3.5 sigma) increase in brightness compared to the average ring intensity. This feature is further discussed in Mac\'{\i}as et al. (in prep.). In Sec. \ref{ssec:radial} we outline how we accounted for this asymmetry when constructing the radial profiles, and in Appendix \ref{app:asym} we evaluate its influence on the inferred dust properties.

Secondly, the images in Fig. \ref{fig:obs} reveal compact emission co-located with the protostar that, contrary to the dust thermal emission, becomes more prominent relative to the ring emission at longer wavelengths. This behavior indicates the presence of non-dust emission at centimeter wavelengths. In the following, we discuss how additional non-dust emission influences our analysis.

\subsection{Contamination from ionized gas emission} 
\label{ssec:contamination}

At centimeter wavelengths, several thermal and non-thermal mechanisms can contribute to the radio emission of a disk. Besides dust thermal emission, thermal bremsstrahlung (free–free) can originate from ionized gas close to the star, including circumstellar plasma or collimated jets and outflows, as well as from a bound disk atmosphere heated by extreme ultraviolet (EUV) or X-ray irradiation. Non-thermal gyromagnetic emission, produced by electrons interacting with stellar magnetic fields, may also contribute to the radio emission of T Tauri stars (e.g., \citealt{2002Gudel}; \citealt{2012Pascucci}).

Recent modeling of GM Aur’s spectrum, densely sampled between 4 and 360 GHz, reveals a 22\% non-dust excess in the 9 mm flux that is consistent with free–free emission \citep{Painter}. The high angular resolution of our VLA observations allows us to spatially resolve and isolate a compact ($\lesssim$15 au) source coincident with the stellar position.
The spectral index of this compact source is consistent with thermal free--free emission (Viscardi et al., in prep.), confirming that ionized gas contributes to the centimeter emission of the system. However, its 9 mm flux (0.032 $\pm$ 0.002 mJy) contributes less than 5\% to the total flux.

This discrepancy strongly suggests the presence of an additional, spatially extended free--free component, consistent with earlier predictions from 3 cm observations of GM Aur \citep{macias2016imaging}.
A detailed investigation of this extended emission will be presented in a forthcoming publication of the V-SHARDS series (Viscardi et al. in prep). Here, we simply note that no emission above 3 sigma is detected within the cavity at 9 mm. Assuming, conservatively, that the free--free component has a uniform surface-brightness distribution, it would need to extend to radii of $\sim120$ au to remain below the noise level of our observations while simultaneously accounting for the missing free--free flux inferred from the SED. Under this scenario, its contribution to the bright dust ring at 9 mm is negligible within the combined uncertainties from the image rms and the absolute flux calibration.

\subsection{Radial profiles } 
\label{ssec:radial}
 We obtained azimuthally averaged radial intensity profiles of the multi-wavelength observations by deprojecting the continuum images in Fig. \ref{fig:obs}, assuming a position and inclination angle of 57.17$^\circ$ and 53.21$^\circ$ \citep{huang2020multifrequency}. 
 To preserve high angular resolution, we averaged only the pixels within 20$^\circ$ of the major axis. Along the minor axis, inclination compresses physical features, making them smaller relative to the beam size.

 We further restricted the analysis to the North–East side of the disk so that our results are not biased by the intensity excess coming from the asymmetry in the 40 au ring (Fig. \ref{fig:intensity}). In Appendix \ref{app:asym}, we show that restricting the averaging to within 20$^\circ$ improves the effective resolution of the radial profiles compared to using the full azimuthal range. We also demonstrate that the results of our multi-wavelength analysis remain consistent whether or not the asymmetric region is included, despite the different inferred radial profiles.

 After applying the masking, we computed the profiles by averaging the pixel intensities within concentric annular bins of 1/3 of the beam size. The statistical uncertainty of the radial profiles in each annulus, $\overline{\sigma_\mathrm{Annulus}}(r)$, was computed as the standard deviation within the annulus ($\sigma_\mathrm{Annulus}(r)$) divided by the square root of the number of independent beams ($N_\mathrm{Beams}$): 

\begin{equation}
\overline{\sigma_\mathrm{Annulus}}(r) = \frac{\sigma_\mathrm{Annulus} (r)}{\sqrt{N_\mathrm{Beams}}} = \frac{\sigma_\mathrm{Annulus} (r)}{\sqrt{A_\mathrm{Annulus}/A_\mathrm{Beam}}}.
\end{equation}

In the previous equation, we defined $N_\mathrm{Beams}$ as the ratio between the areas of the annulus ($A_\mathrm{Annulus}$) and the beam ($A_\mathrm{Beam}$). We note that this choice yields conservative uncertainty estimates when employing radial bins narrower than the beam size, as in our case.

To account for the systematic uncertainty associated with the absolute flux calibration, we added a calibration term in quadrature. The total uncertainty at each frequency is therefore
\begin{equation}
\label{eq:uncert}
\sigma^2_{\mathrm{tot}}(r) = \overline{\sigma_\mathrm{Annulus}}^2(r) + \bigl(\delta \, I(r) \bigr)^2,
\end{equation}
where $I(r)$ is the radial intensity profile and $\delta$ is the fractional flux calibration uncertainty. Following the ALMA Technical Handbook\footnote{\citet{ALMA2023}} and the Guide to Observing with the VLA,\footnote{\citet{VLA2023}} we adopt $\delta = 10\%$ for ALMA Band 6 and VLA Band Ka and $\delta = 5\%$ for ALMA Band 4 data.

Fig. \ref{fig:intensity} shows the radial intensity and temperature brightness (computed using the full Planck law) profiles at 1.1 mm, 2.1 mm, and 9.1 mm, spanning radii from 11 to 110 au. Given the angular resolution of 0.07" at a distance of 158 pc, the inner 11 au of the disk cannot be resolved. Beyond $\sim$110 au, the sensitivity at 9 mm is insufficient to detect the faint, diffuse dust emission. The 9.1 mm profile has a signal-to-noise ratio lower than 5 also within the cavity ($\lesssim$ 30 au) and the gaps ($\sim$ 28–56 au and 78–94 au). We emphasize that resolving the dust properties within the rings, where dust trapping is most efficient and most relevant to the early stages of planet formation, is more critical to our goal than increasing the sensitivity to characterize the faint, small-grain gap population.

\begin{figure}[h]
  \centering
  \includegraphics[width=0.46\textwidth]{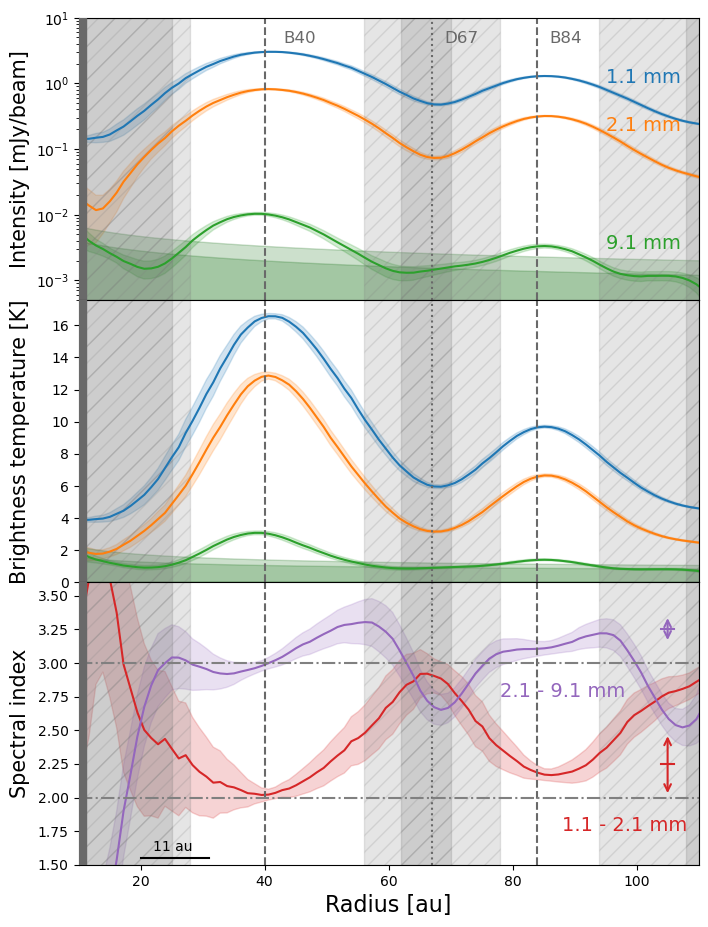}
  \caption{Top/Middle panel: Radial profiles of the intensity (top) and brightness temperature (middle) of GM Aur continuum emission at 1.1 mm (ALMA Band 6, blue), 2.1 mm (ALMA Band 4, orange), and 9.1 mm (VLA Ka band, green), derived as described in Sec.~\ref{ssec:radial}. Regions below three (five) times the radial profile of the rms noise level at 9.1 mm are masked in dark (light) green. Bottom panel: Radial spectral index profiles between 1.1 mm and 2.1 mm (red) and between 2.1 mm and 9.1 mm (purple). The shaded regions show the 1 sigma statistical uncertainties propagated from the radial intensity profiles. The red and purple arrows indicate the systematic shifts in the spectral indices introduced by the absolute flux calibration uncertainties for the 1.1--2.1 mm and 2.1--9.1 mm measurements, respectively. \newline In all panels, radial bins where the intensity falls below three and five times the radial rms profile are masked in dark and light gray, respectively. We mark with vertical lines the positions of the bright (“B”, for rings) and dark (“D”, for gaps) annular features, labeled by their radial locations in au.}
  \label{fig:intensity}
\end{figure}

\subsection{Spectral index profiles} 
After extracting the radial intensity profiles from the continuum multi-wavelength images of GM Aur, we derived spatially resolved spectral index profiles as:
\begin{equation}
\alpha_{\nu_1 - \nu_2} = \frac{\log(I_{\nu_1}) - \log(I_{\nu_2})}{\log({\nu_1}) - \log({\nu_2})},
\end{equation}
where $I_{\nu_i}$ is the azimuthally averaged surface brightness profile at frequency $\nu_i$. 

GM Aur's spectral index profiles between 1.1 mm and 2.1 mm, and between 2.1 mm and 9.1 mm are shown in Fig. \ref{fig:intensity}. As reported by \citet{huang2020multifrequency}, the spectral index between 1.1 mm and 2.1 mm exhibits radial variations, with minima near the emission peaks and maxima in the gaps. This suggests that either a larger fraction of large dust grains are trapped in the rings compared to the gaps, or that the emission in the rings is optically thick while the gaps are optically thin. Additionally, there is an overall increasing trend of the spectral index with radius, which can be explained by optically thinner emission at larger radii due to a decrease in the surface density and/or radial drift of larger grains.

Compared to the spectral index between 1.1 and 2.1 mm, the spectral index measured between 2.1 and 9.1 mm is systematically higher. This is consistent with the emission becoming increasingly optically thin toward longer wavelengths. As at shorter wavelengths, the average spectral index measured in the first ring remains lower than that in the second ring.
The lower spectral index between 2.1 and 9.1 mm measured in the gaps relative to the rings should not be interpreted as evidence for optically thicker emission. While the signal-to-noise ratio of the 2.1 mm observations is high enough to detect dust emission within the gaps, the 9.1 mm emission in these regions is dominated by noise.

\section{Multi-wavelength analysis}
\label{sec:multiwave}
The dust thermal emission of protoplanetary disks at millimeter/centimeter wavelengths depends on the dust temperature and, in optically thin regions, on the amount of emitting dust and its opacity. To constrain the dust properties of GM Aur, we adopted a Bayesian framework, comparing the spectral dependence of our multi-wavelength observations at each radius $r$ with a physical model that explicitly accounts for the dust temperature ($T_\mathrm{dust}(r)$), and for the dust surface density ($\Sigma_\mathrm{dust}(r)$), maximum grain size ($a_\mathrm{max}(r)$) and slope of the particle size distribution ($q(r)$) through the dependence on the dust opacity.

\subsection{Analytical model for the intensity profiles }
\label{ssec:radiative}
Under the assumption of an azimuthally symmetric, vertically isothermal, and razor-thin disk, the dust thermal emission from the disk mid-plane can be computed as a 1D vertically isothermal slab (\citealt{1993Miyake}; \citealt{sierra2019analytical}),
\begin{equation}
\label{eq:inu}
\centering 
I_\nu(r) = B_\nu\bigl(T_\mathrm{dust}(r)\bigr) \left[\bigl(1 - \mathrm{e}^{-\tau_\nu(r) / \mu}\bigr) + \omega_\nu(r) \, F\bigl(\tau_\nu(r), \omega_\nu(r)\bigr)\right],
\end{equation}
where $B_\nu\bigl(T_\mathrm{dust}(r)\bigr)$ is the blackbody emission at the dust temperature $T_\mathrm{dust}(r)$ and at frequency $\nu$, $\tau_\nu(r) = \Sigma_\mathrm{dust}(r)\, \chi_\nu(r)$ is the optical depth, defined as the product of the dust surface density $\Sigma_\mathrm{dust}(r)$ and the total dust opacity $\chi_\nu(r)$, and $\mu = \cos(i)$ is the cosine of the disk inclination angle $i$. 

The non-negligible dust scattering at millimeter wavelengths is modeled by the function:
\begin{equation}
\begin{aligned}
\label{eq:scat}
F\bigl(\tau_\nu(r), \omega_\nu(r)\bigr) = \frac{1}{\exp{\bigl(-\sqrt{3}\epsilon_\nu(r) \,\tau_\nu(r)\bigr)\,\bigl(\epsilon_\nu(r)-1\bigr) - \bigl(\epsilon_\nu(r)+1\bigr) }} \\ \times 
\Biggl[  \frac{1-\exp\bigl(-(\sqrt{3}\epsilon_\nu(r) + 1/\mu) \, \tau_\nu(r)\bigr)}{\sqrt{3}\epsilon_\nu(r) \, \mu + 1} + \\\frac{\exp\bigl(-\tau_\nu(r)/\mu\bigr) - \exp\bigl(-\sqrt{3}\epsilon_\nu(r) \tau_\nu(r)\bigr)}{\sqrt{3}\epsilon_\nu(r) \, \mu - 1}  \Biggr];
\end{aligned}
\end{equation}
and is accounted for in the total dust opacity, which is defined as the sum of absorption and scattering: $\chi_\nu(r) = \kappa_\nu^\mathrm{a}(r) + \kappa_\nu^{\mathrm{s, eff}}(r)$. To account for anisotropic scattering, the scattering opacity is defined as $\kappa_\nu^{\mathrm{s, eff}}(r)  = \bigl(1-g_\nu(r)\bigr) \, \kappa_\nu^\mathrm{s}(r)$, where $g_\nu(r)$ is the forward scattering parameter (\citealt{1941Henyey}; \citealt{Birnstiel2018}). The albedo is $\omega_\nu(r) = \kappa_\nu^{\mathrm{s, \, eff}}(r)/\chi_\nu(r)$ and we defined $\epsilon_\nu(r) = \sqrt{1-\omega_\nu(r)}$.

Since the dust population of protoplanetary disks consists of a continuous size distribution (\citealt{2018Avenhaus}; \citealt{DullemondDominik2005}; \citealt{Brauer2008}; \citealt{2012Birnstiel}), we evaluated, at each radius, the total dust opacity by averaging the size-dependent opacities $\kappa_\nu^\mathrm{a, \, single}(a)$ and $\kappa_\nu^\mathrm{s, \, single}(a)$ over the particle mass distribution \citep{1993Miyake}:
\begin{equation}
\kappa_\nu^\mathrm{ a/s}\bigl(a_\mathrm{max}(r)\bigr)= \frac{\int_{a_\mathrm{min}}^{a_\mathrm{max}(r)} n(a) \, m(a) \, \kappa_\nu^\mathrm{ a/s, \, single} (a) \,  \mathrm{d}a}{\int_{a_\mathrm{min}}^{a_\mathrm{max}(r)} n(a) \, m(a) \,  \mathrm{d}a},
\label{eq:ktot}
\end{equation}
where $m(a)$ is the mass of a grain of size $a$, $a_\mathrm{min}$ and $a_\mathrm{max}(r)$ are the minimum/maximum grain sizes, and $n(a) \, \mathrm{d}a \propto a^{-q} \, \mathrm{d}a$ is the number of grains with sizes between $a$ and $a+\mathrm{d}a$. A value of $q = 3.5$ has been observed in asteroid belts, debris disks, and the interstellar medium \citep{Dohnanyi, Tanaka, Mathis1977, 2012Ricci, 2015Ricci, 2016MacGregor}, and is theoretically reproduced by the ``collisional cascade'' model, in which grains collide at high velocities in low-gas-density environments, producing fragmentation or cratering \citep{1994Williams}. While rings of protoplanetary disks can be fragmentation-dominated, in general, grains in protoplanetary disks experience both collisional fragmentation and growth. \citet{Birnstiel2011dust} show that the grain size distribution in a growth/fragmentation equilibrium depends on the size distribution of fragments, $\dot{n}_\mathrm{f}(m) \propto m^{-\xi}$. Excluding the scenario of extremely efficient fragmentation, where all mass returns to monomer sizes (i.e., a monodisperse distribution with $\xi \lesssim 1$), which is not expected in the rings of GM Aur, the equilibrium slope is expected to lie in the range $q \sim 2.25 - 3.75$ (see Fig.~5 of \citealt{Birnstiel2011dust}). Because different collision regimes, radial drift, and dust trapping can produce radial variations in the grain size distribution, we treat $q$ as a free parameter in our model. Within the expected range of $q$ values, the dust opacity is dominated by the largest grains. Therefore, we fix the minimum grain size at $a_\mathrm{min} = 10^{-5}\,\mathrm{cm}$ and vary only the maximum grain size, $a_\mathrm{max}(r)$, as a function of radius.

\subsection{Dust composition and porosity} 
\label{ssec:composition}

The dust properties inferred by modeling dust continuum emission depend sensitively on the assumed grain composition and porosity (\citealt{guidi2022distribution, sierra2021molecules}; \citealt{2025zagaria}; \citealt{zhang2023porous}; \citealt{2026Yangfan}; \citealt{Vargas_2026}), which are not straightforwardly known in protoplanetary disks.

The ISM dust composition provides an important but incomplete starting point. Elemental abundances predicted by stellar nucleosynthesis indicate that silicates dominate the refractory dust mass in the diffuse ISM. Infrared absorption spectroscopy shows clear spectral features, suggesting that most silicates are olivine and orthopyroxene, with over 95\% in amorphous form (\citealt{Mathis1977}; \citealt{2010henning}; \citealt{draine2003interstellar}). In contrast, the composition of the second major solid constituent, carbonaceous material, is considerably more uncertain. Early studies proposed that a substantial fraction of interstellar carbonaceous material resides in amorphous grains expelled from the atmospheres of carbon-rich asymptotic giant branch stars \citep{1986Hecht}. However, the lack of narrow spectral features makes its composition difficult to constrain. Models of ultraviolet and infrared extinction have therefore employed a range of carbonaceous materials, from simple amorphous carbon grains \citep{Zubko1996size} to complex organic matter, including polycyclic aromatic hydrocarbons (PAHs) and CHONS particles (Carbon-Hydrogen-Oxygen-Nitrogen-Sulfur; \citealt{pollack1994composition}).

Samples from Solar System small bodies demonstrate that thermal processing, radial mixing, and chemical evolution in disks significantly alter this primordial dust composition. Stardust observations of comet Wild 2 \citep{2014stardust} and Rosetta’s analysis of 67P/Churyumov–Gerasimenko \citep{rubin2020rosetta} show that comets contain a mixture of surviving amorphous ISM silicates, thermally processed crystalline silicates, abundant amorphous carbon, refractory organics, and both pre-solar and highly processed grains, assembled into highly porous aggregates ($>$70–90\%).

Current disk dust composition models are based on condensation chemistry and grain growth in dense clouds and accretion disks, adapted to match the properties of Solar System bodies. As part of the Disc Substructures at High Angular Resolution Program ("DSHARP"), \citet{Birnstiel2018} adapted the models of \citet{pollack1994composition} and \citet{d2001accretion} to match observations of 67P. Here, we build on their work to construct two dust composition models. In both cases, the fractional volume distribution of the mixture is as in \citet{Birnstiel2018}: 36.42\% water ice \citep{warren2008optical}, 16.70\% astronomical silicates \citep{draine2003interstellar}, 2.58\% troilite \citep{henning1996dust}, and 44.30\% carbonaceous material. The inclusion of water ice and silicates is consistent with canonical grain compositions in dense clouds and the diffuse ISM (e.g., \citealt{Mathis1977}; \citealt{draine2003interstellar}), while troilite is supported by both infrared absorption features in the ISM and meteorite mineralogy (e.g., \citealt{henning1996dust}; \citealt{bouwman2001processing}). Given the uncertain nature of the carbonaceous component, we explore two prescriptions:
\begin{description}
\item["DSHARP" carbons (DC)] — Composed primarily of complex organics (CHONS particles; \citealt{pollack1994composition, henning1996dust}), and adopted in the original "DSHARP" opacity model.
\item["Zubko" carbons (ZC)] — Simpler, more absorptive amorphous carbon grains produced by burning benzene (BE) from \citet{Zubko1996size}, similar to the "RICCI" dust model \citep{Ricci2010}.
\end{description}
Recent works show that the "Zubko" composition is increasingly favored by both observations (e.g., \citealt{2025zagaria,  2025Ueda, 2026Yangfan, 2026DAs}) and population-synthesis studies (e.g., \citealt{stadler2022impact}; \citealt{delussu2024population}) as it helps maintain optically thick millimeter emission despite rapid dust growth and radial drift.

Additionally, we explored a range of dust porosity in our models: 0\%, 30\%, 50\%, 70\%, and 90\%. This range reflects the fact that micron-sized monomers initially coagulate into highly porous, fluffy aggregates, which promote efficient collisional growth by reducing relative velocities and increasing sticking probabilities (\citealt{blum2000laboratory, blum2018dust}). Such high values of porosity are also consistent with measurements of primitive Solar System bodies. However, maintaining very high porosity in the disk midplane over evolutionary timescales is likely challenging, as aggregates are subject to gas-pressure compression and collisional compaction during bouncing or fragmentation (\citealt{kataoka2013static, michoulier2024compaction}). Consequently, we have no prior expectation of the porosity of dust in GM Aur. 

To compute the refractive indices of the grain mixtures, we employed the Python package \texttt{DSHARP$\_$opac} \citep{Birnstiel2018}, using Mie theory for bare spherical grains \citep{Mie}. For compact grains, we applied the Bruggeman mixing rule, assuming the various components are randomly dispersed. To include porosity, we embedded these inclusions in a vacuum matrix using the Maxwell-Garnett mixing rule. We then evaluated Eq.~\ref{eq:ktot} over a grid of maximum grain sizes and wavelengths, which we interpolated during the fitting procedure. The total opacity ($\chi_\nu$) and albedo ($\omega_\nu$) as a function of grain size that we obtain for these grain mixtures at wavelengths 1.1 mm, 2.1 mm, and 9.1 mm are displayed in Fig. \ref{fig:opacities}. The Python script used to generate the opacity table, as well as the tables of absorption and scattering opacities computed on a smooth grid of maximum grain sizes without extrapolation to larger grains, are available at: \url{https://github.com/emviscardi/DustOpacities}.

\subsection{Nested sampling procedure}
\label{sec:analysis}
We employed the Python package \texttt{UltraNest} \citep{buchner2021ultranest} to compare the observed intensity profiles with the physical models (Eq. \ref{eq:inu}). Considering the $\sim$11 au spatial resolution of our observations and the signal-to-noise ratio of our 9.1 mm intensity profile, we performed this analysis in the radial range 20-110 au at every 5 au. \texttt{UltraNest} implements a variation of the Monte Carlo Nested Sampling tool \citep{skilling2004nested,buchner2016statistical} that returns both the posterior probability of the free parameters and the marginal likelihood of the model. 

We defined a standard log-normal likelihood function
\begin{equation}
\label{eq:like}
\ln{\mathcal{L}\bigl(I_\nu(r) | \theta \bigr) }= -\frac{1}{2} \, \sum_{\nu} \left( \left(\frac{I_\nu(r) - I_\nu^\mathrm{model}(r, \theta)}{\sigma_{\mathrm{tot}, \nu}(r)} \right)^2 + \ln{\bigl(2\pi\, \sigma^2_{\mathrm{tot}, \nu}(r) \bigr)} \right),
\end{equation}
where $I_\nu(r)$ is the azimuthally averaged intensity profile at radius $r$ and $I_\nu^\mathrm{model}(r, \theta)$ is the model intensity in Eq. \ref{eq:inu} evaluated for the vector of parameters $\theta = (T_\mathrm{dust}, \Sigma_\mathrm{dust}, a_\mathrm{max}, q)$. The total uncertainty $\sigma_{\mathrm{tot}, \nu}(r)$ is defined as in Eq. \ref{eq:uncert}. 

While sampling, we allowed the parameters to vary within uniform priors over the ranges: $0 < T_\mathrm{dust}\leq100 \,\mathrm{K}$,  $-4~\leq~\log{(\Sigma_\mathrm{dust}/ \mathrm{g} \, \mathrm{cm}^{-2} )}~\leq~2$, $-3 \leq \log{(a_\mathrm{max}/ \mathrm{cm} )} \leq 2$, and $2.25 \leq q \leq 3.75$. Following \citet{macias2021characterizing}, we also imposed a temperature prior based on the expected temperature profile of a passively irradiated flared disk in radiative equilibrium:
\begin{equation}
\label{eq:Tprior}
T_\mathrm{dust}(r) = \left( \frac{\psi \, L_\star}{8 \, \pi \, r^2 \, \sigma_\mathrm{SB}} \right)^{0.25};
\end{equation}
where $\sigma_\mathrm{SB}$ is the Stefan-Boltzmann constant and $\psi$ is the flaring angle that we vary uniformly between 0.01 and 0.06 (\citealt{huang2018disk}; \citealt{2001Dullemond}). We assume a normal distribution for the stellar luminosity $L_\star$ centered at 1.2 $L_\odot$ \citep{macias2016imaging} and with a conservative standard deviation of 50$\%$ $L_\star$. Such a prior can aid the reconstruction of the dust temperature, even in the absence of completely optically thick observations \citep{Viscardi2025}. We note that both the midplane and C$^{18}$O temperatures of GM~Aur measured by \citet{law2021molecules} lie within the range allowed by the prior.

We employed 500 live points for our four-dimensional parameter space and sampled the posterior distribution with \texttt{UltraNest} until the estimated uncertainty in the log marginal likelihood (log-evidence) decreased below 0.1, ensuring convergence. 

\subsection{The "double-resolution" technique}
\label{ssec:double}
GM Aur has been observed at high angular resolution ($0.07''$), which is necessary to spatially resolve its dust substructures, at only three wavelengths: 1.1, 2.1, and 9.1 mm (Table~\ref{tab:highres_observations}). As we show in Sec.~\ref{ssec:results_high_res} and Appendix~\ref{app:high-res}, these three observations do not provide sufficient information to robustly constrain the four parameters of our model (Eq.~\ref{eq:inu}). We therefore incorporate information from a lower-resolution ($0.22''$) dataset, presented in Appendix \ref{app:low_res_data}, which provides broader wavelength coverage (0.8 to 9.1 mm), in the form of informative priors. This approach, which we refer to as "double-resolution" modeling, has been successfully tested on both synthetic observations \citep{Viscardi2025} and real observations \citep{2025zagaria}.

Specifically, we first infer the dust parameters $\boldsymbol{\theta}=(T_\mathrm{dust},\Sigma_\mathrm{dust},a_\mathrm{max},q)$ by modeling the lower-resolution dataset with Eq.~\ref{eq:inu}, following the procedure described in the Sec. \ref{sec:analysis}. The resulting posterior distributions provide constraints from the broader wavelength coverage that are not available from the high-resolution observations alone. We then use these posterior distributions to construct informative priors on $T_\mathrm{dust}$, {$a_\mathrm{max}$,} and $q$, which we adopt in addition to the priors described in the previous Section when modeling the high-resolution dataset. Since $\Sigma_\mathrm{dust}$ is the parameter most strongly affected when degrading spatial resolution, we do not impose an additional prior on this parameter (see, e.g., Appendix~\ref{app:low_res}).

For each of the parameters $T_\mathrm{dust}$, $a_\mathrm{max}$, and $q$, we constructed a weighted cumulative distribution function (CDF) from the posterior samples of the lower-resolution analysis. We then used the inverse of this CDF to define the corresponding prior for the high-resolution analysis, such that parameter values are sampled according to the marginalized posterior distributions inferred from the lower-resolution data. This procedure allows us to retain the full shape of the marginalized posterior distributions, including asymmetric or non-Gaussian features.

We note that this "double-resolution" technique is subject to two important caveats. First, Eq. \ref{eq:inu} does not account for beam smearing, which reduces the observed ring emission while increasing the gap signal. As a result, the dust properties measured from observations with finite angular resolution may differ from their true values, with larger deviations expected at lower resolutions. Thus, using the posteriors from the lower-resolution modeling to inform the higher-resolution modeling could potentially bias our results. However, as demonstrated in Sec. \ref{ssec:results_high_res} and Appendices \ref{app:high-res} and \ref{app:low_res}, this is not the case in our analysis: the broad posterior distributions of the dust parameters measured from the lower-resolution observations (Fig. \ref{fig:LowD0}) do not impose restrictive constraints on the higher-resolution modeling. Instead, the main effect of the "double-resolution" technique is to help distinguish between different branches of solutions that emerge when modeling the higher-resolution observations alone.

Second, the "double-resolution" technique uses the information from the 1.1, 2.1, and 9.1 mm observations twice (albeit reimaged at different resolutions) which could result in underestimated uncertainties on the dust properties measured in the "double-resolution" technique. We tested inflating the width of the posterior distributions measured from the lower-resolution modeling by a factor $\sqrt{6/3}$ to account for the fact that only three out of six datapoints in the lower-resolution datasets are providing new information. However, because the marginalized posterior distributions from our lower-resolution modeling are already very broad, this does not change the results.

\subsection{Dust composition model comparison}
\label{ssec:dust}
We performed the nested sampling procedure for 10 models, each obtained from a different choice of dust composition: "DSHARP" or "Zubko" carbons, and porosity of 0\%, 30\%, 50\%, 70\% and 90\% (see Sec. \ref{ssec:composition}). We then compared the performance of these models in the Bayesian framework by evaluating the Bayesian evidence (or marginal likelihood):
\begin{equation}
\label{eq:z}
B = \mathcal{L}\bigl(I_\nu(r) \, | \, M \bigr) = \int \mathcal{L}\bigl(I_\nu(r) \, | \, \theta, M \bigr) \, \Pi(\theta \, | \, M) \, \mathrm{d}\theta,
\end{equation}
where $\mathcal{L}$ is the likelihood (Eq. \ref{eq:like}) of the data, $\theta$ denotes the model parameters, $M$ is the model (in our case, the dust composition), and $\Pi$ is the prior. By integrating over the parameter space and the prior volume, Eq. \ref{eq:z} quantifies how well the analytical model $M$ explains the data.

To compare the 10 dust-composition models, we computed the logarithm of the Bayes factor: $\log{K_{i,j}} = \log{Bi}-\log{Bj}$, which indicates how many times more likely the data are under model $M_i$ compared to model $M_j$. We qualitatively interpret the Bayes factor following the scale proposed by \citet{BayesFactor}, which we report in Table \ref{tab:scale}.

\begin{table}[h!]
\caption{\citet{BayesFactor}'s qualitative interpretation of the Bayes factor. \label{tab:scale}} 
\centering
\begin{tabular}{lc}
\hline
$\log K_{i,j}$ & Interpretation \\ 
\hline
$> 2$       & Decisive evidence \\
$1.5$--$2$  & Very strong evidence \\
$1$--$1.5$  & Strong evidence \\
$0.5$--$1$  & Moderate evidence \\
$0$--$0.5$  & Inconclusive \\
\hline
\end{tabular}
\end{table}

\section{Results}
\label{sec:results}
\subsection{"Higher-" vs "Double-" resolution modeling.}
\label{ssec:results_high_res}
Independently of the adopted dust mixture and porosity, we find two distinct grain-size solutions when modeling the high-resolution (70 mas) 1.1, 2.1, and 9.1 mm observations of GM Aur alone. The addition of a prior, informed by observations with a broader wavelength coverage (0.8--9.1 mm; Table~\ref{tab:observations}), albeit at lower resolution ($0.22''$), helps rule out one of the two solutions.

Previous studies have shown that SED modeling can yield two distinct families of solutions, corresponding to large ($\sim$mm--cm) and small ($\sim\mu$m--100 $\mu$m) grains. This degeneracy arises from the dependence of the dust opacity on grain size (Fig.~\ref{fig:opacities}), which, at a given wavelength, can take similar values for grain sizes separated by $\sim \lambda/2\pi$. Observations at multiple wavelengths break this degeneracy; however, the number and wavelength coverage required to distinguish between the different solutions ultimately depend on the source optical properties \citep{sierra2021molecules, macias2021characterizing, 2025zagaria, 2026Yangfan}.

When modeling only the 1.1, 2.1, and 9.1 mm observations of GM Aur, we find two distinct solutions. For the "DSHARP" dust mixture, the observations can be reproduced either with centimeter-sized grains and dust surface densities of $\sim1\,\mathrm{g\,cm^{-2}}$, or with $a_\mathrm{max}\sim100\,\mu$m grains. The latter solution requires higher dust surface densities, reaching $\sim10\,\mathrm{g\,cm^{-2}}$, and yields dust temperatures as low as the brightness temperature of the ALMA Band 6 observations (Fig.~\ref{fig:intensity}), as expected if the 1.1 mm emission is highly optically thick. When adopting "Zubko" carbons, the small-grains solution corresponds to even smaller maximum grain sizes, with $a_\mathrm{max}\sim0.1$--$1 \,\mu$m.

In Appendix~\ref{app:high-res}, we detail the dust properties obtained when assuming a compact "DSHARP" mixture without prior information from the lower-resolution dataset. Figure~\ref{fig:SingleD0} shows the two solutions, while Fig.~\ref{fig:OpacitySingleD0} shows their corresponding optical properties. The small-grains solution yields optical depths exceeding 100 at both 1.1 and 2.1 mm in both B40 and B84. Such high optical depths are difficult to reconcile with the azimuthal asymmetries observed in the rings of GM Aur (Fig.~\ref{fig:obs}), which would be strongly suppressed if the emission were highly optically thick.

The small-grains solution is no longer found when modeling the high-resolution observations using the "double-resolution" technique. Because the absorption opacity of small grains peaks at short wavelengths, the inclusion of information from the 0.8 mm observations in the prior provides a critical constraint. We demonstrate this in Appendix~\ref{app:low_res}, where we show that the small-grains solution is absent when modeling the lower-resolution dataset. We note that this result is driven by the broader wavelength coverage of the dataset rather than by its lower angular resolution. Indeed, the small-grains solution is found when modeling 0.2" observations at 1.1, 2.1 and 9.1 mm (Fig. \ref{fig:LowD0}).

\subsection{Results from "double-resolution" modeling with different choices of dust composition.}
\label{ssec:results_composition}
The dust properties obtained from the "double-resolution" modeling of GM Aur for both the "Zubko" and "DSHARP" carbonaceous species and the full grid of porosity fractions explored in this work are shown in Appendix~\ref{app:results}, together with the corresponding optical properties. Here, we summarize the main results and discuss how the inferred dust properties depend on the adopted dust mixture.

The measured dust properties exhibit the same radial behavior, independently of the adopted dust composition and porosity. The dust temperature, $T_\mathrm{dust}$, decreases with radius, with a modulation at the location of B40. The dust surface density, $\Sigma_\mathrm{dust}$, shows two prominent peaks corresponding to the observed B40 and B84 rings. It also exhibits an overall decrease with radius, with the peak at B84 being approximately a factor of two lower than that at B40. The maximum grain size, $a_\mathrm{max}$, is uniform within the rings. Moreover, $a_\mathrm{max}$ assumes similar values in B40 and B84, a sign that grain growth may be limited by a similar, radius-independent process in both rings (e.g., fragmentation or bouncing; Sec. \ref{ssec:discussion_barriers}). The grain-size distribution index, $q$, shows a mild increase with radius, indicating a relatively larger contribution from smaller grains in B84 than in B40, as expected if radial drift preferentially removes larger grains from the outer disk.

The absolute values measured for $T_\mathrm{dust}$ and $q$ are consistent across adopted carbonaceous species and porosity. Except for the 90\% porous "DSHARP" mixture, the temperature profiles obtained for the different dust compositions are consistent within their uncertainties, reaching average values of $\sim30$ K in the inner disk, $\sim25$ K in B40, and $\sim18$ K in B84. Similarly, the inferred values of $q$ are relatively insensitive to porosity, with $q\sim3.7$ for "Zubko" and $q\sim3.3$ for "DSHARP". We note that the 90\% porous "DSHARP" model struggles to converge within the adopted prior ranges. The corresponding dust properties should therefore be treated with caution, as they may be reflecting numerical effects.

In contrast, $\Sigma_\mathrm{dust}$ and $a_\mathrm{max}$ are strongly dependent on both the adopted dust mixture and porosity. To illustrate this dependence, Fig.~\ref{fig:sumporosity} shows the average dust mass and maximum grain size inferred for B40 and B84 as a function of porosity. A key
finding is that simple organic carbons ("DSHARP") predict dust masses and grain sizes that are more than one order of magnitude larger than more absorptive simple amorphous carbons ("Zubko"). Additionally, for both carbonaceous species, increasing porosity leads to substantially larger inferred dust masses and grain sizes.

For the "Zubko" mixture, the inferred dust mass in B40 increases from $\sim7\,M_\oplus$ for compact grains to $\sim67\,M_\oplus$ for 90\% porosity, while in B84 it ranges from $4$ to $43\, M_\oplus$. The average maximum grain size also increases approximately from $0.7$ mm to $6$ cm in B40 and from $0.6$ mm to $4.4$ cm in B84. The "DSHARP" models yield significantly larger values, with dust masses ranging approximately from $173\,M_\oplus$ to $3\,M_\mathrm{Jup}$ in B40 and from $126\,M_\oplus$ to $2\,M_\mathrm{Jup}$ in B84, and grain sizes in the range $3.4$ cm - $70$ cm in B40 and $7.7$ cm - $64$ cm in B84.

\subsection{Preferred dust mixture}
\label{ssec:results_preferred_composition}
As shown in the previous section, different assumptions about the dust composition can lead to substantially different inferred dust properties in GM Aur, with important implications for planetesimal formation. However, not all the explored dust compositions are equally favored by GM Aur's observations.

\begin{figure}[h]
  \centering
  \includegraphics[width=0.48\textwidth]{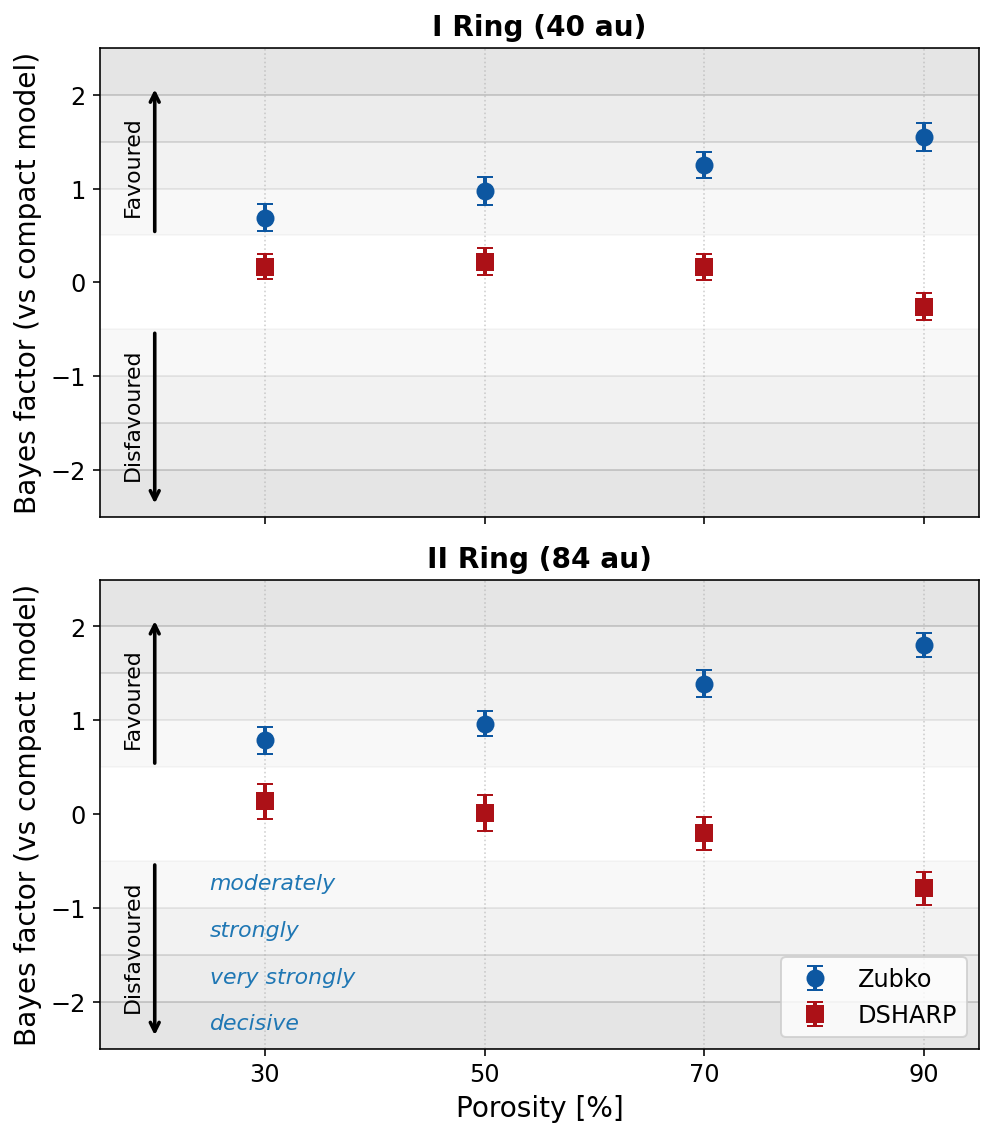}
  \caption{Average Bayes factor in the first (top) and second (bottom) ring of GM Aur measured from the "double-resolution" SED modeling. We compare dust mixture models with porosity of 30\%, 50\%, 70\%, and 90\% to the compact model (0\%) for dust mixtures with "Zubko" (blue) or "DSHARP" (red) carbons. \label{fig:evidence_single}}

\end{figure}

Figure~\ref{fig:evidence_single} shows the ring-averaged Bayes factors, relative to the compact case, for dust mixtures with 30\%, 50\%, 70\%, and 90\% porosity, for both the "Zubko" and "DSHARP" dust mixtures. Given the spatial resolution of the observations ($\sim11$ au), we average the results over the two radial intervals where the signal-to-noise ratio exceeds 5 at all wavelengths: $\sim28$--57 au and 78--96 au (Fig.~\ref{fig:intensity}).

For "Zubko" grains, the model evidence increases with porosity: the 50\% and 70\% porous models are strongly favored over the compact case, while the 90\% porous model is decisively favored. In contrast, the Bayes factor is relatively similar across porosity levels for the "DSHARP" mixture. Although the different "DSHARP" models reproduce the 1.1, 2.1, and 9.1 mm high-resolution observations similarly well, they do not reproduce the broader-wavelength coverage, lower-resolution dataset equally well.

Figure~\ref{fig:evidence_low} shows the corresponding Bayes factors obtained from modeling of GM Aur's lower-resolution observations. These results show that "DSHARP" mixtures with porosities $\gtrsim50\%$ are strongly disfavored, while the 30\% porous model is also moderately disfavored relative to the compact case.

By combining the information from the high- and low-resolution observations, we can therefore constrain the range of dust models compatible with the data. "DSHARP" mixtures with porosity $\gtrsim50\%$ and "Zubko" mixtures with porosity $\lesssim50\%$ are disfavored. Among the "DSHARP" models with 0--30\% porosity, the compact mixture is moderately favored, while among the highly porous "Zubko" models, 90\% porosity is moderately favored compared to 70\%. Both the "Zubko" 90\% and "DSHARP" 0\% mixtures reproduce the observations equally well, yielding Bayes factors ("DSHARP" relative to "Zubko") of -0.01 $\pm$ 0.14 and -0.04 $\pm$ 0.17 in B40 and B84 for the lower-resolution modeling, and -0.11 $\pm$ 0.12 and -0.10 $\pm$ 0.15 in B40 and B84 for the "double-resolution" modeling. Based on these results, we adopt both the 90\% porous "Zubko" and compact "DSHARP" mixtures as our fiducial dust models.

\subsection{"Best-fit" dust properties}
\label{ssec:results}
\begin{figure*}
\centering
  \includegraphics[width=0.45\linewidth]{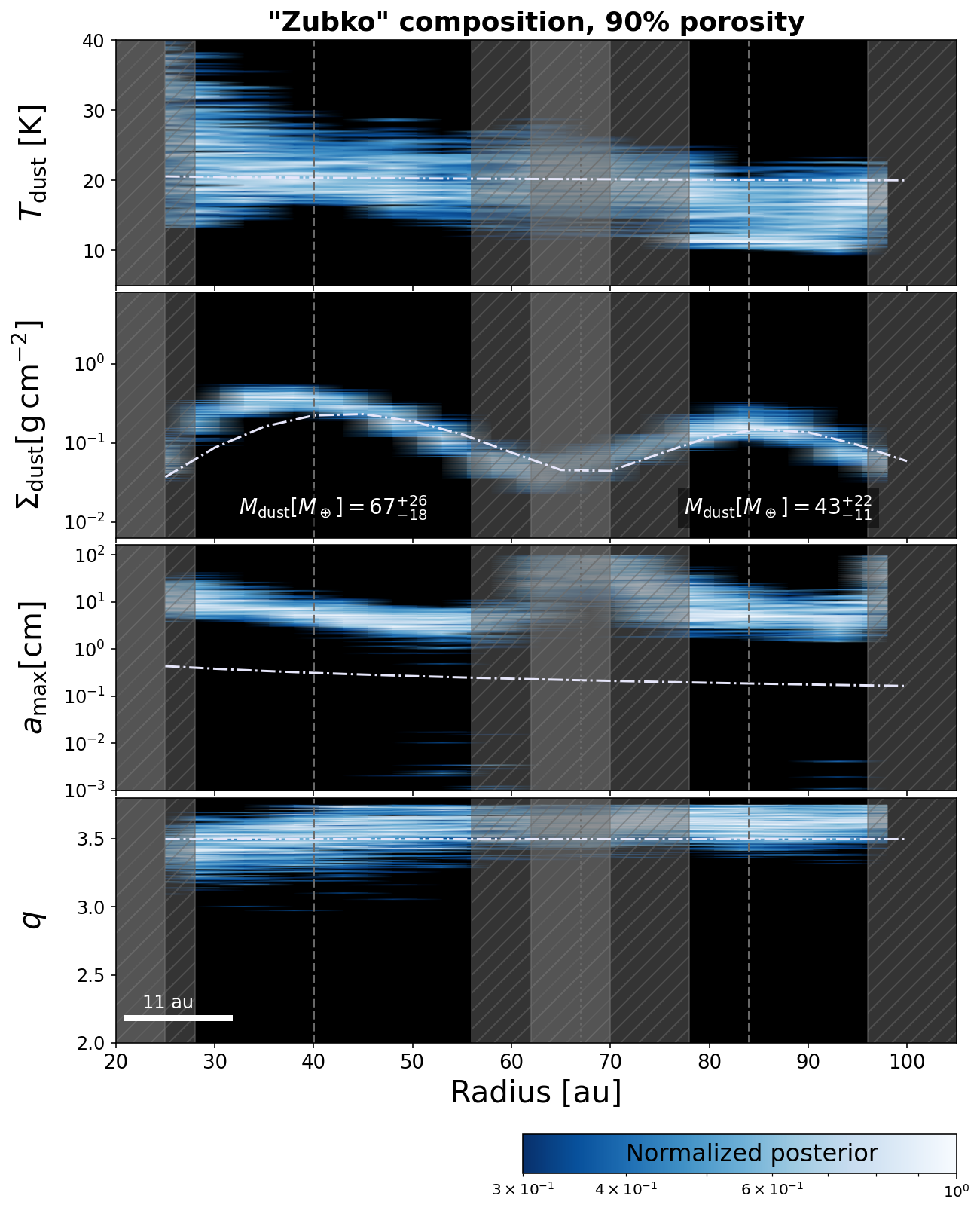}
  \includegraphics[width=0.45\linewidth]{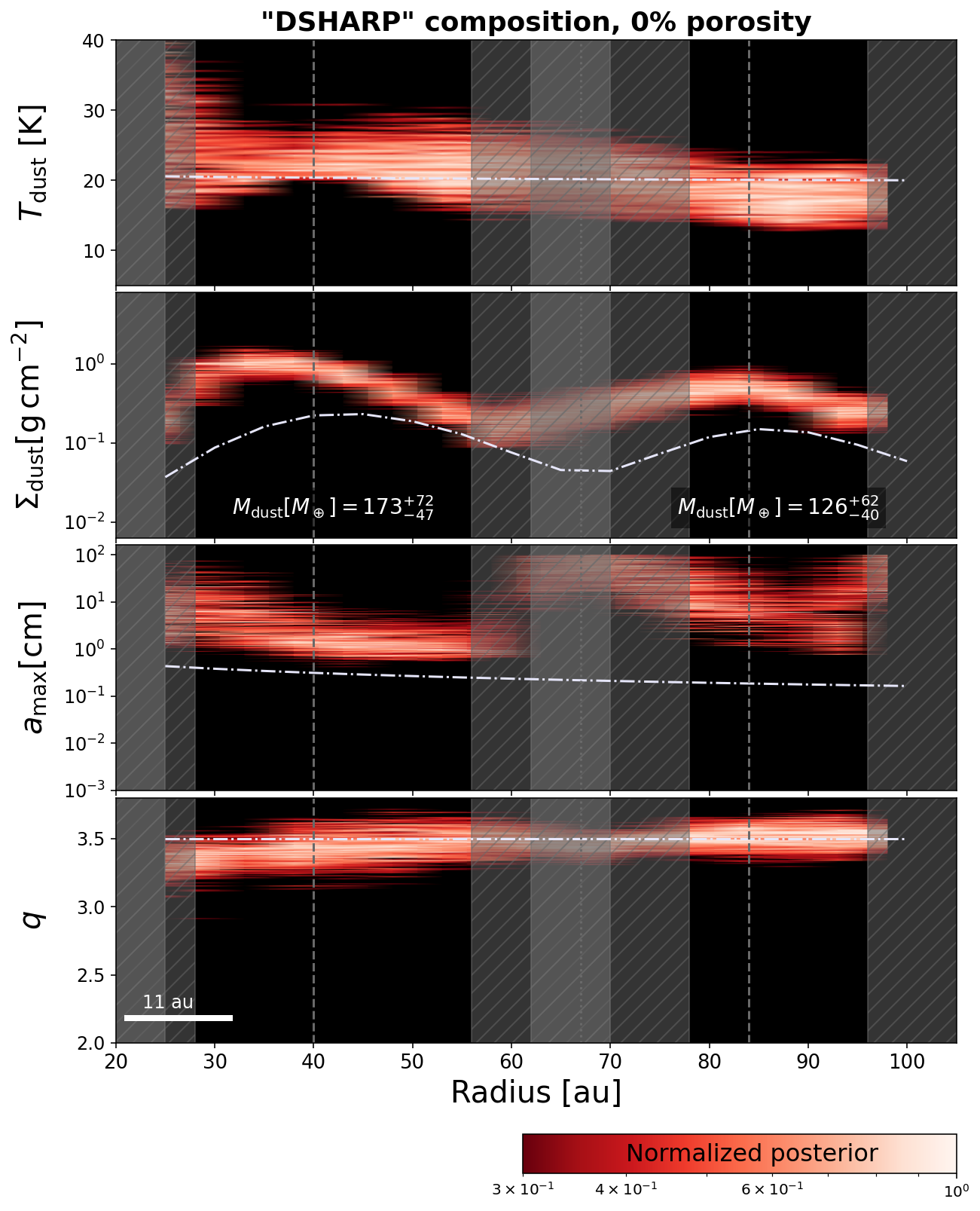}
  \caption{Dust temperature $T_\mathrm{dust}$ (first row), surface density $\Sigma_\mathrm{dust}$ (second row), maximum grain size $a_\mathrm{max}$ (third row), and slope of the particle size distribution $q$ (fourth row) measured from the "double-resolution" SED modeling of GM Aur (Sec. \ref{sec:multiwave}). 
  Left plot: results obtained assuming a dust mixture with "Zubko" carbons and 90\% porosity. Right plot: results obtained assuming compact "DSHARP" dust.\\
  In all panels, regions where the 9 mm signal-to-noise ratio falls below 5 and 3 are shaded in light gray and dark gray, respectively. Vertical dashed lines indicate the locations of bright (“B”, rings) annular substructures, labeled by their radial positions in au. In the second row of both plots, we report the dust mass contained within the first (28-57 au) and second (78-96 au) rings. The dash-dotted line in each panel represents previous estimates of the corresponding parameters. Specifically, we show the midplane temperature inferred from thermo-chemical modeling by \citet{law2021molecules} (first row), the maximum grain size derived from SED modeling of lower-resolution ALMA Band 7, 6, 4, and 3 observations of GM Aur \citep{sierra2021molecules} (third row), and the $q$ value measured for the interstellar medium \citep{Mathis1977}. In the second row, we show the dust surface density profile derived from the 1.1 mm observations assuming optically thin emission (Eq. \ref{eq:Sigma_1.1}). \label{fig:results}}

\end{figure*}

We report in Fig.~\ref{fig:results} the posterior probability distributions of the dust temperature, $T_\mathrm{dust}$, surface density, $\Sigma_\mathrm{dust}$, maximum grain size, $a_\mathrm{max}$, and slope of the grain-size distribution, $q$, inferred from the "double-resolution" SED modeling of GM Aur. Results are shown for our two fiducial dust models: the "Zubko" mixture with 90\% porosity and the compact "DSHARP" mixture.

The two dust models yield similar temperature structures, with an overall decrease in $T_\mathrm{dust}$ with radius and localized increases at the location of B40. The "Zubko" model favors slightly lower temperatures (by a few K), particularly around B84, where the inferred temperatures are lower than the midplane temperatures obtained from thermochemical modeling by \citet{law2021molecules} (dashed white line in the top panels of Fig.~\ref{fig:results}). Both compositions yield higher measured dust temperatures than the brightness temperature of the Band 6 observations (Fig. \ref{fig:intensity}).

For both dust models, $\Sigma_\mathrm{dust}$ exhibits two peaks corresponding to the observed dust rings, followed by an overall decrease with radius. The lower surface density in B84 results in a smaller dust mass budget in the outer ring than in B40. The contrast between the two rings is similar for both dust models, with $\Sigma_\mathrm{dust}$(B40)/$\Sigma_\mathrm{dust}$(B84) $\sim1.4$ for "DSHARP" and $\sim1.55$ for "Zubko". However, the absolute surface densities differ significantly, with the "DSHARP" model yielding values approximately a factor of 2.5 higher than the "Zubko" model.

The inferred grain sizes also differ between the two dust models (third row of Fig.~\ref{fig:results}). The compact "DSHARP"  model favors centimeter-sized grains in B40 and slightly larger grains in B84, with $a_\mathrm{max}$ reaching $\sim1$--10 cm. In contrast, the "Zubko" model yields a more radially uniform grain-size distribution, with $a_\mathrm{max}$ in the range of 1--10 cm across both rings. Both models imply substantial grain growth beyond the sub-micron sizes characteristic of the interstellar medium.

Finally, the bottom row of Fig.~\ref{fig:results} shows the posterior distributions of the grain-size distribution slope, $q$. For both dust models, $q$ is constrained around $\sim3.5$, consistent with the value expected for a steady-state fragmentation cascade \citep{2012Birnstiel}.

\subsection{"Best-fit" optical properties}
\label{ssec:optical}
\begin{figure*}
  \centering
  \includegraphics[width=0.85\textwidth]{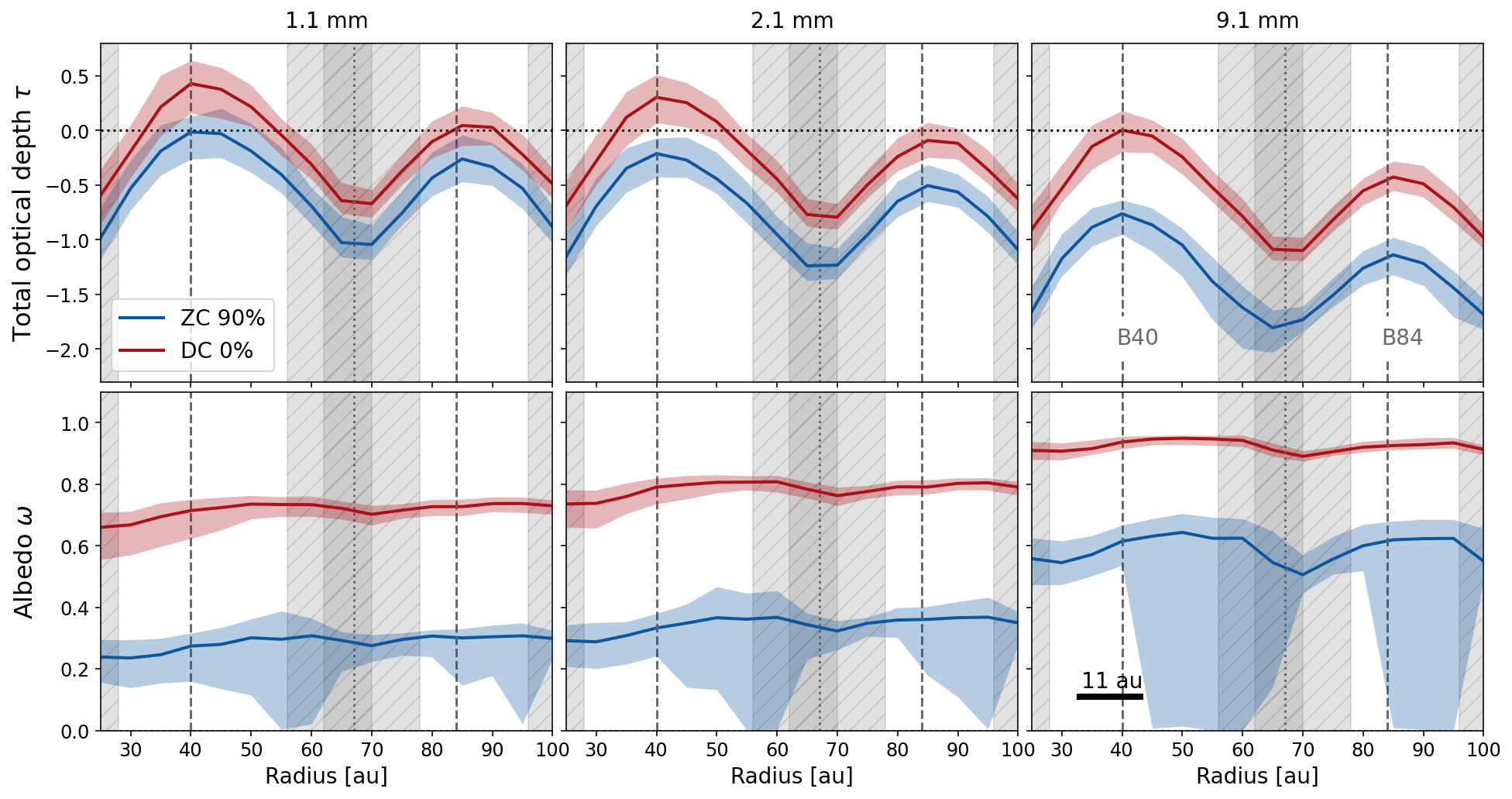}
  \caption{Total optical depth, $\tau_\nu = \tau^\mathrm{a}_\nu + \tau_\nu^\mathrm{s,\, eff}$ (left), and albedo, $\omega_\nu = \kappa_\nu^\mathrm{s,\, eff}/\chi_\nu$ (right), measured from the "double-resolution" SED modeling of GM Aur. The three rows correspond to wavelengths of 1.1 mm (top), 2.1 mm (middle), and 9.1 mm (bottom), representative of ALMA Band 6, ALMA Band 4, and VLA Ka band. The optical properties of the "Zubko" dust mixture with 90\% porosity are shown in blue, while those of the "DSHARP" compact mixture are shown in red. }
  \label{fig:opticaldepth}

\end{figure*}

Fig. \ref{fig:opticaldepth} shows the median and the 1$\sigma$ uncertainties of the total optical depth, $\tau_\nu = \tau^\mathrm{a}_\nu + \tau_\nu^\mathrm{s,\, eff}$, and effective albedo, $\omega_\nu$, that we measure from the "double-resolution" SED modeling of GM Aur for our two fiducial dust mixtures: 90\% "Zubko" and "DSHARP" compact. The three rows correspond to wavelengths of 1.1 mm, 2.1 mm, and 9.1 mm, representative of ALMA Band 6, ALMA Band 4, and VLA Ka band. 

Independently of our choice of dust composition and at all wavelengths, the optical depth peaks at the center of the rings, and the emission is optically thicker in B40 compared to B84. Since the inferred maximum grain sizes are almost uniform across the two rings, the radial changes in optical depths are driven by the shape of the dust surface density (Fig. \ref{fig:results}). Indeed, the albedo, which depends only on $a_\mathrm{max}$ and $q$, does not present significant radial changes. Independently of the composition, the albedo shows a positive dependence on the wavelength.

Both the 90\% porous "Zubko" grains and the compact "DSHARP" dust reproduce the 1.1 mm observations of GM Aur via marginally optically thick emission, despite the different predicted albedos ($\sim$0.7 for "DSHARP" and $\sim$0.2 for "Zubko"). At longer wavelengths, however, the different optical properties of these two dust populations become evident. Because the centimeter-sized, compact "DSHARP" grains possess a flatter opacity spectrum at millimeter wavelengths, this model predicts systematically higher optical depths than the "Zubko" mixture. At 2.1 mm, the first ring of GM Aur is still characterized as marginally optically thick under the "DSHARP" assumption, whereas it exhibits marginally optically thin emission in the "Zubko" case. At 9.1 mm, the optical depth predicted by "DSHARP" is an order of magnitude higher than that of "Zubko", remaining marginally optically thin within the first ring. At this wavelength, scattering is the main contribution to the "DSHARP" grains' opacity. 

\vspace{-0.2cm}
\section{Discussion}
\label{sec:discussion}

\subsection{Dust composition in the rings of GM Aur}
\label{ssec:discussion_composition}

Among the dust mixtures explored in this work (Sec.~\ref{ssec:composition}), the multi-wavelength observations of GM Aur favor either low-porosity "DSHARP" grains (rich in organic carbonaceous material) or high-porosity "Zubko" grains (with simple amorphous carbon). "DSHARP" mixtures with porosity $\gtrsim50\%$ fail to reproduce GM Aur's radial intensity profiles across the full 0.8--9.1~mm wavelength range (Appendix~\ref{app:preferred_low}), whereas "Zubko" mixtures with lower porosity ($\lesssim50\%$) are strongly disfavored by the Bayesian factor (Sec.~\ref{ssec:results_preferred_composition}). Among the low-porosity "DSHARP" models, compact grains are moderately preferred over the 30\% porous case. Similarly, 90\% porous "Zubko" carbons provide a moderately better description of GM Aur than the 70\% porous case. Ultimately, the "DSHARP" 0\% and "Zubko" 90\% models describe the multi-wavelength data of GM Aur equally well (Appendix~\ref{app:predicted_intensity}).

A preference for either compact "DSHARP" or highly porous "Zubko" grains is a recurring outcome among the small sample of protoplanetary disks whose multi-wavelength observations have been modeled with varied dust compositions. As observed in GM Aur, ALMA and VLA observations of MWC~480 can be reproduced equally well by either compact "DSHARP" or 90\% porous "Zubko" grains \citep{2026Yangfan}. Similarly, multi-wavelength analysis of DM~Tau favors compact "DSHARP" grains, whereas Elias~2-24 favors 70\% porous "Zubko" dust \citep{2026DAs}. For HL~Tau, combining multi-wavelength ALMA and VLA continuum modeling with polarization constraints identifies moderately porous grains containing refractory organics as the optimal description of the dust population \citep{2025Ueda}. Exceptional cases to this general trend exist: for instance, the steep spectral index increase at VLA wavelengths in CI~Tau is best reproduced by compact amorphous grains \citep{2025zagaria}, while ALMA observations of IM~Lup favor compact "Zubko" grains \citep{2026DAs}. Expanding the sample of disks for which different dust compositions are explored is essential to determine whether the dust properties inferred for GM Aur reflect a widespread trend or a specific disk evolutionary path.

An important result of our analysis is that the multi-wavelength emission across both rings of GM Aur favors the same dust composition and porosity level (Sec.~\ref{ssec:composition}). Although B40 and B84 are separated by $\sim40$~au, the midplane temperature gradient across this region is shallow, showing a temperature difference of less than 5~K. Similar physical and thermal environments may therefore contribute to the consistent dust properties inferred across both rings. If GM Aur is actively replenishing material from its surrounding envelope, as suggested by the CO morphology and kinematics \citep{2021Schwarz, 2023Izquierdo}, the similarity between the two rings indicates that either efficient dust renewal and radial mixing homogenized material down to $\sim$40~au, or that infalling material remains confined to the outer disk ($\gtrsim$100~au).

\subsection{Dust masses and grain sizes in the rings of GM Aur}
\label{ssec:discussion_results}
The absolute values of the maximum grain size and dust mass inferred in the rings of GM Aur remain strongly dependent on the assumed dust composition, spanning maximum grain sizes from sub-millimeter to tens of centimeters and total dust masses from $\sim7\, M_\oplus$ to $3\, M_\mathrm{Jup}$ across our model grid (Fig.~\ref{fig:results_all}). Despite the wide uncertainty, significant grain growth beyond the (sub-)$\mathrm{\mu m}$ sizes inherited from the ISM \citep{Mathis1977} is a robust feature across models.

Both of our preferred dust mixtures, compact "DSHARP" grains and $90\%$ porous "Zubko" carbons, yield substantial grain growth up to at least centimeter scales. Specifically, the $90\%$ porous "Zubko" model favors $a_\mathrm{max} \sim 10$~cm in both rings, whereas the compact "DSHARP" model yields $a_\mathrm{max} \sim 1$~cm in B40 and $a_\mathrm{max} \sim 1$--$10$~cm in B84. The inferred ring masses differ notably: the $90\%$ porous "Zubko" model predicts a dust budget of $\sim67\, M_\oplus$ in B40 and $\sim43\, M_\oplus$ in B84, whereas the compact "DSHARP" model yields higher masses of $\sim173\, M_\oplus$ and $\sim126\, M_\oplus$, respectively. When considering the second-most-preferred $30\%$ "DSHARP" and $70\%$ "Zubko" models, parameter uncertainties expand further. The $70\%$ porous "Zubko" model infers smaller grain sizes ($a_\mathrm{max} \sim 2$~cm) and lower dust masses of $\sim44\,M_\oplus$ in B40 and $\sim27\,M_\oplus$ in B84. Conversely, the $30\%$ porous "DSHARP" model yields significantly larger grains and higher masses, with $a_\mathrm{max} \sim 10$~cm and $M_\mathrm{dust} \sim 1\, M_\mathrm{Jup}$ in B40, alongside $a_\mathrm{max} \sim 20$~cm and $M_\mathrm{dust} \sim 0.7\, M_\mathrm{Jup}$ in B84. 

To evaluate how these inferred dust properties impact planetesimal formation mechanisms, such as the streaming instability, they must be combined with constraints on the gas structure to measure key dynamical parameters, such as the local dust-to-gas ratio and the aerodynamic coupling, parameterized by the Stokes number. We will present this joint dust-gas analysis and its implications for planetesimal formation in a forthcoming study (Viscardi et al., in prep.).

\subsection{Comparison with previous estimates of dust properties in GM Aur}
\label{ssec:discussion_previous}

\citet{sierra2021molecules} modeled the ALMA Band 7, 6, 4, and 3 observations of GM Aur at an angular resolution of $0.23''$ assuming a compact "DSHARP" dust composition. Unlike our approach, they fixed the temperature profile to the results of thermochemical models \citep{2021ApJZhangMaps} and fixed the power-law exponent of the grain size distribution to $q = 2.5$. Given the similar spatial scale of their analysis, we can directly compare their findings with our lower-resolution ($0.22''$) multi-wavelength modeling across Band 7, 6, 4, 3, and Ka observations using the same dust mixture (Fig.~\ref{fig:LowD0}).

The dust temperature profile we infer is consistent with their prescribed model (which agrees with the empirical calculation by \citealt{law2021molecules} that we show in the top panel of Fig.~\ref{fig:LowD0}). However, we derive significantly larger maximum grain sizes and total dust masses. From our fit, we estimate a dust mass of $M_\mathrm{dust} \sim 2.2^{+1.5}_{-1.0} \, M_\mathrm{Jup}$ between 20~au and 110~au, whereas \citet{sierra2021molecules} report $M_\mathrm{dust} \sim 0.77^{+1.13}_{-0.63} \, M_\mathrm{Jup}$ within 175~au. Our inferred maximum grain sizes ($a_\mathrm{max} \sim 1$--$10$~cm) are also larger than their $a_\mathrm{max} = 0.3$~cm. This discrepancy is likely driven by their assumption of $q = 2.5$, which reflects a grain size distribution regulated by radial drift  \citep{2012Birnstiel} and inherently provides a lower limit on $a_\mathrm{max}$. In contrast, we measure $q \sim 3.5$, consistent with a fragmentation-dominated collisional cascade.

Our findings show stronger agreement with \citet{2018Macias}, who constrained the dust mass and grain size in GM Aur by modeling low-resolution VLA and ALMA observations in visibility space alongside the disk SED. Assuming a mixture of $\sim38\%$ graphite and $\sim62\%$ silicates, they inferred centimeter-sized grains in the disk midplane and a total dust mass of $\sim2 \, M_\mathrm{Jup}$. This agreement solidifies our evidence of advanced grain growth in GM Aur.

Finally, we compare our multi-wavelength dust mass estimates with the classical single-wavelength dust mass measurement technique, based on converting (sub-)mm fluxes into dust masses under the assumption of optically thin emission and neglecting dust scattering \citep{Hildebrand}. Specifically, we derived a dust surface density profile from the 1.1~mm intensity profile as:
\begin{equation}
\label{eq:Sigma_1.1}
\Sigma_\mathrm{dust}^{1.1\,\mathrm{mm}}(r) = \frac{I_{1.1\,\mathrm{mm}}(r)}{B_{1.1\,\mathrm{mm}}(T_\mathrm{irr}(r))} \, \frac{\cos(i)}{\kappa^\mathrm{a}_{1.1\,\mathrm{mm}}}.
\end{equation}
The traditionally adopted opacity value is $\kappa^\mathrm{a}_{0.87\,\mathrm{mm}} = 3.5\,\mathrm{cm}^2\,\mathrm{g}^{-1}$ with a linear frequency scaling \citep{1990Beckwith, ansdell2016alma}, which matches the absorption-only opacity of compact "DSHARP" grains with a grain size distribution $\propto a^{-3.5}$ and $a_\mathrm{max} = 1$ mm in size.

Integrating this profile yields ring masses of $M_\mathrm{dust}(\mathrm{B40}) = 48 \pm 3 \, M_\oplus$ and $M_\mathrm{dust}(\mathrm{B84}) = 40 \pm 2 \, M_\oplus$, which are factors of $3.6$ and $3.15$ smaller than those derived from our full multi-wavelength analysis assuming a "DSHARP" composition (Sec.~\ref{ssec:results}). Even assuming $\kappa^\mathrm{a}_{1.1\,\mathrm{mm}} = 1.3 \, \mathrm{cm}^2\,\mathrm{g}^{-1}$, i.e., the absorption opacity of "DSHARP" compact grains of $a_\mathrm{max} = 1$ cm (as measured from the multi-wavelength analysis), we underestimate the masses by factors of 1.8 and 1.6. Fig. \ref{fig:opacities} shows that the discrepancy arises from the fact that, at 1.1 mm for "DSHARP" compact grains, the emission in B40 is marginally optically thick and dust scattering is non-negligible in both rings ($\omega \sim 0.7$).

Instead, 90\% porous "Zubko" grains yield marginally optically thin emission in both rings and a lower albedo ($\omega \sim 0.2$). Assuming $\kappa^\mathrm{a}_{1.1\,\mathrm{mm}} = 2.2 \, \mathrm{cm}^2\,\mathrm{g}^{-1}$, i.e., the absorption opacity of "Zubko" 90\% porous grains up to 5 cm, we find dust masses of $M_\mathrm{dust}(\mathrm{B40}) = 57 \pm 4 \, M_\oplus$ and $M_\mathrm{dust}(\mathrm{B84}) = 47 \pm 2 \, M_\oplus$, consistent with the results of the multi-wavelength analysis.

\subsection{Grain growth barriers in the rings of GM Aur}
\label{ssec:discussion_barriers}
Regardless of the adopted dust composition and porosity, the radial profile of the maximum grain size in GM Aur shows two key features: (i) uniform grain sizes within individual rings; and (ii) a similar level of grain growth between B40 and B84 (Fig.~\ref{fig:results_all}). Such uniform maximum grain sizes have been reported in multi-wavelength studies of other sources (e.g., CI Tau \citealt{2025zagaria}; HD 163296 \citealt{guidi2022distribution, 2026Doi}), and they provide critical insight into the dominant mechanisms limiting grain growth.

If radial drift were the primary bottleneck for grain growth in GM Aur, we would expect more pronounced radial variations of $a_\mathrm{max}$ within the rings, with larger grains at the ring centers. The absence of such variations suggests either that our spatial resolution is insufficient to resolve these gradients, or that fragmentation or bouncing dictate the grain size limit \citep{2024Jiang}. The latter scenario is supported by the measured slope of the grain size distribution, $q$. Across our tested dust mixture models, $q$ consistently peaks at values around $3.5$ (Sec. \ref{ssec:results_composition}). This value is expected for a steady-state collisional fragmentation cascade, whereas drift-limited growth yields shallower distributions ($q \sim 2.5$; \citealt{2012Birnstiel}). At the same time, we note that radial drift might still play a role in shaping the radial distribution of grains in GM Aur. Independently of the adopted dust mixture model, $q$ always shows a slightly increasing trend with radius (Fig. \ref{fig:results_all}), indicating a relatively larger contribution from smaller grains in B84 than in B40, as expected if radial drift preferentially removes larger grains from the outer disk.

In a fragmentation-limited regime, $a_\mathrm{max}$ scales as $\propto \Sigma_\mathrm{gas} \, v_\mathrm{frag}^2 / ({\alpha \, T_\mathrm{dust}})$, where $\Sigma_\mathrm{gas}$ is the gas surface density, $\alpha$ the turbulence and $v_\mathrm{frag}$ the fragmentation velocity \citep{2007OrmelCuzzi}. Given the similar dust compositions (and thus similar fragmentation thresholds, $v_\mathrm{frag}$) across B40 and B84 (Sec. \ref{ssec:discussion_composition}), alongside GM Aur's shallow radial dust temperature gradient (Fig.~\ref{fig:results}), $a_\mathrm{max}$ scales primarily as $\propto \Sigma_\mathrm{gas}(r)/\alpha(r)$. Consequently, to produce comparable grain sizes in both rings, the turbulent strength parameter $\alpha$ would need to decrease radially to compensate for the drop in gas surface density. \citet{2025Jiang} measured a significant radial decrease in the strength of the dust vertical diffusion ($\alpha_z$) between GM Aur's rings. Kinematic analyses of CO isotopologues allow us to constrain both $\Sigma_\mathrm{gas}$ and the radial diffusivity in the proximity of GM Aur's rings ($\alpha_r$) \citep{2020Rosotti, 2025Stadler}. We will present these kinematical constraints in a follow-up publication to assess whether collisional fragmentation is compatible with the observations (Viscardi et al. in prep.).

Alternatively, particle bouncing induces a very weak radial dependence on $a_\mathrm{max}$, since the bouncing velocity threshold scales with particle mass. However, numerical simulations show that $a_\mathrm{max}$ slightly decrease with radius if growth is bouncing-limited ($\propto R^{-3/16}$; e.g., \citealt{2023Stammler, 2024Birnstiel}). In contrast, we measure a slight radial increase in $a_\mathrm{max}$ from B40 to B84 for both the "Zubko" and "DSHARP" dust mixtures (Fig. \ref{fig:results_all}). Further analysis and/or higher-resolution observations are needed to investigate growth barriers in GM Aur.

\subsection{"Zubko" 90\% vs. "DSHARP" 0\%: the role of complementary observations}
\label{ssec:discussion_complementary}

Both the $90\%$ porous "Zubko" dust mixture and compact "DSHARP" grains reproduce current observations of GM Aur equally well (Fig.~\ref{fig:intensity_high}), yet they predict different dust properties (Sec.~\ref{ssec:discussion_results}). To break this degeneracy, complementary observational constraints are required.

Specifically, the dust parameters inferred from "Zubko" $90\%$ and "DSHARP" $0\%$ grains yield similar optical depths but different albedos in the millimeter regime. At longer wavelengths ($9.1$~mm) they show diverging optical depths (Fig.~\ref{fig:opticaldepth}). Consequently, continuum observations at wavelengths longer than $9.1$~mm or polarization observations at high frequencies offer viable pathways to disentangle these compositions.

As discussed in Sec.~\ref{ssec:contamination}, free-free emission contributes significantly to GM Aur's radio flux at wavelengths $\gtrsim 9.1$~mm, complicating the inclusion of longer wavelength observations in the dust modeling. Nevertheless, \citet{Painter} modeled GM Aur's SED by decomposing it into dust and free-free contributions. In Fig.~\ref{fig:flux}, we compare the predicted $15$~GHz ($2$~cm) dust flux from our multi-wavelength models with the expected dust flux from their SED decomposition. Both "Zubko" $90\%$ and "DSHARP" $0\%$ compositions underpredict the SED-derived $15$~GHz flux, partially because our flux measurements are restricted to the $20$--$100$~au radial range, though only the $90\%$ porous "Zubko" model approaches the expected value. Given the uncertainties in both global SED modeling and flux spatial decomposition, this comparison remains inconclusive.

Alternatively, high-frequency polarization observations provide a powerful complementary diagnostic. Continuum emission from protoplanetary disks can become linearly polarized via dust self-scattering and grain alignment \citep[e.g.,][and references therein]{2022Tazaki}. Self-scattering dominates in marginally optically thick regions, where the polarized intensity depends strongly on grain composition and size. Because our multi-wavelength analysis predicts moderately optically thick emission in ALMA Band 7 (Fig.~\ref{fig:opticaldepth}), observations of GM Aur at $0.87$~mm are guaranteed to trace self-scattering polarization signals.

\begin{figure}[h!]
  \centering
  \includegraphics[width=0.48\textwidth]{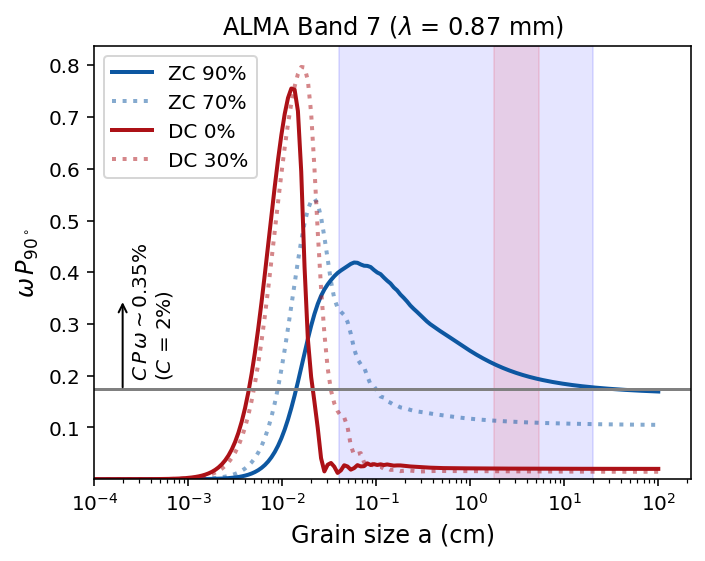}
  \caption{Linear polarization fraction at $0.87$~mm as a function of maximum grain size ($a_\mathrm{max}$) for compact "DSHARP" grains ($0\%$ porosity, red) and highly porous "Zubko" grains ($90\%$ porosity, blue). The shaded vertical regions highlight the maximum grain sizes inferred from our modeling for GM Aur (Sec.~\ref{ssec:results}). Dotted curves depict the linear polarization fractions for the intermediate cases ($30\%$ "DSHARP" and $70\%$ "Zubko").}
  \label{fig:polarization}
\end{figure}

To illustrate this diagnostic capability, Fig.~\ref{fig:polarization} shows the product of the single-scattering albedo ($\omega$) and the linear polarization degree at $90^\circ$ ($P_{90^\circ}$) at $0.87$~mm across maximum grain sizes. This product provides a first-order estimate of the maximum expected self-scattering linear polarization fraction in the rings via $C \, \omega \, P_{90^\circ}$, where $C \sim 2\%$ \citep{2015Kataoka}. Crucially, this comparison reveals that millimeter/centimeter-sized compact "DSHARP" grains produce virtually no detectable polarization signal at short wavelengths, in stark contrast to high-porosity "Zubko" grains, whose polarization signal could be imaged at high resolution in $\sim$ 20 h. This contrast becomes even more pronounced when porous particles are modeled as more realistic fractal or hierarchical aggregates of monomers \citep{Vargas_2026}. Consequently, Band 7 polarization
observations can act as a diagnostic for dust composition. Moreover, if the observations favor "Zubko" grains, they would provide tighter constraints on $a_\mathrm{max}$ and help distinguish between $70\%$ and $90\%$ porous compositions.

\section{Conclusions}
\label{sec:conclusions}
We have presented a characterization of the dust content of GM Aur combining deep, high-resolution ($70$~mas) VLA Ka ($9.1$~mm) observations with archival ALMA data. Our main results are summarized as follows:

\begin{itemize}
\item The new VLA Ka observations resolve the first (B40, located at $40$~au) and the second (B84) ring of GM Aur. The signal-to-noise ratio is insufficient to detect the fainter third ring (B168) or the extended outer emission seen in high-resolution ALMA Band 6 observations \citep{huang2020multifrequency}.

\item The high spatial resolution of the VLA Ka data allows us to resolve compact free-free emission at the stellar position, which contributes less than $5\%$ to the total flux at $9.1$~mm. \citet{Painter} predicted a $22\%$ non-dust contribution at $9.1$~mm. Because no emission above the noise level is detected within GM Aur's $35$~au cavity, we conclude that the remaining free-free flux must be extended out to at least $\sim120$~au, tracing either a (partially) ionized disk upper atmosphere or a photoevaporative wind. 

\item Initial high-resolution modeling of ALMA Band 6, 4, and VLA Ka observations yielded a small-grain and a large-grain solution. We ruled out the small-grain solution by incorporating informative priors from lower-resolution ($0.22''$) modeling including ALMA Band 7 and Band 3 data.

\item We tested 10 dust composition models, adopting either refractory organic ("DSHARP") or simple amorphous carbons ("Zubko") as carbonaceous material and exploring a grid of porosity ($0\%$, $30\%$, $50\%$, $70\%$, $90\%$). We find no evidence of variation in composition between B40 and B84. GM Aur's observations are equally well reproduced by either compact "DSHARP" or $90\%$ porosity "Zubko" dust mixtures. ALMA Band 7 polarization observations are predicted to differentiate between these two compositions.

\item "DSHARP" $0\%$ dust prescribes optically thicker emission compared to "Zubko" $90\%$ at 9.1 mm, reaching an optical depth of $ \sim 1$ in B40.

\item Both fiducial compositions predict grain sizes in the 1-10 cm range. The $90\%$ porous "Zubko" model yields $M_\mathrm{dust} \sim 67\,M_\oplus$ in B40 and $\sim43\,M_\oplus$ in B84. The compact "DSHARP" model predicts higher masses of $\sim173\,M_\oplus$ and $\sim126\,M_\oplus$, respectively. 

\item At a spatial resolution of $\sim11$~au, we observe uniform maximum grain sizes within individual rings and similar levels of grain growth between B40 and B84. Combined with our measurement of the grain size distribution index $q \sim 3.5$, which aligns with expectations for a steady-state collisional fragmentation cascade \citep{2012Birnstiel}, these results strongly suggest that collisional fragmentation or bouncing, rather than radial drift, acts as the primary growth barrier in GM Aur.
\end{itemize}

\section*{Data availability}
The ALMA 1.1\,mm and 2.1\,mm observations of GM\,Aur (project codes 2017.1.01151.S and 2018.1.01230.S) are publicly available at \url{https://zenodo.org/records/3628656}. We refer to the Molecules with ALMA at Planet-forming Scales (MAPS) collaboration \citep{2021ObergMAPS, sierra2021molecules} for the availability of the ALMA Band~3 (2.7\,mm) and Band~6 (1.4\,mm) datasets. The ALMA Band~7 (0.82\,mm; 2021.1.00138.S) and the VLA Ka-band (9.1\,mm; 20B-062, 20A-211) data are available upon request.

\begin{acknowledgements} We thank the referee for an insightful report. 
A.R. has received funding from the Royal Society through a University Research Fellowship grant number URF\textbackslash R1\textbackslash 241791. GA and MO are financially supported by grants PID2023-146295NB-I00 and CEX2021-001131-S, funded by
MCIN/AEI/ 10.13039/501100011033 and by ERDF/EU. CC-G acknowledges support from DGAPA-PAPIIT project IG101224. H.J. acknowledges support by the German Aerospace Center (DLR) and the Federal Ministry for Economic Affairs and Energy (BMWi) through program 50OR2513 'RAP'. T.B. acknowledges funding from the European Union under the European Union's Horizon Europe Research and Innovation Programme 101124282 (EARLYBIRD) and funding by the Deutsche Forschungsgemeinschaft (DFG, German Research Foundation) under Germany's Excellence Strategy - EXC-2094 - 390783311. Views and opinions expressed are, however, those of the authors only and do not necessarily reflect those of the European Union or the European Research Council. Neither the European Union nor the granting authority can be held responsible for them.
\end{acknowledgements}


\bibliographystyle{aa}
\bibliography{bibliography}

\begin{appendix}

\section{Lower-resolution (0.22") dataset}
\label{app:low_res_data}
Besides the ALMA Band 4, Band 6, and VLA Ka Band observations of GM Aur presented in Sec.~\ref{sec:data}, additional archival ALMA data are available. We summarize these observations in Table~\ref{tab:observations}, together with their project codes and central frequencies. As shown in the third column of Table~\ref{tab:observations}, these data provide broader and more densely sampled wavelength coverage, with ALMA Band 3 (2.7 mm), an additional Band 6 dataset at 1.4 mm, and one Band 7 observations at 0.82 mm.
We do not include these observations directly in the modeling of the dust properties of GM Aur because their spatial resolution is insufficient to resolve the dust substructures that we aim to characterize. Instead, we use these lower-resolution observations to derive informative priors for the higher-resolution analysis through the "double-resolution" approach described in Sec.~\ref{ssec:double}.

Here we describe the data reduction and imaging procedures adopted to construct this lower-resolution dataset.
We note that archival Band 9 observations of GM Aur are also available (2016.1.00565.S). However, these data have an even coarser spatial resolution ($>0.3''$), and we exclude them from our analysis. This also avoids potential contamination from emission arising above the disk midplane, as the innermost ring of GM Aur is known to be vertically extended \citep{2025Jiang}.

\begin{table*}[h!]

\caption{Observations of GM Aur included in the lower-resolution SED modeling. \label{tab:observations}} 
\centering
\begin{tabular}{cccccccc}
Project Code & Band & $\nu/\lambda$ [GHz/mm] &Robust (1) & $\delta$  (2) &  Rms  [mJy/beam] (3) & Flux [mJy] (4) & MRS (5) \\
\hline
\hline
2018.1.01055.L\tablefootmark{a}           & ALMA 3     & 100/ 2.7 & -1 & 5\% & 0.018 & 19.01 $\pm$ 0.02 & 18.9"\\
2018.1.01055.L\tablefootmark{a}           & ALMA 6     & 220/ 1.4 & -1& 10\% & 0.080 & 277.8 $\pm$ 0.7 & 5.6"\\
2021.1.00138.S\tablefootmark{b}           & ALMA 7     & 364/ 0.82 & -1& 10\% & 0.317& 584 $\pm$ 1 & 4.1" \\

\hline
2017.1.01151.S,  & \multirow{2}{*}{ALMA 6} & \multirow{2}{*}{260/ 1.1} & \multirow{2}{*}{1.5} & \multirow{2}{*}{10\%} & \multirow{2}{*}{0.011} & \multirow{2}{*}{264.1 $\pm$ 0.8} & \multirow{2}{*}{3.2"} \\
2018.1.01230.S \tablefootmark{c, d} & & &  \\
2017.1.01151.S\tablefootmark{c, d} & ALMA 4 & 145/ 2.1 & 1.5 & 5\% & 0.012 & 54.8 $\pm$ 0.7 & 5.0" \\
20B-062, 20A-211\tablefootmark{d} & VLA Ka & 33/ 9.1 & 2 & 10\% & 0.001 & 0.68 $\pm$ 0.02 & 4.3" \\
\end{tabular}
\tablefoot{
(1) Robust parameter adopted while \texttt{tclean}ing with \texttt{Briggs} weighting. (2) Fractional flux calibration uncertainty. (3) With beam = 0.22" x 0.22", 0 deg.(4) Uncertainties do not include the flux calibration uncertainty. (5) Defined as in Eq. 7.6 of \citet{ALMA2023}: MRS $\approx 0.983 \lambda/\mathrm{L}_5$, where $\mathrm{L}_5$ is the 5th percentile of the uv-distance of the most compact array configuration.\\
\tablefoottext{a}{From \citet{sierra2021molecules}.}
\tablefoottext{b}{From the ALMA archive. } 
\tablefoottext{c}{From \citet{huang2020multifrequency}.}
\tablefoottext{d}{Also included in higher-resolution SED modeling.}

}
\end{table*}

\paragraph{Observations and data reduction.}
The details of the observations and data reduction for the Band 3 and Band 6 data from project 2018.1.01055.L are described in \citet{sierra2021molecules}. We note that the 1.4 mm Band 6 observations from project 2018.1.01055.L appear to have a higher flux than the 1.1 mm observations adopted in our higher-resolution analysis (Table \ref{tab:observations}). We verified that this discrepancy is not due to missing flux in the 1.1 mm data. We also tested the impact of rescaling the 1.4 mm flux to the lower value reported by \citet{Painter}, finding no meaningful changes in our results.

The Band 7 observations from project 2021.1.00138.S (P.I.~Cleeves, I.) were downloaded from the ALMA archive and pipeline-calibrated and self-calibrated by the European ARC at ESO. The data were observed in Cycle 8 with baseline lengths ranging from 15 m to 1.3 km.

\paragraph{Imaging and radial profiles.}
As for the higher-resolution dataset, we imaged the observations using the \texttt{tclean} task in \texttt{CASA} v6.5.4.9. We adopted the \texttt{mtmfs} algorithm for the Band 3 observations and the \texttt{multiscale} deconvolver for the higher-frequency data. All images were cleaned within an elliptical mask whose orientation and aspect ratio were matched to the continuum emission. For the multiscale deconvolution, we adopted scale sizes of 0, 1, 3, and 5 times the synthesized beam. The common angular resolution achievable across the datasets was limited by the Band 3 data to $0.22''$. To approach this common resolution, we adopted \texttt{Briggs} weighting with the robust parameters listed in Table~\ref{tab:observations}. We followed the same procedure adopted for the higher-resolution observations to derive the radial intensity profiles. 
We report the fractional flux calibration uncertainty adopted for each data in the last column of Table~\ref{tab:observations}. The radial profiles can be seen in Fig. \ref{fig:intensity_low_D90}.

\section{Effect of asymmetries in the radial profile}
\label{app:asym}
\begin{figure}[h!]
  \centering
  \includegraphics[width=0.48\textwidth]{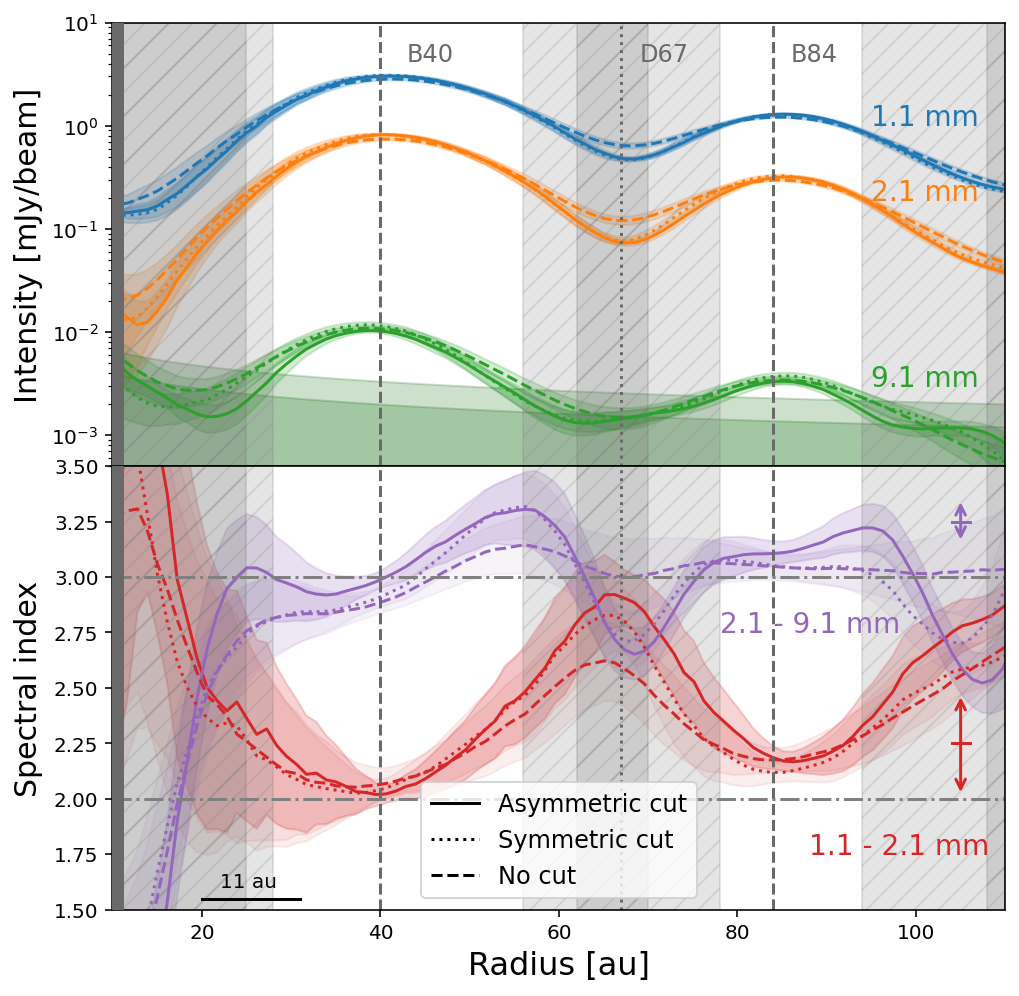}
  \caption{Top panel: Radial intensity profiles of the continuum images of GM Aur at 1.1 mm (ALMA Band 6, in blue), 2.1 mm (ALMA Band 4, in orange), and 9.1 mm (VLA Ka band, in green). The continuous lines show the profiles obtained by azimuthally averaging the emission within 20$^\circ$ of the disk major axis on the North-East side ("asymmetric cut"). The dotted lines show the profiles obtained by averaging within 20$^\circ$ of the disk major axis on both the North-East and South-West sides ("symmetric cut"). Finally, the dashed lines correspond to the profiles averaged over the full azimuthal extent of the disk ("no cut"). Bottom panel: Radial spectral index profiles of the continuum images of GM Aur between 1.1 mm and 2.1 mm (in red), and between 2.1 mm and 9.1 mm (in purple). Annotations are as in Fig. \ref{fig:intensity}.}
  \label{fig:radial_SYMM}  
    
\end{figure}

Fig. \ref{fig:radial_SYMM} shows the radial intensity profiles and corresponding spectral index profiles of the continuum emission of GM Aur at 1.1 mm (ALMA Band 6), 2.1 mm (ALMA Band 4), and 9.1 mm (VLA Ka band), obtained using different choices of azimuthal averaging. In particular, the \emph{continuous} lines show the profiles obtained by azimuthally averaging the emission within 20$^\circ$ of the disk major axis on the North-East side (“asymmetric cut”). The \emph{dotted} lines show the profiles obtained by averaging within 20$^\circ$ of the disk major axis on both the North-East and South-West sides (“symmetric cut”). Finally, the \emph{dashed} lines correspond to profiles averaged over the full azimuthal extent of the disk (“no cut”).

These three choices are motivated by the observed azimuthal asymmetries in the 40 au ring along the major axis at all three wavelengths. The asymmetry is strongest at 9.1 mm, with $\sim$18\% higher brightness on the South-West (SW) side compared to the North-East (NE) side. At 1.1 mm, the asymmetry is smaller but still present, with an 8\% increase on the SW side. In contrast, the 2.1 mm observations show a slightly brighter NE side, though not statistically significant \citep{huang2020multifrequency}. Consequently, at 1.1 mm and 9.1 mm, the radial profile derived with the asymmetric cut yields lower intensities, while at 2.1 mm it produces a slightly brighter profile. A clear trend is that averaging over the full azimuthal extent reduces the effective spatial resolution of the profiles: the peak intensities of the rings decrease, while the signals in the gaps increase due to beam smearing.

\begin{figure}[h!]
  \centering
  \includegraphics[width=0.48\textwidth]{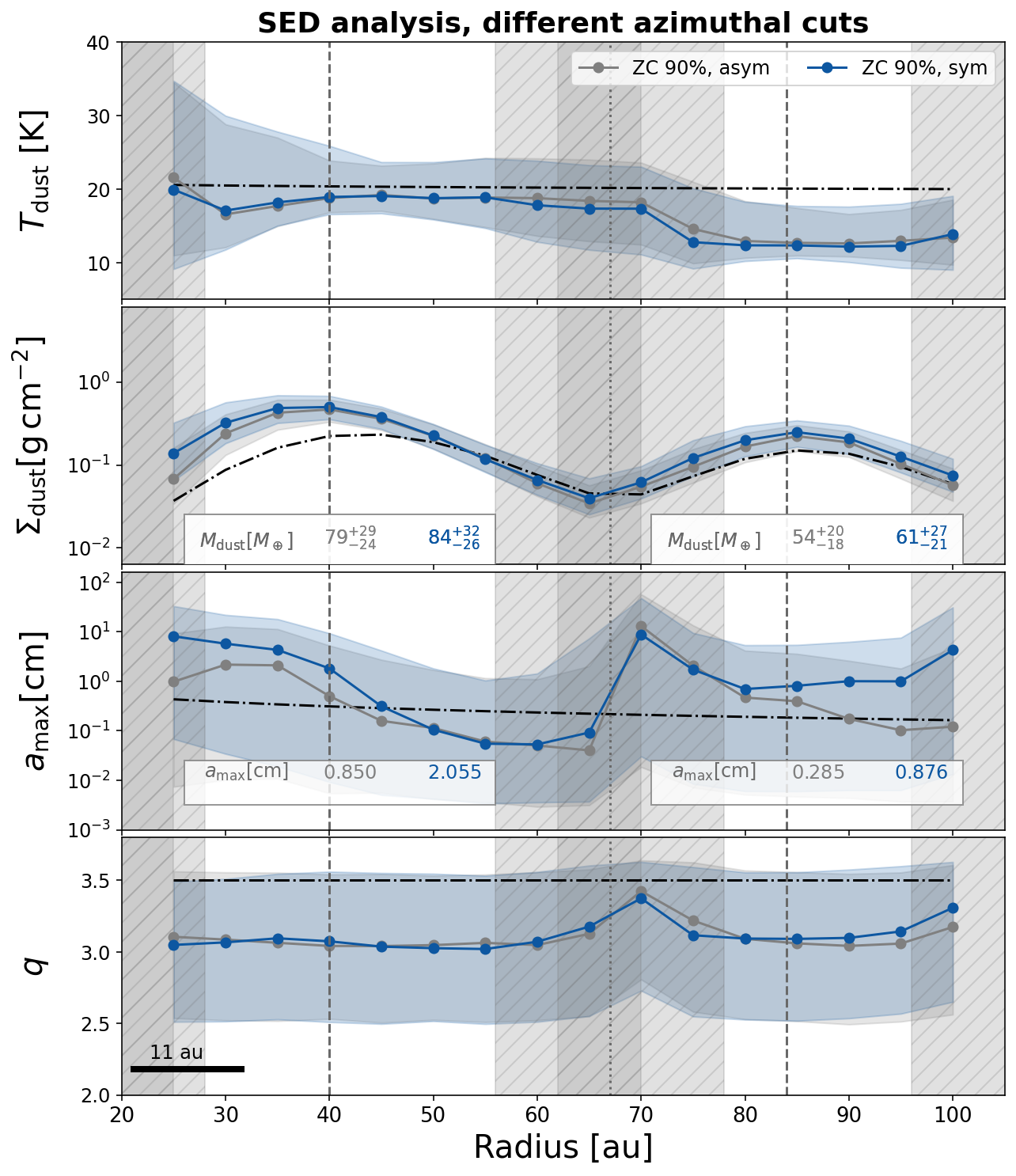}
   \caption{Dust temperature $T_\mathrm{dust}$ (first row), surface density $\Sigma_\mathrm{dust}$ (second row), maximum grain size $a_\mathrm{max}$ (third row), and slope of the particle size distribution $q$ (fourth row) measured from radial SED modeling of GM Aur assuming a dust mixture with "Zubko" carbons and 90\% porosity (Sec. \ref{sec:multiwave}).  
  We show the results obtained by modeling the radial profiles obtained by azimuthally averaging the emission within 20$^\circ$ of the disk major axis on the North-East side (in gray, asymmetric cut) or on both the North-East and South-West sides (in blue, symmetric cut).
  Annotations are as in Fig. \ref{fig:results}. \label{fig:sed_sym}  }

\end{figure}

The spectral indices between 2.1 mm and 9.1 mm differ significantly between the asymmetric and symmetric profiles. This is caused by the opposite effects of the azimuthal asymmetries: the asymmetric cut reduces the brightness of the 9.1 mm profile while increasing the 2.1 mm brightness, resulting in a higher spectral index. However, these differences are within the flux calibration uncertainties and do not result in different inferred dust properties. As shown in Fig. \ref{fig:sed_sym}, the dust parameters derived from SED modeling of the symmetric radial profiles are consistent within errors with those obtained from the asymmetric cut.

\section{Dust mixtures' opacities}
\label{app:dust}

\begin{figure*}[h!]
\centering
\begin{minipage}{0.67\textwidth}
  \includegraphics[width=\linewidth]{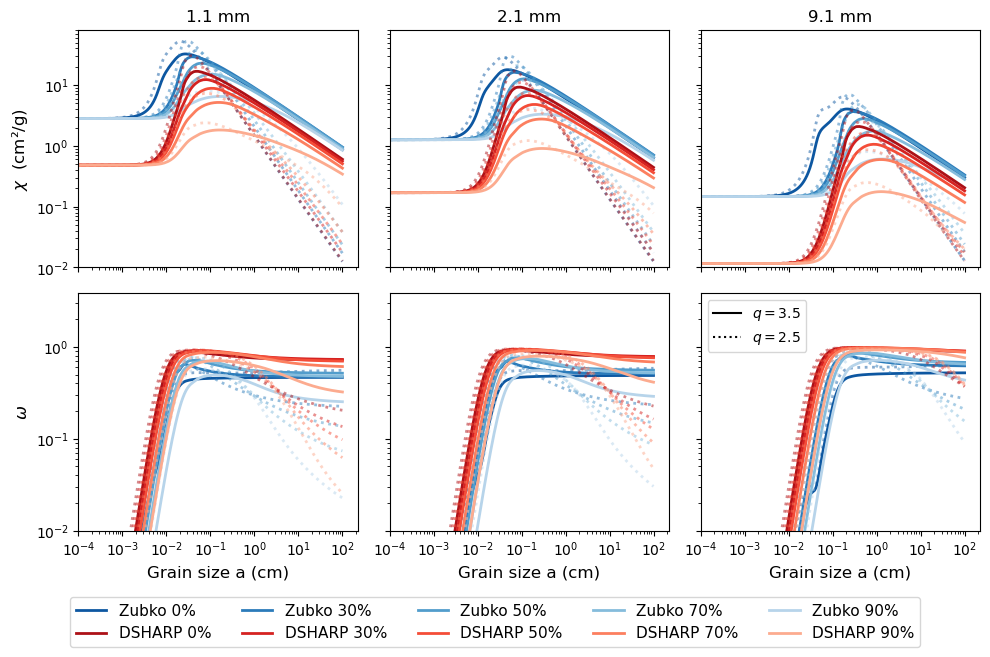}
\end{minipage}
\hfill
\begin{minipage}{0.3\textwidth}
  \caption{Total opacity, $\chi_\nu = \kappa_\nu^\mathrm{a} + \kappa_\nu^\mathrm{s, \, eff}$ (top row), and albedo, $\omega_\nu = \kappa_\nu^\mathrm{s, \,eff}/\chi_\nu$ (bottom row), for bare spherical grains are shown as a function of the maximum grain size. The three columns correspond to wavelengths of 1.1 mm (left), 2.1 mm (center), and 9.1 mm (right), representative of ALMA Band 6, ALMA Band 4, and VLA Ka band. The optical properties of the "Zubko" dust mixture are shown in blue, while those of the "DSHARP" mixture are shown in red. The effect of porosity is indicated by a color gradient, with darker shades corresponding to compact grains and lighter shades to increasingly porous grains. Results are presented for two grain size distribution slopes, $q = 2.5$ (dotted lines) and $q = 3.5$ (solid lines; see Eq.~\ref{eq:ktot}).}
  \label{fig:opacities}
\end{minipage}
\end{figure*}

Fig. \ref{fig:opacities} shows the total opacity $\chi = \kappa_\mathrm{abs} + \kappa_\mathrm{sca}$ (top row) and albedo $\omega = \kappa_\mathrm{scat}/\chi$ (bottom row) for bare spherical grains as a function of the maximum grain size. The three columns correspond to wavelengths of 1.1 mm (left), 2.1 mm (center), and 9.1 mm (right), representative of ALMA Band 6, ALMA Band 4, and VLA Ka band. In each panel, we show the optical properties for the dust compositions assumed in this work and introduced in Sec.~\ref{ssec:composition}: "DSHARP" and "Zubko". For each composition, a fading colormap illustrates the effect of increasing porosity, with darker shades corresponding to more compact grains.

The optical properties are computed by first mixing different elemental inclusions, whose optical constants (i.e., complex refractive indices) have been measured either through IR spectroscopy of the ISM or via UV absorption of background sources in the ISM, following the volume fractions reported in Table \ref{tab:composition}. To construct compact mixtures, we adopt the Bruggeman mixing rule, assuming that the various components are randomly distributed within the grain matrix. 
Porosity is then introduced by embedding these inclusions within a vacuum matrix using the Maxwell–Garnett mixing rule. Finally, the \texttt{get$\_$smooth$\_$opacities} routine of \texttt{dsharp$\_$opac} \citep{Birnstiel2018} applies Mie theory \citep{Mie} to compute the absorption and scattering opacities of the resulting grains.
The Python code used to generate the opacity tables, as well as the tables of absorption and scattering opacities computed on a smooth grid of maximum grain sizes (without extrapolation to larger sizes), are publicly available at:\url{https://github.com/emviscardi/DustOpacities}. We note that \citet{1996ZubkoCOMPOSition} measured the optical properties of amorphous carbon over a wavelength range from $\sim 0.05~\mu\text{m}$ to $\sim 2~\text{mm}$. Outside of this range, we extrapolated the optical properties using the default second-order extrapolation method in \texttt{dsharp\_opac}.

To produce Fig. \ref{fig:opacities}, we then averaged these grids of size-dependent opacities over the mass distribution up to the maximum grain size as in Eq. \ref{eq:ktot}, assuming a slope of the grain size distribution $q$ equal to 2.5 for the "DSHARP" dust composition and 3 for the others, given the results of our fits suggest that these are the preferred values.

\begin{table}[h!]

\caption{Volume fraction composition of the dust mixtures considered in this paper. \label{tab:composition}} 
\centering
\begin{tabular}{lccc}
 &"DSHARP" & "Zubko"\\
\hline
Water ice\tablefootmark{a}           & 36.42\%     & 36.42\% \\
Astronomical silicates\tablefootmark{b}              &16.70\%  & 16.70\% \\
Troilite\tablefootmark{c}      &2.58\%&2.58\%\\
Complex organic carbons\tablefootmark{d}         & 44.30\% &   0\%\\
Simple carbons\tablefootmark{e}  & 0\% &  44.30\% \\

\end{tabular}
\tablefoot{
\tablefoottext{a}{From \citet{warren2008optical}.}
\tablefoottext{b}{From \citet{draine2003interstellar}.}
\tablefoottext{c}{From \citet{henning1996dust}.}
\tablefoottext{d}{Originally from \citet{pollack1994composition}, later adopted in \citet{henning1996dust} and \citet{Birnstiel2018}.}
\tablefoottext{e}{From \citep{1996ZubkoCOMPOSition}, BE sample.}
}
\end{table}

\section{"High-" resolution modeling ("DSHARP" 0\% case)}
\label{app:high-res}

\begin{figure}[h!]
\centering

  \includegraphics[width=0.48\textwidth]{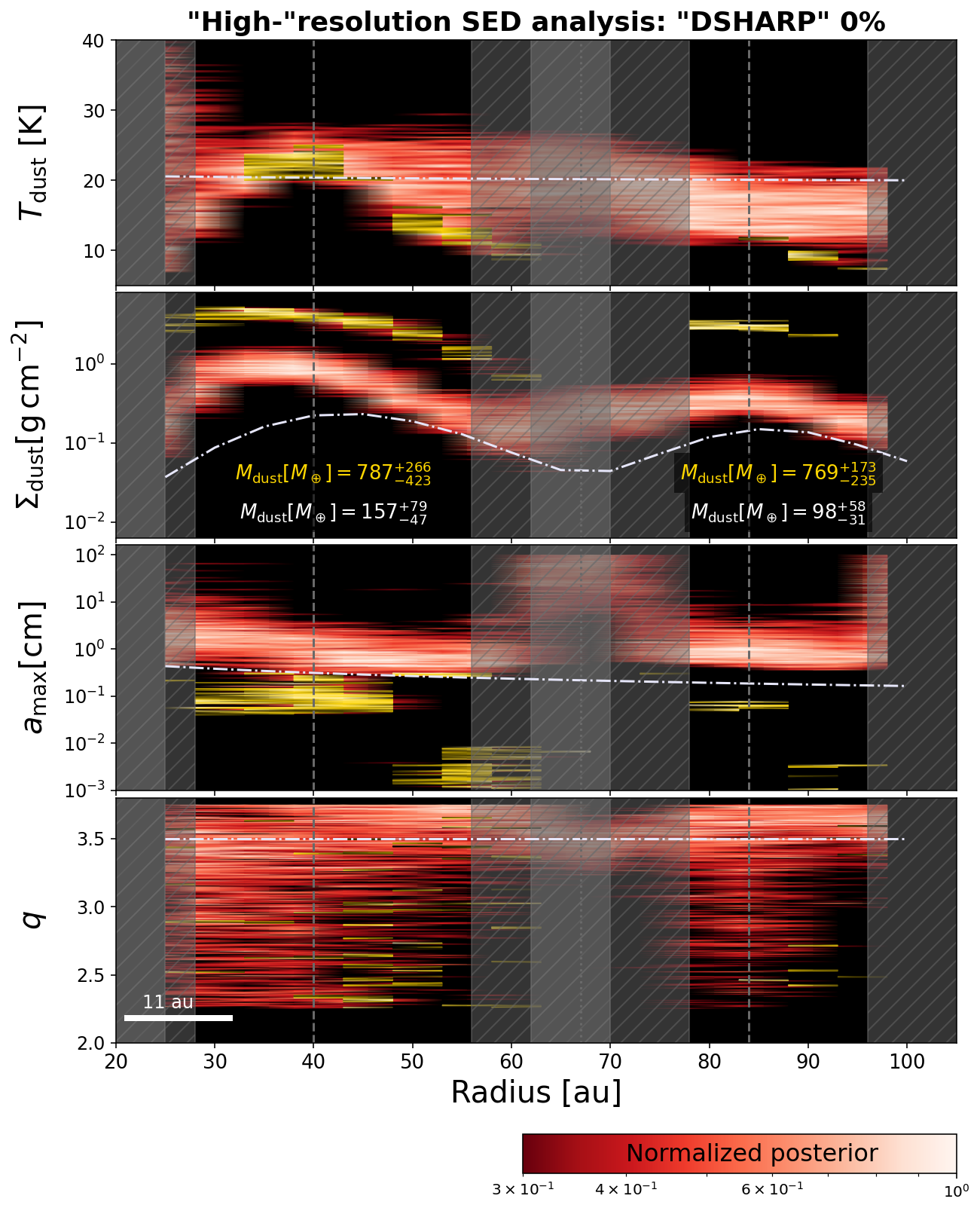}
  \caption{Dust temperature $T_\mathrm{dust}$ (first row), surface density $\Sigma_\mathrm{dust}$ (second row), maximum grain size $a_\mathrm{max}$ (third row), and slope of the particle size distribution $q$ (fourth row) measured from radial SED modeling of the high-resolution (0.07") observations of GM Aur (Table \ref{tab:highres_observations}) assuming a compact dust mixture with "DSHARP" carbons (DC 0\%). In yellow, we highlight the "small-grains" solution. Annotations are as in Fig. \ref{fig:results}. \label{fig:SingleD0}}
 \vspace{-0.5cm}
  
\end{figure}

Fig. \ref{fig:SingleD0} shows the dust properties obtained from SED modeling of the three higher-resolution (0.07") observations of GM Aur, at wavelengths of 1.1, 2.1, and 9.1 mm (Table \ref{tab:highres_observations}). Without prior information provided by the broadband, lower-resolution dataset through the "double-resolution" analysis, the model yields two distinct solutions. The first is characterized by centimeter grains and dust surface densities of $\sim1\,\mathrm{g\,cm^{-2}}$. The second, highlighted in yellow, yields $a_\mathrm{max}\sim 100 \, \mu$m, higher dust surface densities reaching $\sim10,\mathrm{g,cm^{-2}}$, and lower dust temperatures.

\begin{figure}[h!]
\centering

  \includegraphics[width=0.50\textwidth]{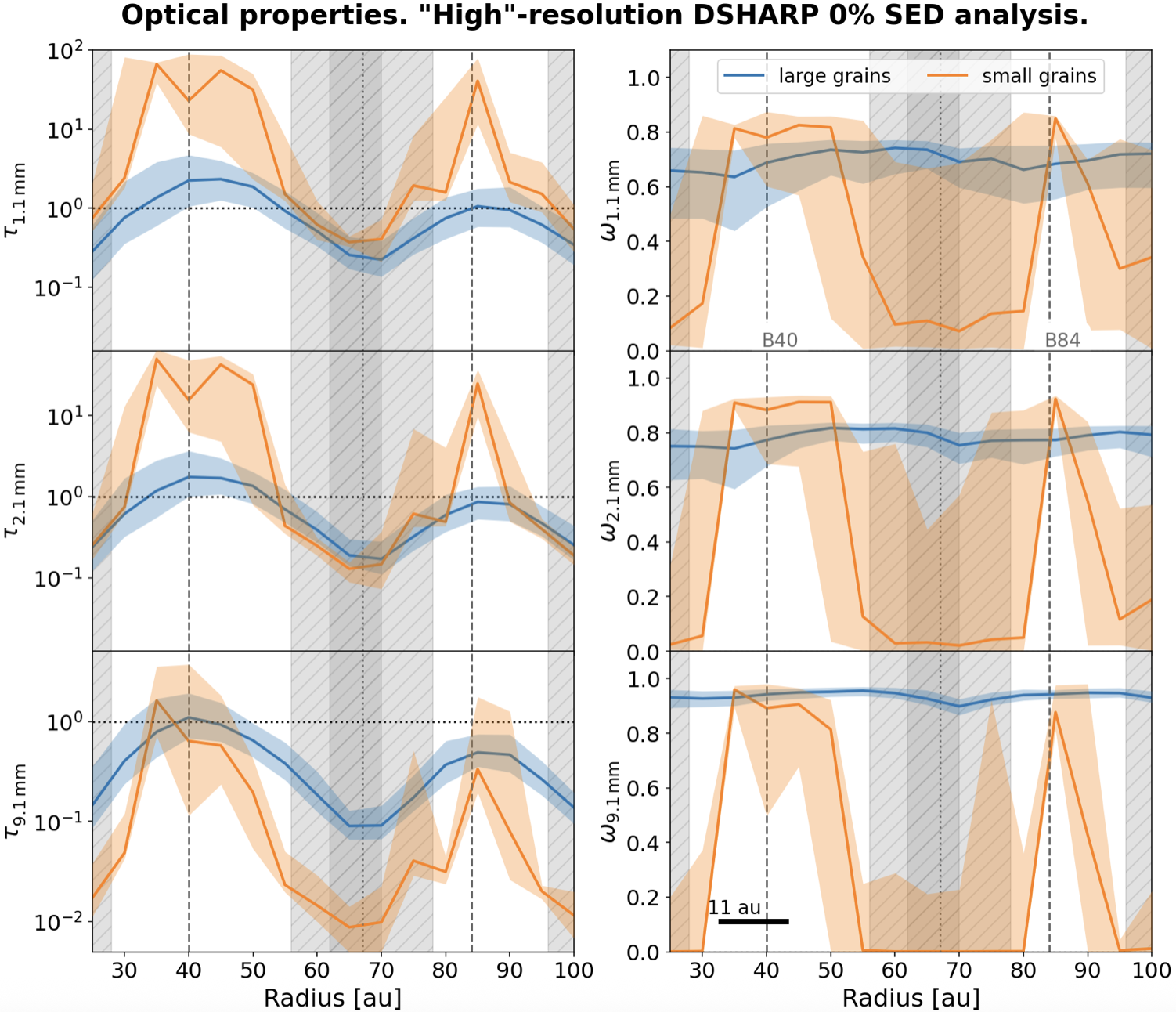}
  \caption{Total optical depth, $\tau_\nu = \tau^\mathrm{a}_\nu + \tau_\nu^\mathrm{s,\, eff}$ (left), and albedo, $\omega_\nu = \kappa_\nu^\mathrm{s,\, eff}/\chi_\nu$ (right) measured from radial SED modeling of the high-resolution observations of GM Aur (Table \ref{tab:highres_observations}) assuming a compact dust mixture with "DSHARP" carbons (DC 0\%). The three rows correspond to wavelengths of 1.1 mm (top), 2.1 mm (middle), and 9.1 mm (bottom), representative of ALMA Band 6, ALMA Band 4, and VLA Ka band. Annotations are as in Fig. \ref{fig:opticaldepth}.}
 \vspace{-0.5cm}
  \label{fig:OpacitySingleD0}
\end{figure}

The dust temperatures inferred by the small-grains solution are consistent with the brightness temperature of the ALMA Band 6 observations (Fig.~\ref{fig:intensity}), as expected if the 1.1 mm emission is highly optically thick. Indeed, the optical properties predicted by this SED analysis (Fig. \ref{fig:OpacitySingleD0}) reveal that the small-grains solution yields optical depths exceeding 100 at both 1.1 and 2.1 mm. Such high optical depths are difficult to reconcile with the azimuthal asymmetries observed in the rings of GM Aur (Fig.~\ref{fig:obs}), which would be strongly suppressed if the emission were completely optically thick.

\section{"Low-"resolution modeling ("DSHARP" 0\% case)}
\label{app:low_res}
\begin{figure}[h!]
\centering
\includegraphics[width=0.46\textwidth]{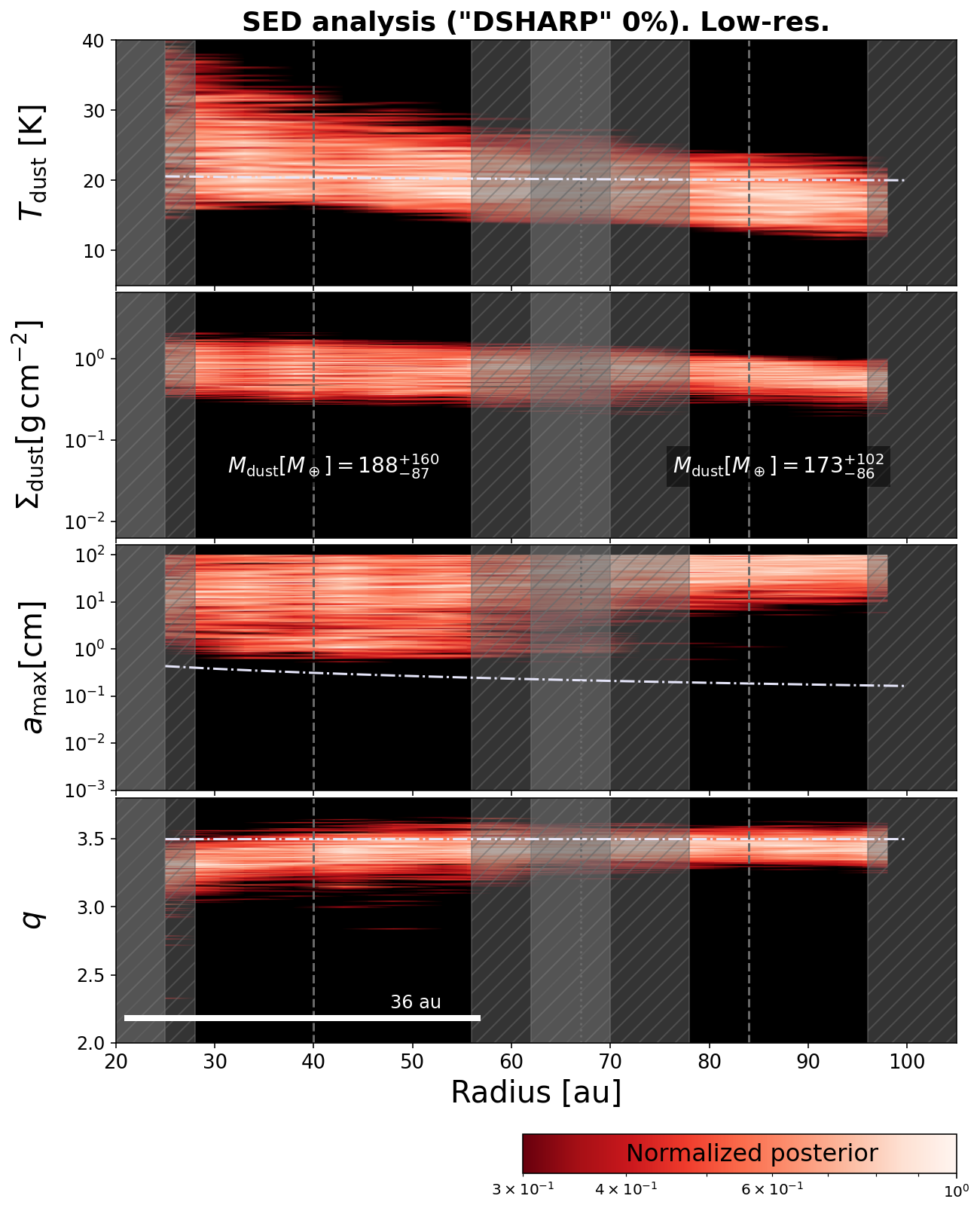}
\includegraphics[width=0.46\textwidth]{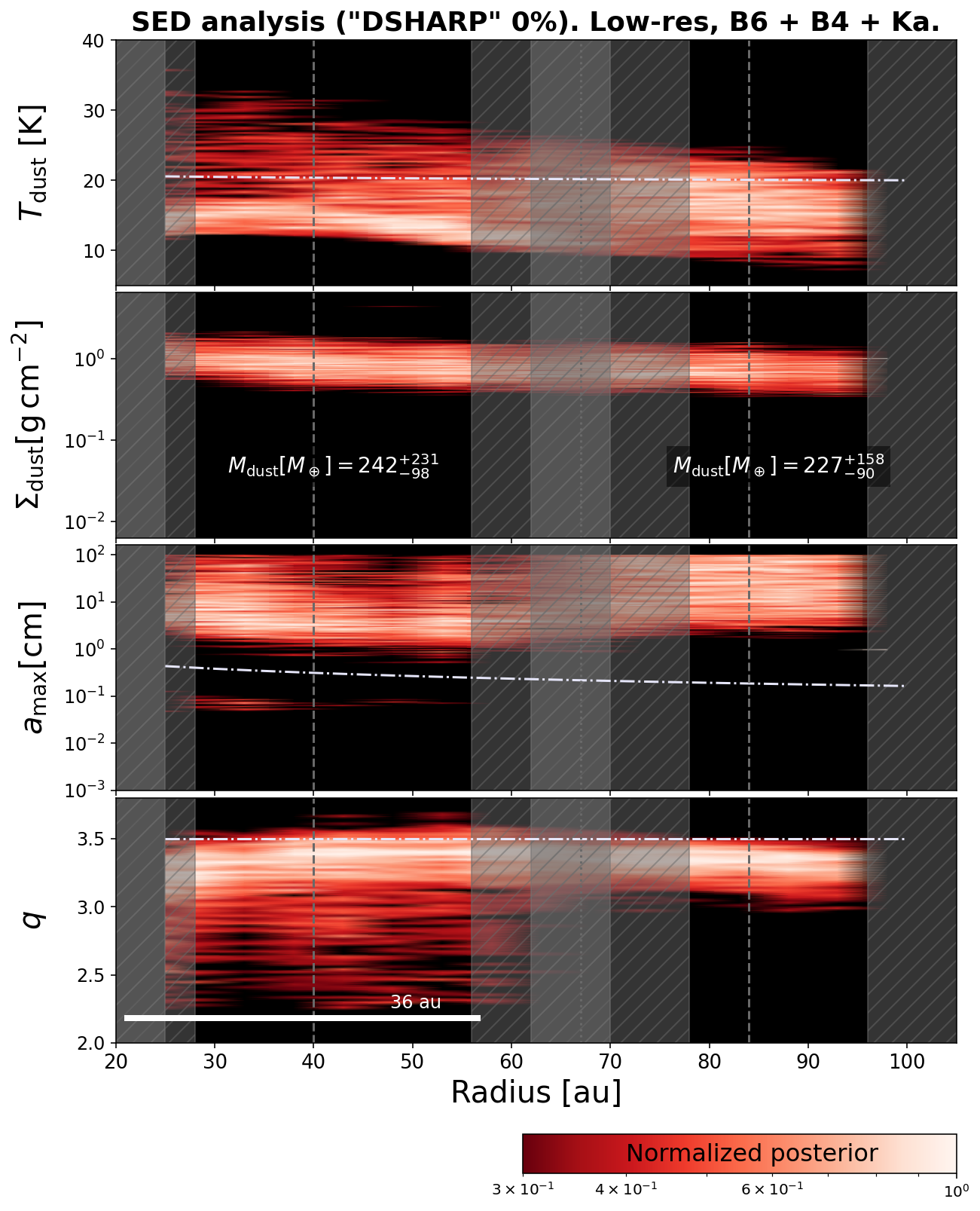}
  \caption{Dust temperature $T_\mathrm{dust}$ (first row), surface density $\Sigma_\mathrm{dust}$ (second row), maximum grain size $a_\mathrm{max}$ (third row), and slope of the particle size distribution $q$ (fourth row) measured from radial SED modeling of the lower-resolution (0.22") observations of GM Aur assuming a compact dust mixture with "DSHARP" carbons (DC 0\%). The top plot shows the results obtained by modeling all the observations in Table \ref{tab:observations}, the bottom by modeling ALMA Band 6, ALMA Band 4, and VLA Ka Band observations convolved to a spatial resolution of 0.2". Annotations are as in Fig. \ref{fig:results}. \label{fig:LowD0}}
 \vspace{-0.8cm}
\end{figure}
The top plot in Figure~\ref{fig:LowD0} shows the dust properties obtained from modeling broadband, multi-wavelength observations of GM Aur convolved to a common resolution of $0.22''$ (Table~\ref{tab:observations}). Specifically, we show the results obtained assuming a compact dust mixture with "DSHARP" carbonaceous grains (DC 0\%). By comparing these results with those obtained from the highest-resolution observations alone (Fig.~\ref{fig:SingleD0}), we can investigate the effects of lower angular resolution and broader wavelength coverage on the inferred dust properties.

The broader wavelength coverage of the lower-resolution dataset, spanning from 0.8 to 9 mm, yields better-constrained dust properties than the higher-resolution dataset, which spans from 1.1 to 9 mm. In particular, the "small-grains" solution identified when modeling only the highest-resolution observations (Fig.~\ref{fig:SingleD0}), which predicts higher dust masses, lower dust temperatures, and exceptionally high optical depths (Fig.~\ref{fig:OpacitySingleD0}), is no longer present when the full lower-resolution dataset is modeled. Because the absorption opacity of small grains peaks at short wavelengths, the additional 0.8 mm observations provide a strong constraint on this solution and rule out the small-grain branch.

To verify that the disappearance of this solution is driven by the broader wavelength coverage rather than by the lower angular resolution, we repeated the analysis using only the $0.22''$-resolution ALMA Band 6 and Band 4 and VLA Ka-band observations. The resulting dust properties, shown in the bottom plot in Fig.~\ref{fig:LowD0}, still exhibit the two-branch solution. This demonstrates that the inclusion of the observations at the additional wavelengths, rather than the lower angular resolution alone, is responsible for breaking the degeneracy and providing tighter constraints on the dust properties.

This result might suggest that sacrificing spatial resolution to obtain broader wavelength coverage is advantageous for constraining the global dust properties. Yet, we note that the lower angular resolution smooths the radial variations of the dust properties across rings and gaps, severely limiting our ability to characterize the dust content of individual substructures. This effect is particularly evident in the dust surface density profile, which shows no clear signature of the ring substructures in the lower-resolution modeling. Still, we note that the total dust mass inferred from the low-resolution analysis remains consistent with that of the "large-grain" solution from the higher-resolution modeling, in agreement with the results of \citet{Viscardi2025} based on synthetic observations. To take advantage of the broader wavelength coverage of the lower-resolution observations while preserving high-resolution, we employ the "double-resolution" technique presented in Sec. \ref{ssec:double}.

\section{Results: "double-resolution" modeling }
\label{app:results}
\begin{figure*}
\centering

  \includegraphics[width=0.4\linewidth]{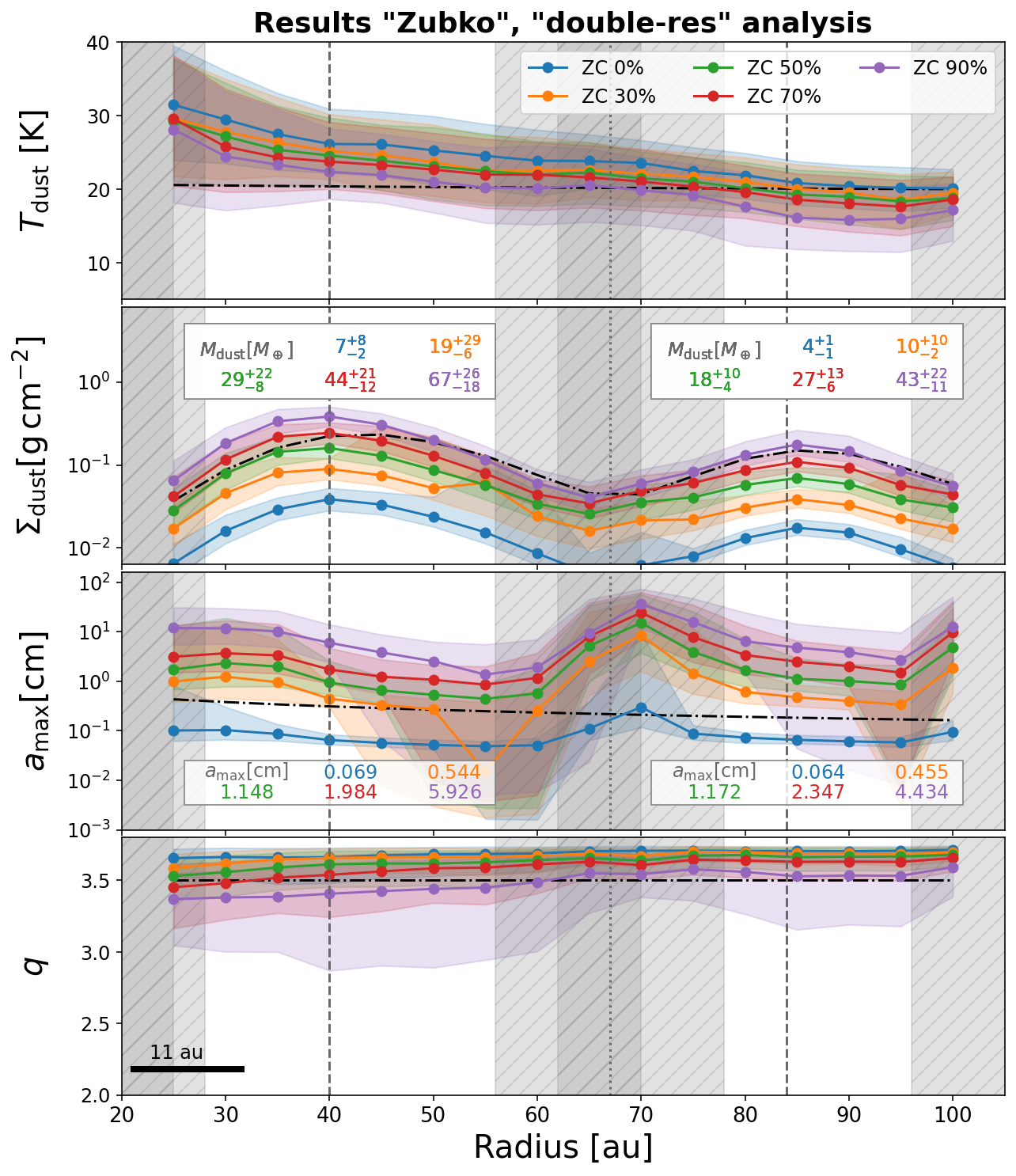}
  \includegraphics[width=0.58\linewidth]{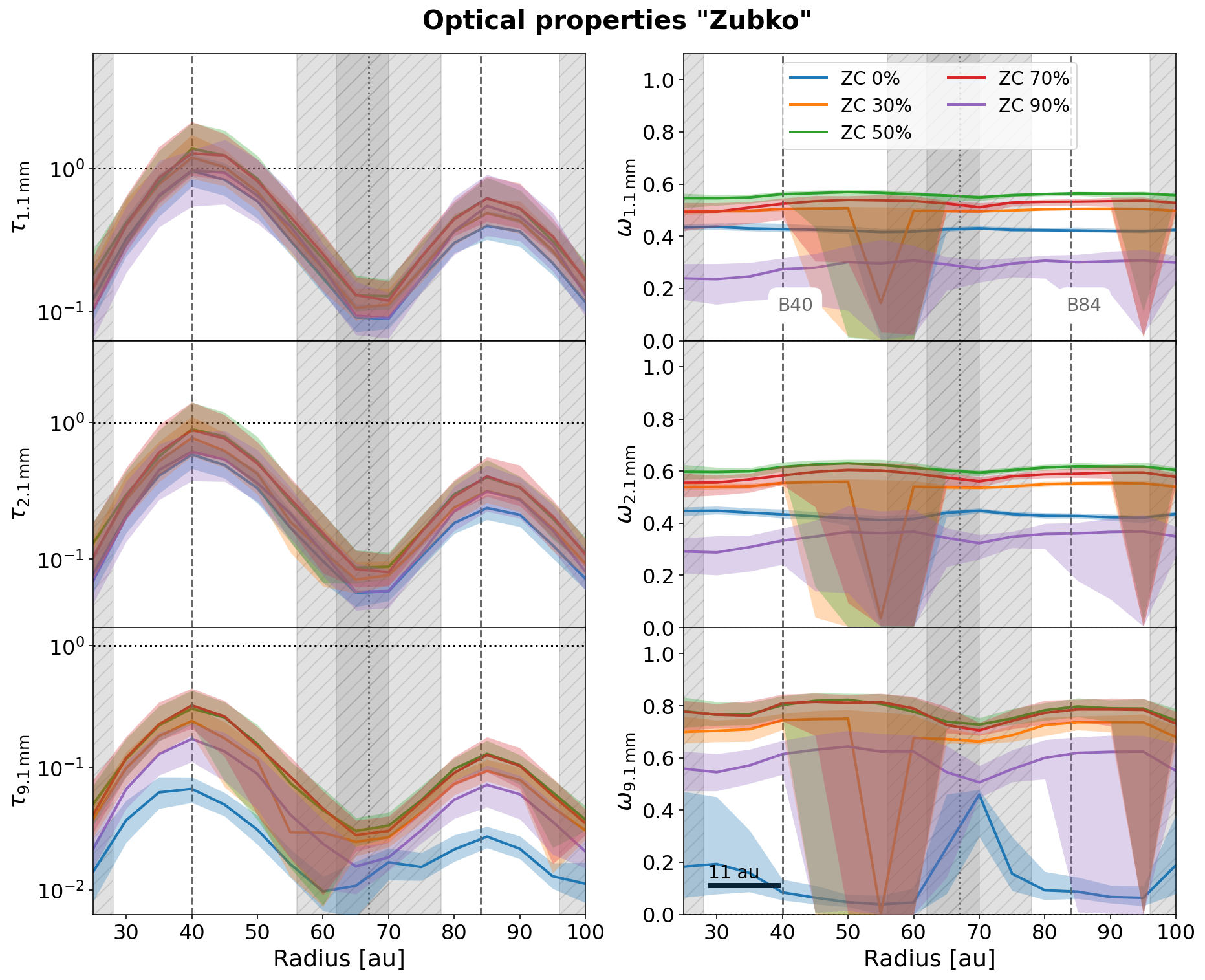}
    \includegraphics[width=0.4\linewidth]{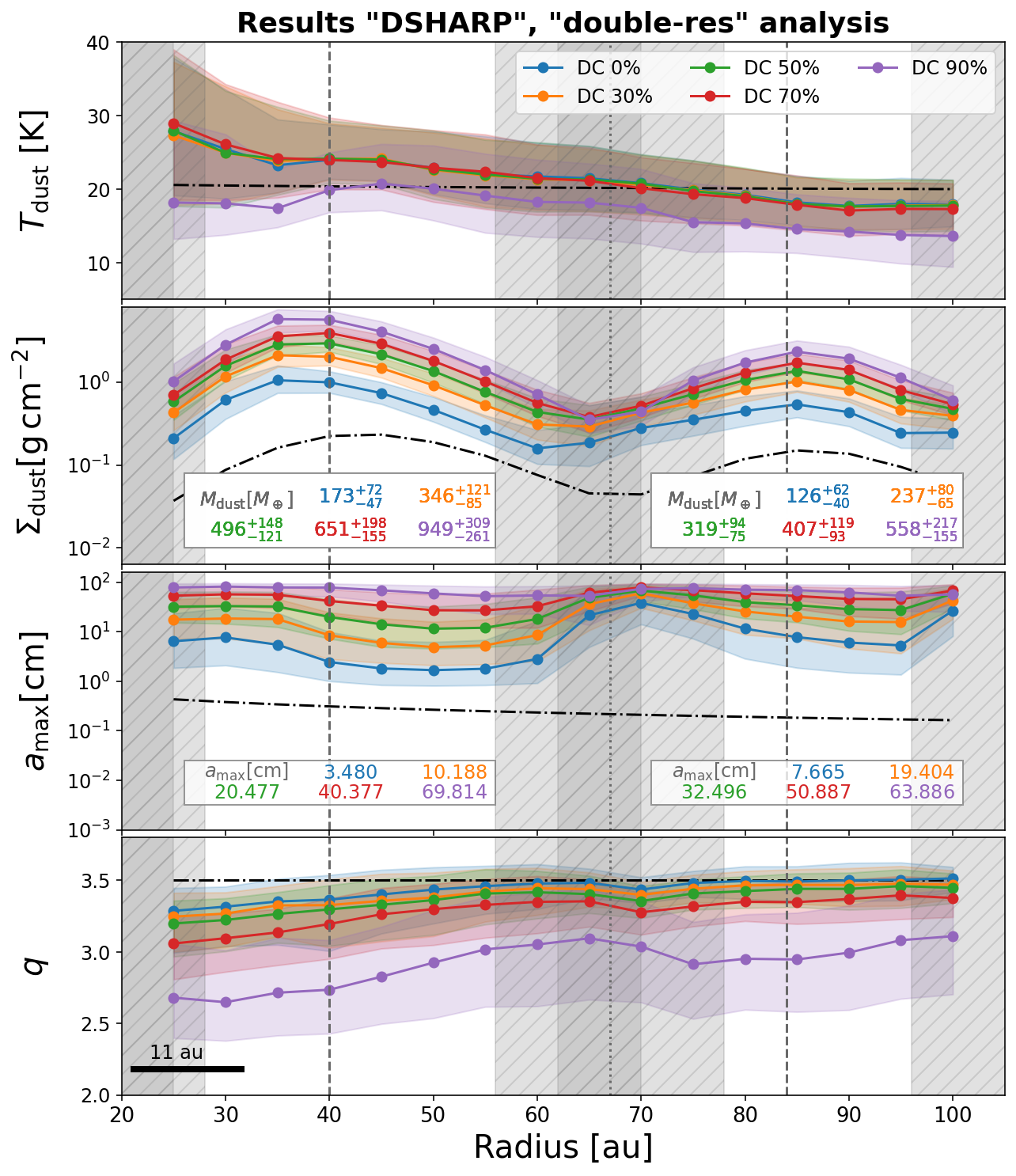}
  \includegraphics[width=0.58\linewidth]{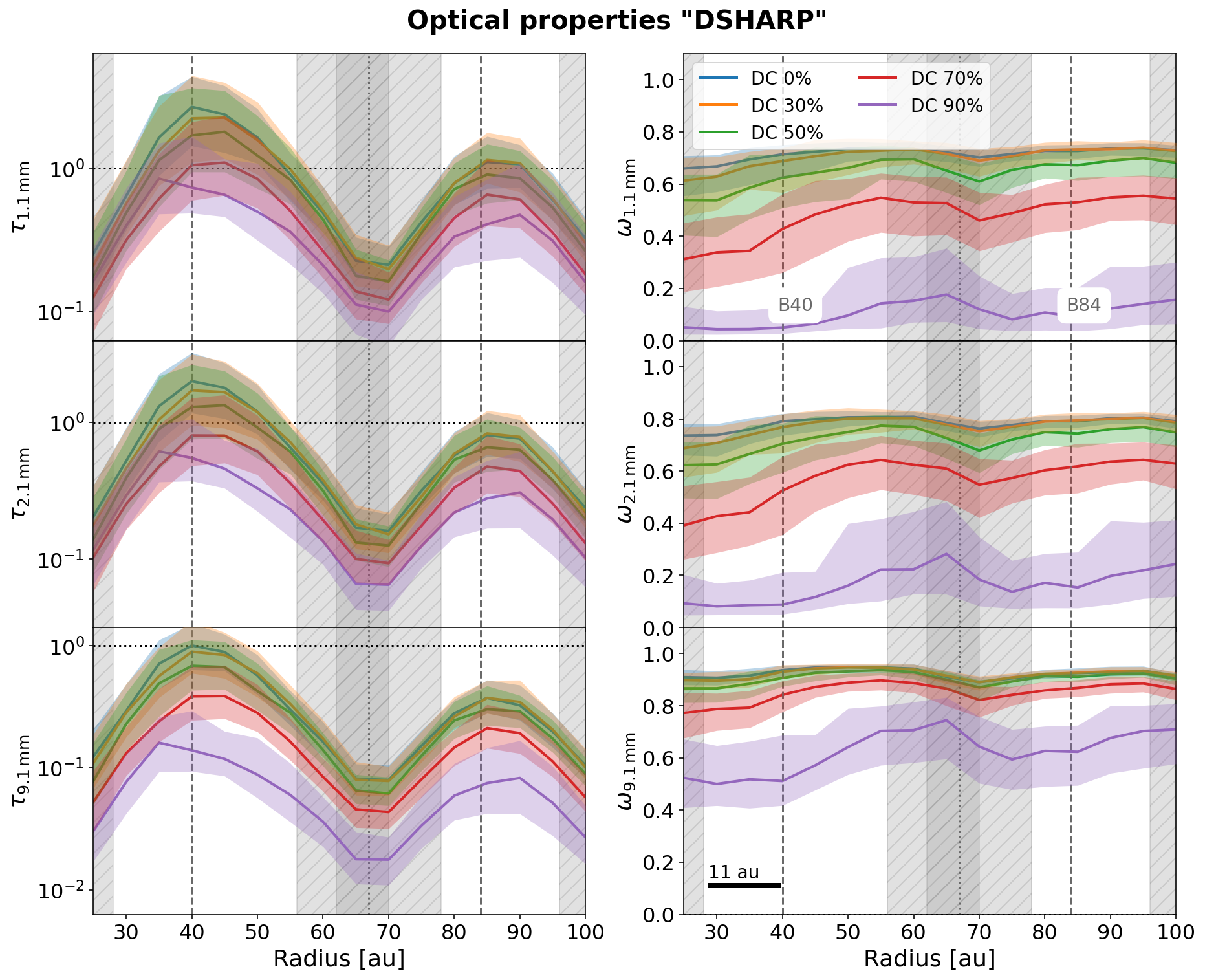}

  \caption{Dust properties (left) and optical properties (right) derived from "double-resolution" radial SED modeling of GM Aur (Sec. \ref{sec:multiwave}) assuming a dust mixture with "Zubko" (top) or "DSHARP" (bottom) carbons and the following porosity percentages: 0\% (blue), 30\% (orange), 50\% (green), 70\% (red), and 90\% (violet).
  \emph{Left}: Dust temperature $T_\mathrm{dust}$ (first row), surface density $\Sigma_\mathrm{dust}$ (second row), maximum grain size $a_\mathrm{max}$ (third row), and slope of the particle size distribution $q$ (fourth row). Annotations are as in Fig. \ref{fig:results}. \emph{Right:} Total optical depth, $\tau_\nu = \tau^\mathrm{a}_\nu + \tau_\nu^\mathrm{s,\, eff}$ (left), and albedo, $\omega_\nu = \kappa_\nu^\mathrm{s,\, eff}/\chi_\nu$ (right). The three rows correspond to wavelengths of 1.1 mm (top), 2.1 mm (middle), and 9.1 mm (bottom), representative of ALMA Band 6, ALMA Band 4, and VLA Ka band. In both plots, the solid lines represent the 50th percentile of the marginalized posterior probability distribution, while the shaded regions mark the 16th to 84th percentile range. \label{fig:results_all} }
\end{figure*}
The left plots in Fig. \ref{fig:results_all} show the marginalized posterior probability distributions for the dust temperature (first row), surface density (second row), maximum grain size (third row), and the slope of the particle size distribution (fourth row), derived from the "double-resolution" modeling of GM Aur assuming a "Zubko" or "DSHARP" dust mixture and the grid of porosity explored in this work. The solid lines represent the 50th percentile of the distribution, while the shaded regions mark the 16th to 84th percentile range. The right plot in Fig. \ref{fig:results_all} indicates the corresponding total optical depth and effective albedo profiles derived from these posterior distributions.

\begin{figure}
  \centering
  \includegraphics[width=\linewidth]{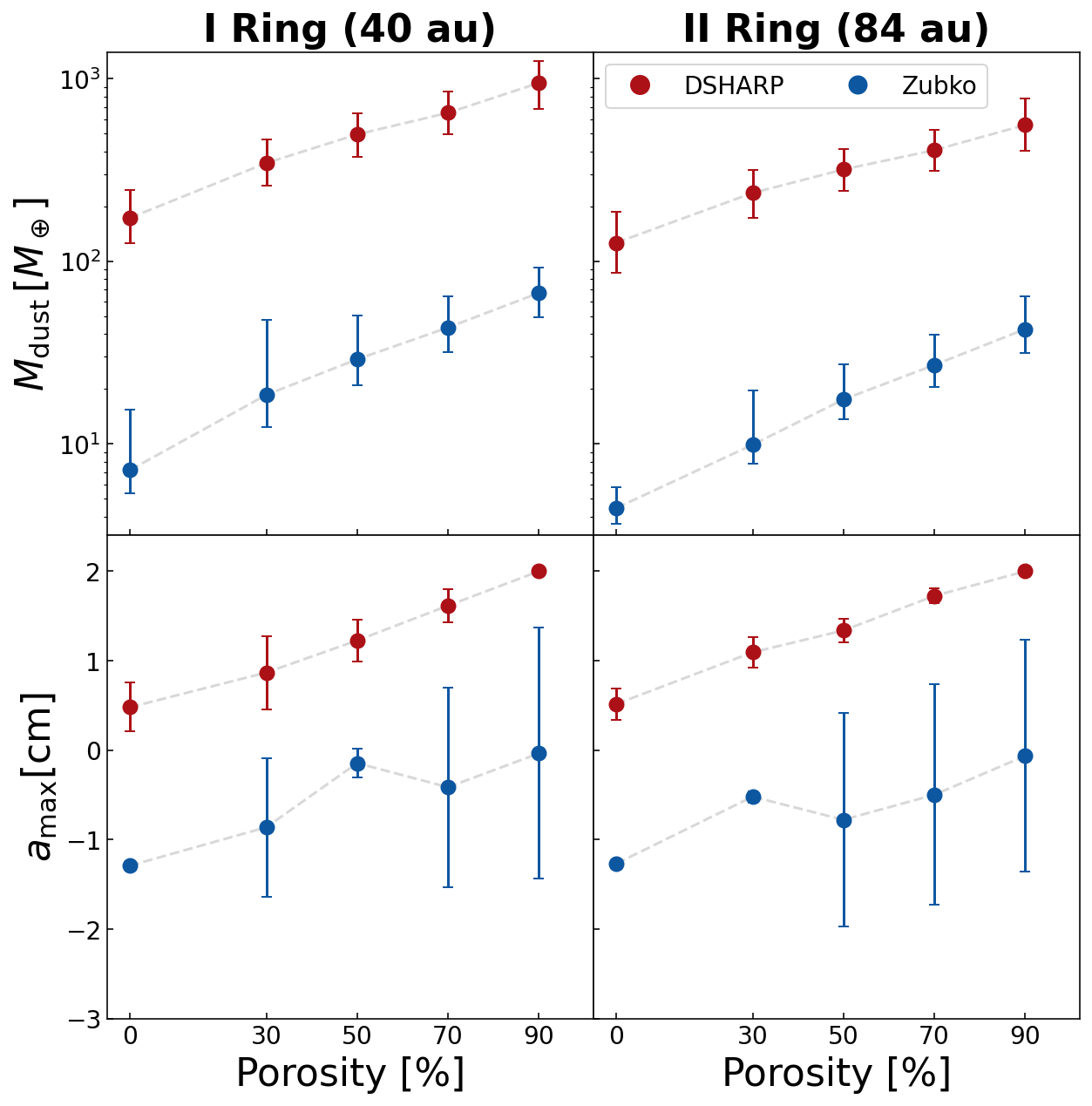}

  \caption{Dust mass (first row) and averaged grain size (second row) measured in B40 (left) and B84 (right) from SED modeling of GM Aur (Sec. \ref{sec:multiwave}) as a function of porosity. In blue, we show the results obtained assuming a dust mixture with "Zubko"; in red, the ones obtained with "DSHARP" carbons. \label{fig:sumporosity}}
\end{figure}

To facilitate visualization, we report in Fig. \ref{fig:sumporosity} the dust mass and averaged grain size measured in B40 and B84 from the "double-resolution" SED modeling of GM Aur as a function of porosity. Given the spatial resolution ($\sim$11 au), we averaged the results within the two radial intervals where the signal-to-noise ratio exceeds 5 at all wavelengths: $\sim$28--57 au and 78--96 au (Fig. \ref{fig:intensity}). In blue, we show the results obtained assuming a dust mixture with "Zubko"; in red, the ones obtained with "DSHARP" carbons.

\section{Preferred dust composition in lower-resolution modeling}
\label{app:preferred_low}
 
\begin{figure}
  \centering
  \includegraphics[width=0.48\textwidth]{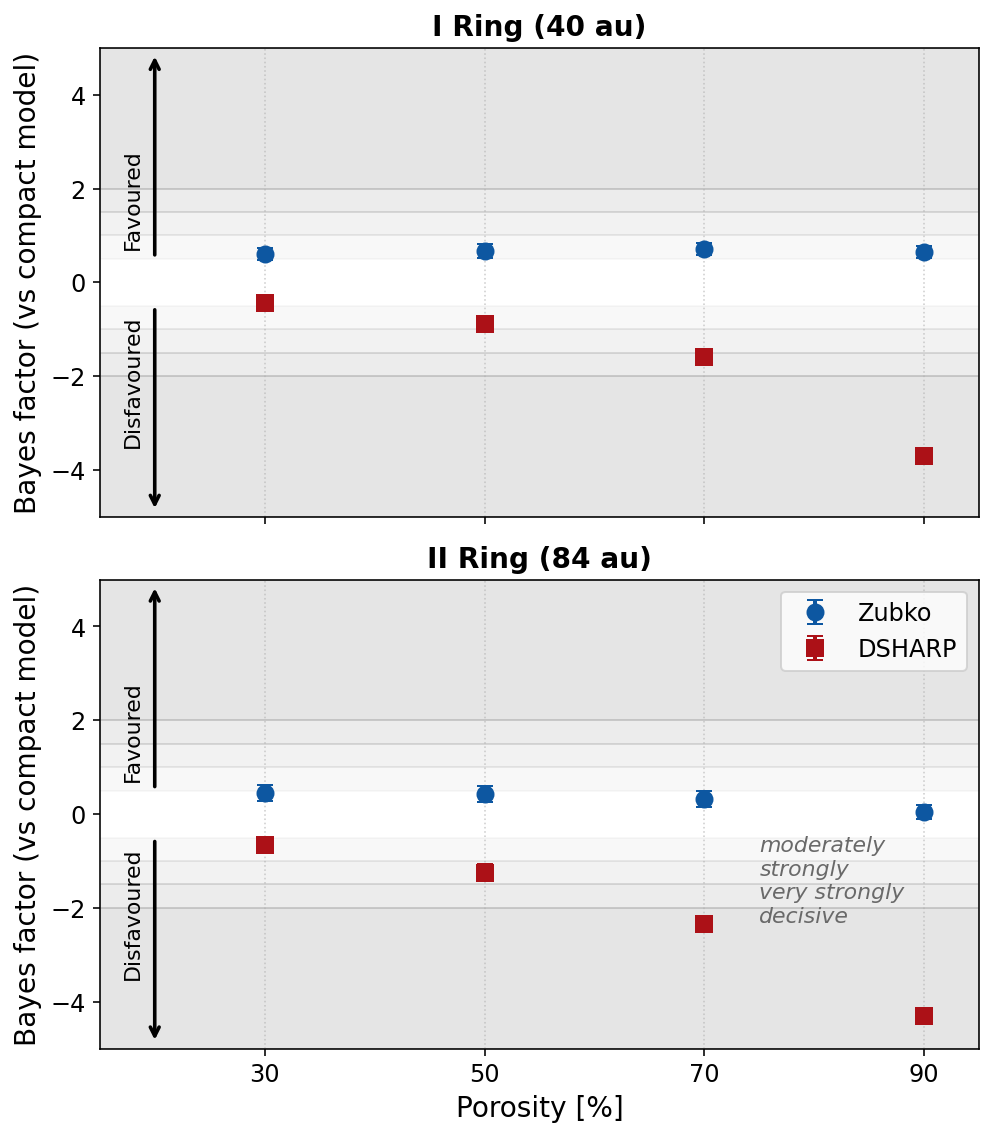}
  \caption{Average Bayes factor in the first (top) and second (bottom) ring of GM Aur measured from the "lower-resolution" SED modeling. We compare dust mixture models with porosity of 30\%, 50\%, 70\%, and 90\% to the compact model (0\%) for dust mixtures with "Zubko" (blue) or "DSHARP" (red) carbons. \label{fig:evidence_low}}

\end{figure}

Figure~\ref{fig:evidence_low} shows the ring-averaged Bayes factors, relative to the compact case, for dust mixtures with 30\%, 50\%, 70\%, and 90\% porosity, for both the "Zubko" and "DSHARP" compositions, as inferred from the "lower-resolution" SED modeling. As in the "double-resolution" analysis, both rings show a preference for the same dust compositions. The preference is more pronounced in the second ring, which is more optically thin and therefore provides a more direct probe of the dust composition.

\begin{figure}
  \centering
  \includegraphics[width=0.48\textwidth]{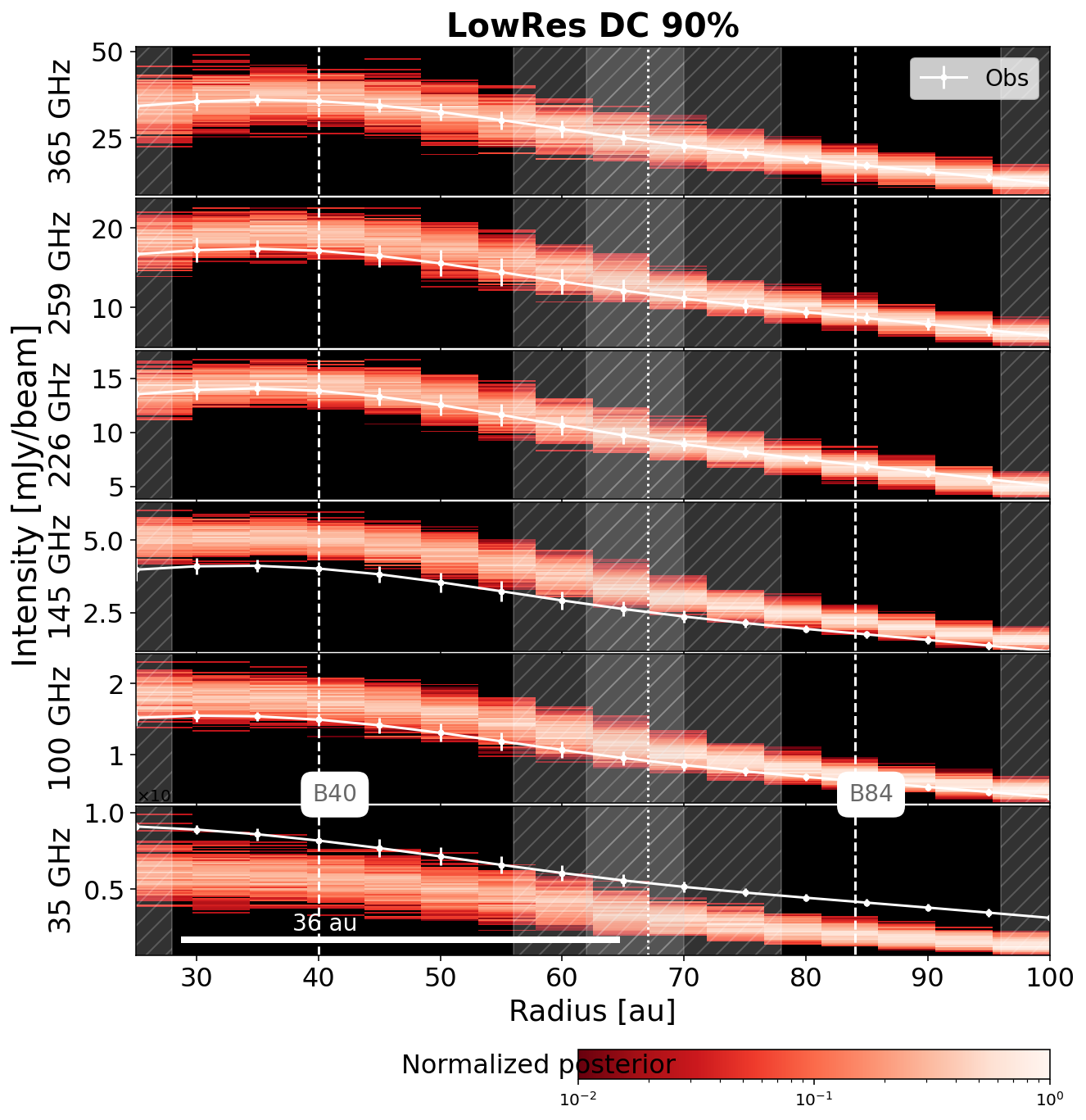}
  \caption{Probability distributions of the multi-wavelength intensity profiles of GM Aur predicted from the dust properties inferred from the "lower-resolution" SED analysis, adopting a "DSHARP" dust mixture with 90\% porosity. The white lines show the observed intensity profiles. Annotations are as in Fig. \ref{fig:intensity}. \label{fig:intensity_low_D90}}

\end{figure}

While we find no strong evidence for or against different porosity levels for the "Zubko" mixture, the "DSHARP" mixture shows a clear trend: porosity levels $\gtrsim30\%$ are increasingly disfavored, with moderate, strong, and decisive evidence against 30\%, 50\%, and 70--90\% porosity, respectively. Highly porous "DSHARP" grains fail to reproduce the observed emission of GM Aur. This is illustrated in Fig.~\ref{fig:intensity_low_D90}, where we compare the multi-wavelength intensity profiles predicted from the dust properties inferred assuming 90\% "DSHARP" grains with the observations.

\section{"Zubko" 90\% vs. "DSHARP" 0\%}
\label{app:predicted_intensity}
\begin{figure}
  \centering
  \includegraphics[width=0.48\textwidth]{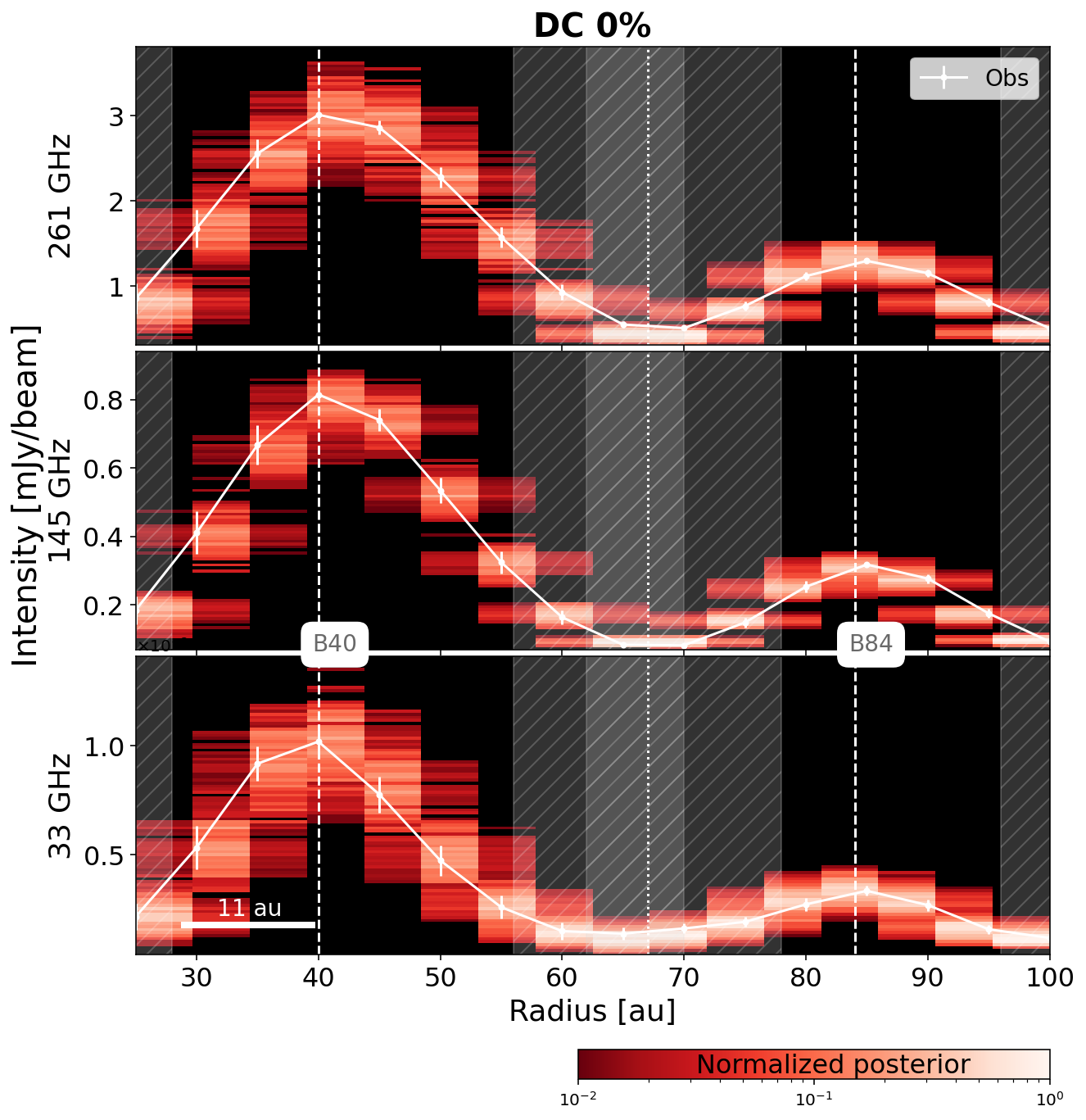}
\includegraphics[width=0.48\textwidth]{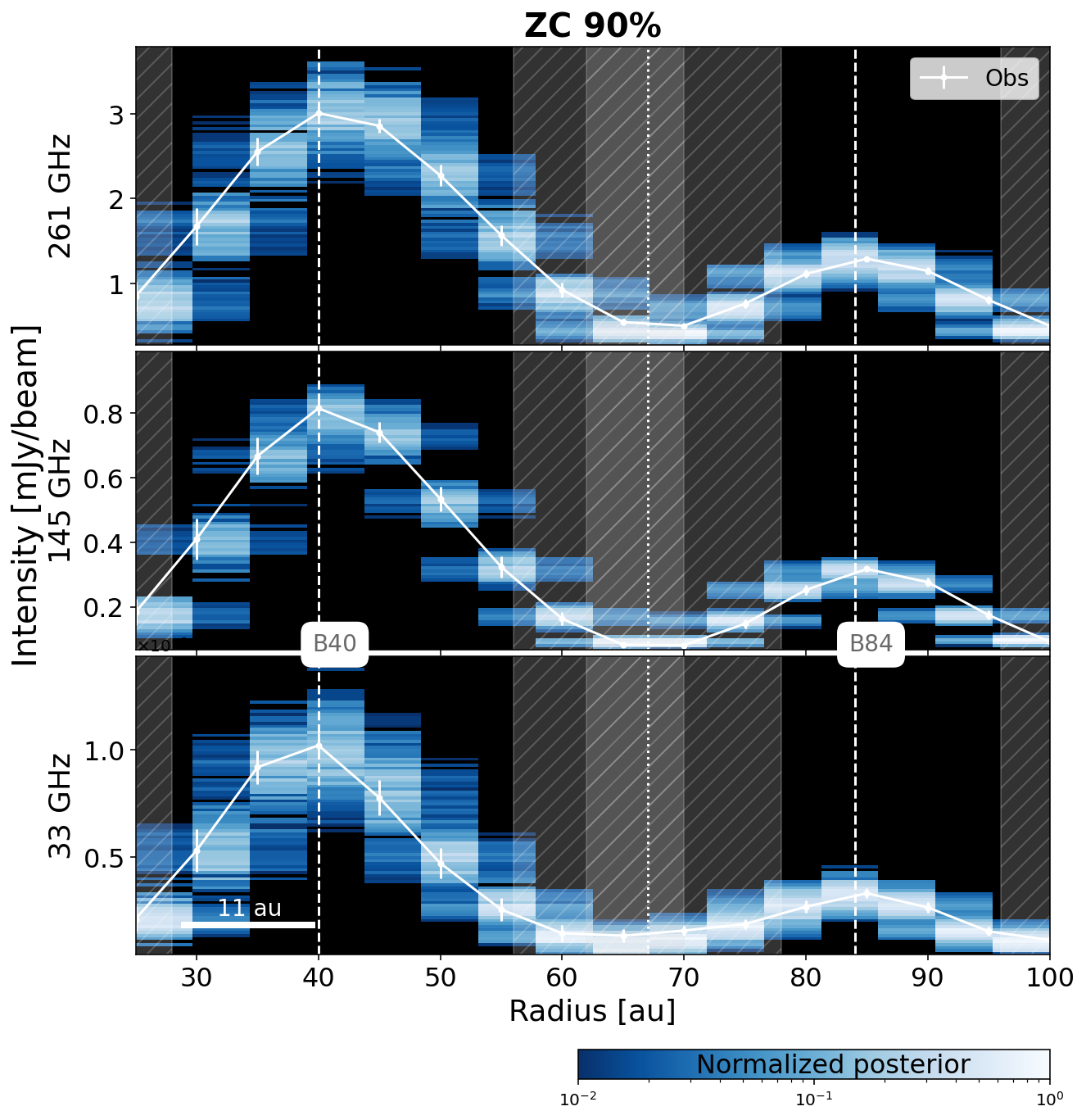}
  \caption{Probability distributions of the multi-wavelength intensity profiles of GM Aur predicted from the dust properties inferred from the "double-resolution" SED analysis, adopting a compact "DSHARP" (top) or 90\% porous "Zubko" dust mixture. The white lines show the observed intensity profiles. Annotations are as in Fig. \ref{fig:intensity}.  \label{fig:intensity_high}}

\end{figure}

Fig. \ref{fig:intensity_high} shows the probability distributions of the high-resolution intensity profiles of GM Aur at 1.1, 2.1, and 9.1 mm predicted from the dust properties inferred from the "double-resolution" SED analysis, adopting a "DSHARP" dust mixture with 0\% porosity or a "Zubko" mixture with 90\% porosity.

\begin{figure}
  \centering
  \includegraphics[width=0.46\textwidth]{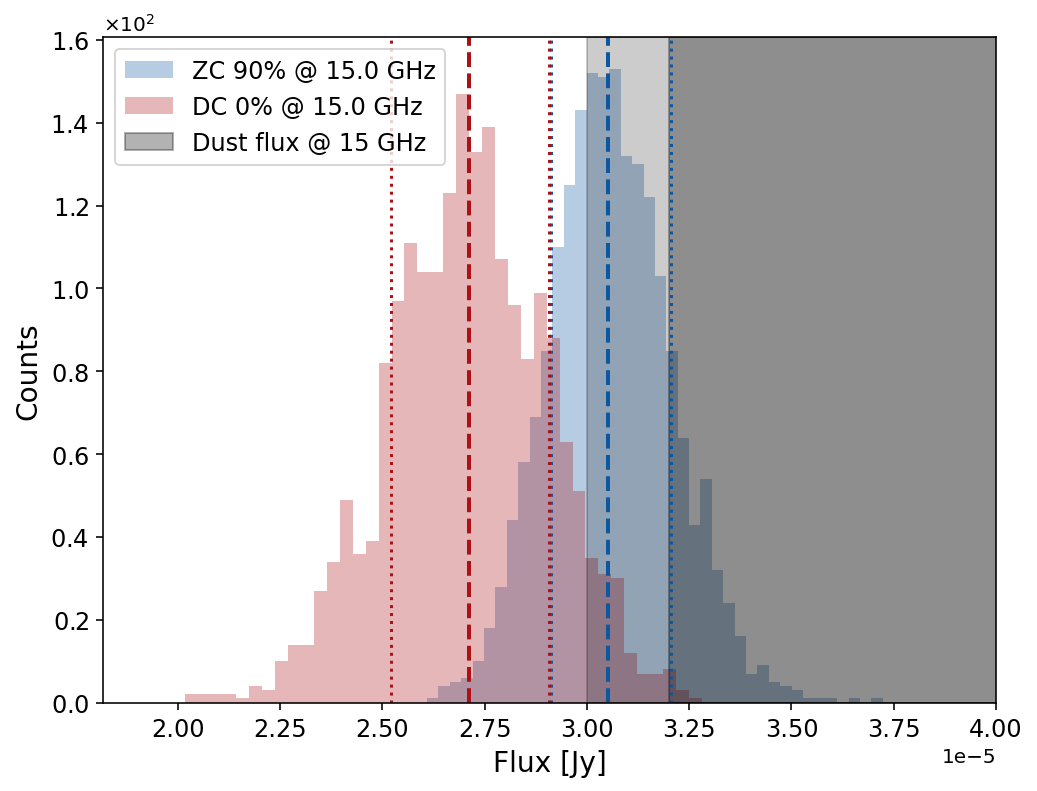}
  \caption{Predicted dust flux at $15$~GHz ($2$~cm) based on our multi-wavelength modeling for $90\%$ porous "Zubko" grains (blue) and compact "DSHARP" grains (red). These predictions are compared with the $15$~GHz dust flux derived from GM Aur's SED modeling by \citet{Painter}. Specifically, we show the 1 sigma (dark grey) and 2 sigma (light grey) confidence intervals from their dust flux posteriors.\label{fig:flux}}
\end{figure}

Fig. \ref{fig:flux} shows the predicted dust flux at $15$~GHz ($2$~cm) based on our multi-wavelength modeling for $90\%$ porous "Zubko" grains and compact "DSHARP" grains. These predictions are compared to the $15$~GHz dust flux derived from GM Aur's SED modeling by \citet{Painter}. Specifically, we adopt the 1-sigma and 2-sigma confidence intervals from their dust flux posteriors (see their Fig. 13).

\section{Representative Corner plots of the posterior
distributions}
\label{app:corner}
\begin{figure*}
  \centering
  \includegraphics[width=0.46\textwidth]{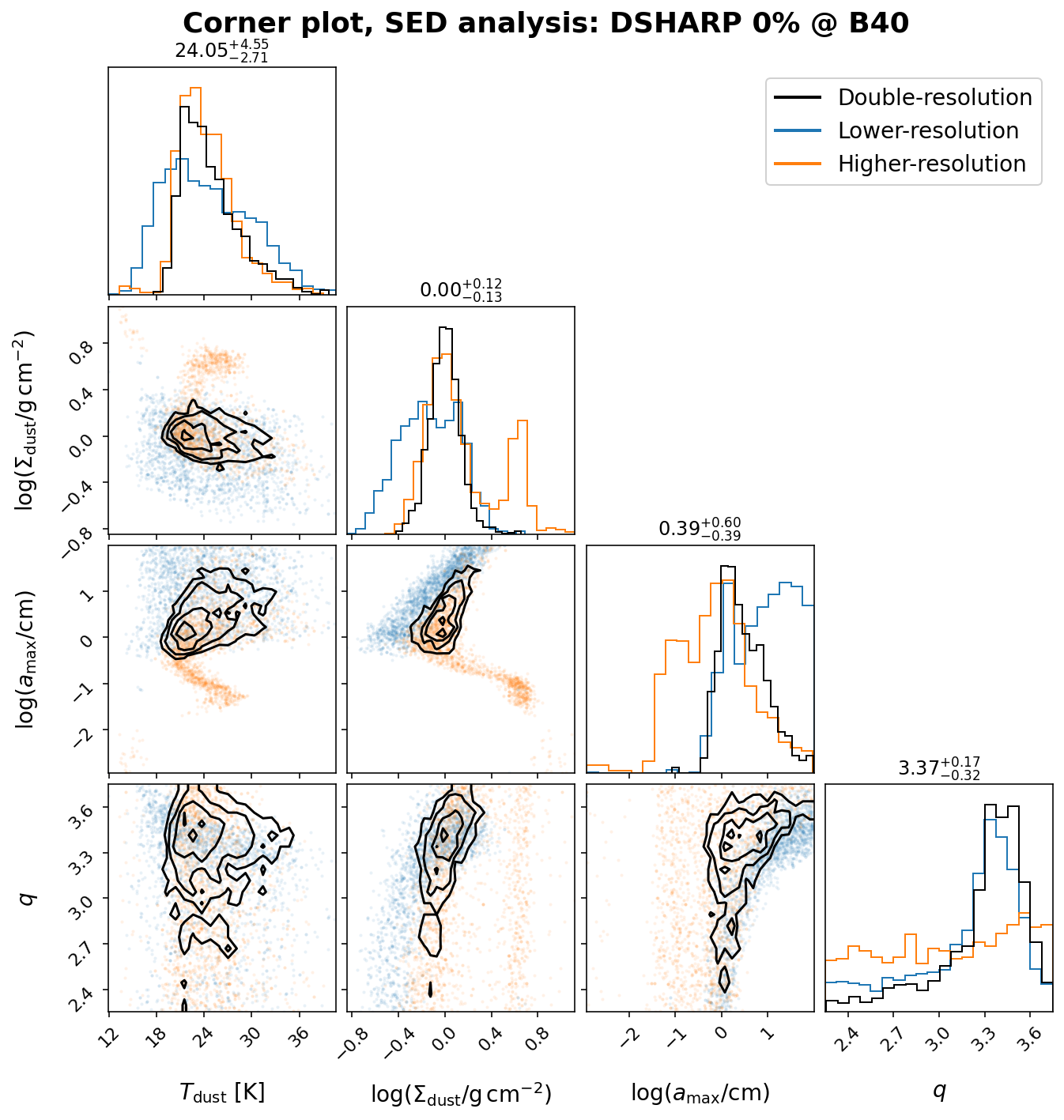}
  \includegraphics[width=0.46\textwidth]{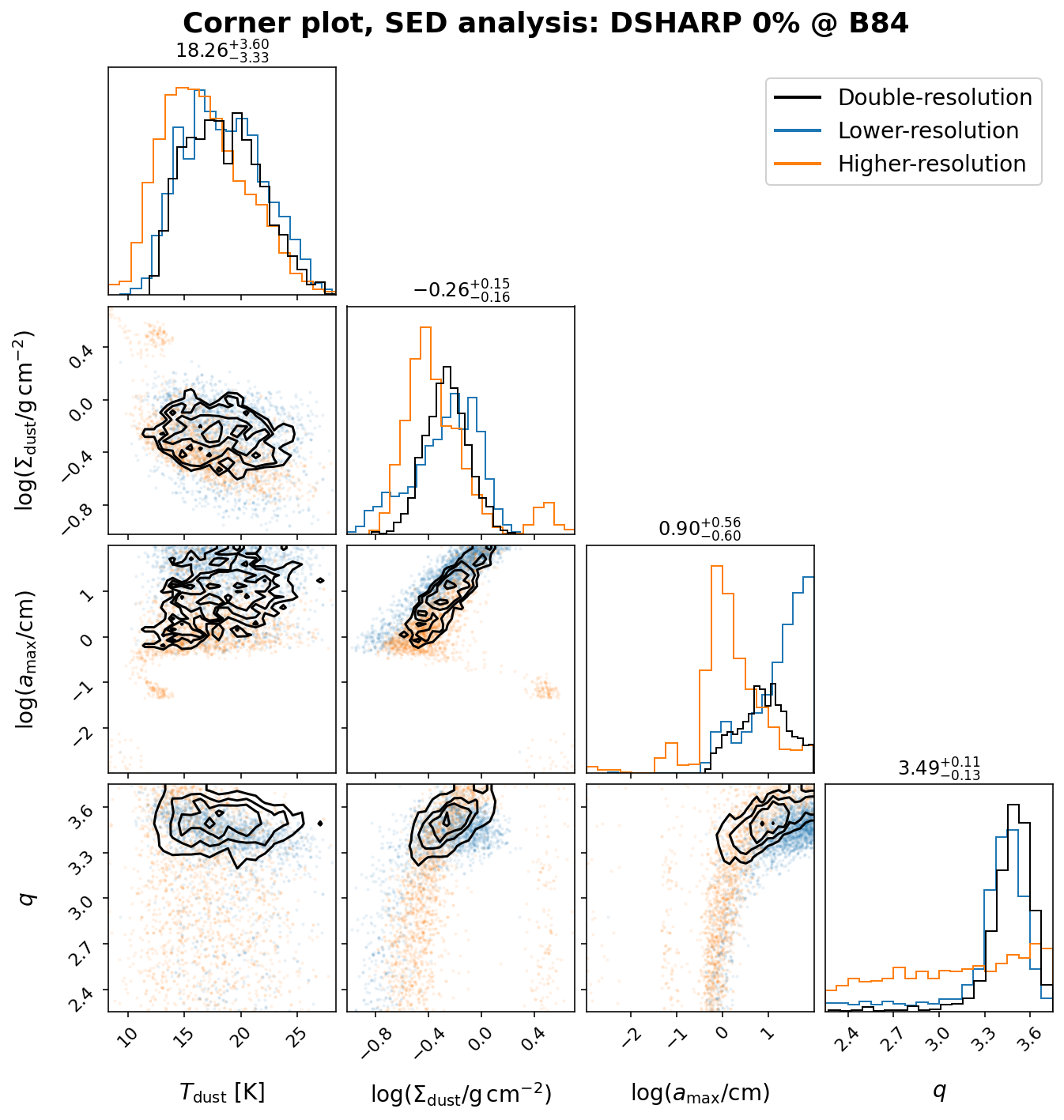}
  \includegraphics[width=0.46\textwidth]{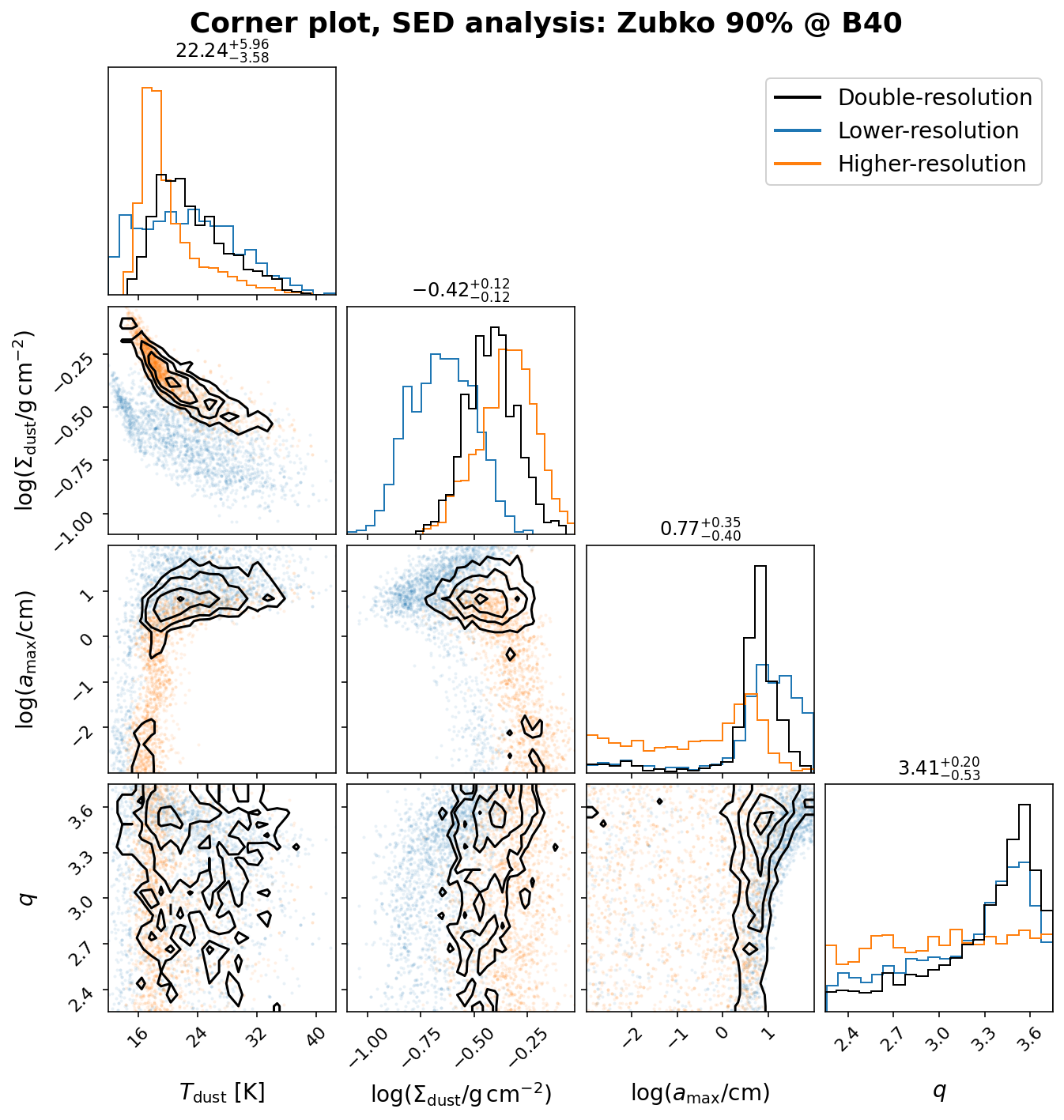}
  \includegraphics[width=0.46\textwidth]{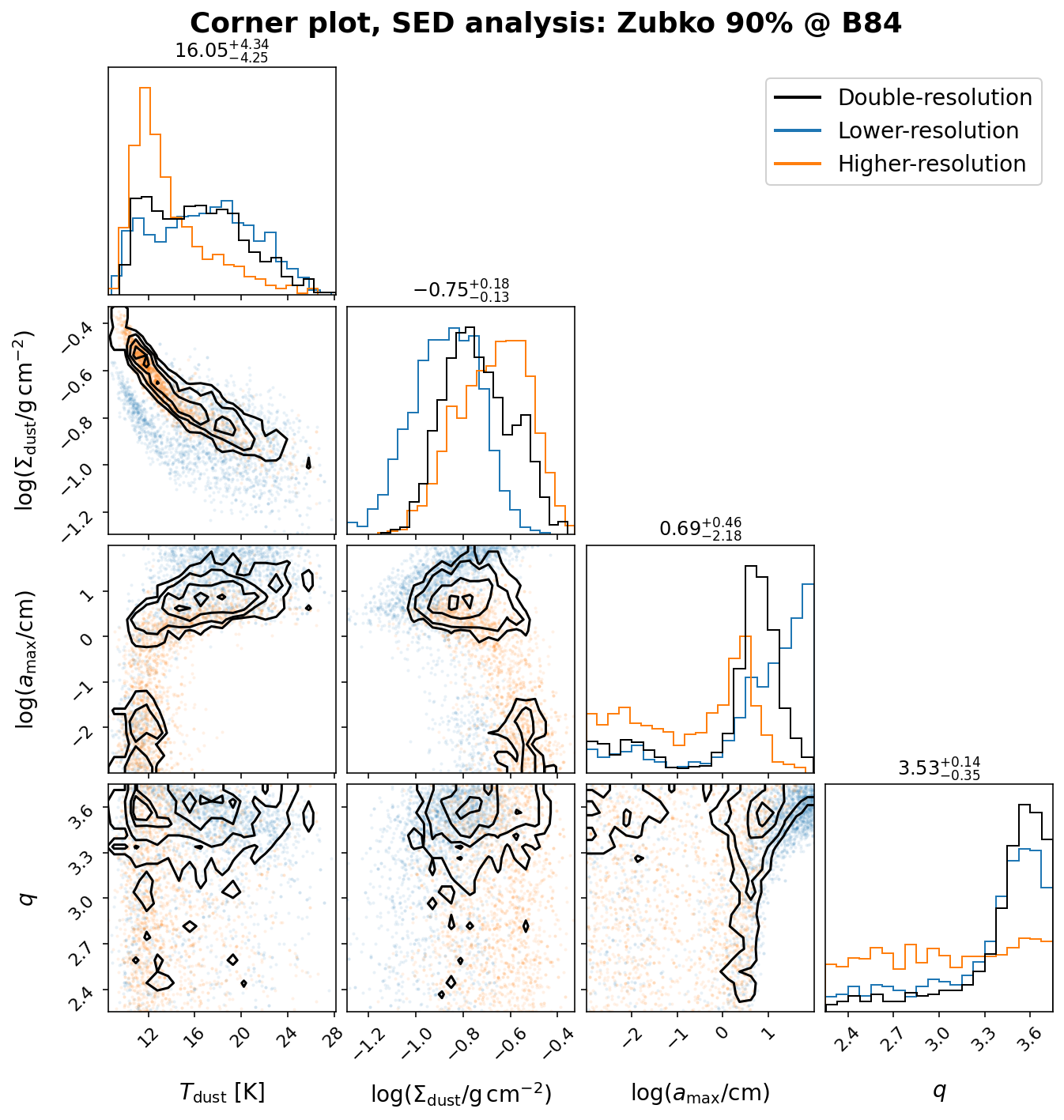}
  \caption{Corner plots showing the posterior distributions of dust temperature $T_\mathrm{dust}$, surface density $\Sigma_\mathrm{dust}$, maximum grain size $a_\mathrm{max}$, and slope of the particle size distribution $q$ in the 40 au (left) and 84 au (right) ring of GM Aur. The top (bottom) row shows the results assuming a compact "DSHARP" (90\% porous "Zubko") dust mixture. Each corner plots show the posterior distribution derived from modeling the lower-resolution dataset (blue), the higher-resolution observations alone (orange), and the higher-resolution observations through the "double-resolution" technique (i.e., informing the modeling from the lower-resolution results, black). The median values and 68\% confidence intervals measured from the "double-resolution" modeling for each parameter are reported.}
  \label{fig:corner}
\end{figure*}

In Fig. \ref{fig:corner} we report the corner plots showing the posterior distributions of dust temperature, surface density, maximum grain size, and slope of the particle size distribution measured in the 40 au and 84 au ring of GM Aur assuming either a compact "DSHARP" or 90\% porous "Zubko" dust mixture. Each plot shows the posterior distributions measured from modeling the lower-resolution dataset, the higher-resolution observations alone, and the higher-resolution observations using the "double-resolution" technique (i.e., informing the modeling from the lower-resolution results).

As discussed in Sec. \ref{ssec:results_high_res} and Appendices \ref{app:high-res} and \ref{app:low_res}, , modeling the higher-resolution observations alone yields bimodal posterior distributions for $\Sigma_\mathrm{dust}$ and $a_\mathrm{max}$. The separation between the two solution branches is more pronounced for compact "DSHARP" grains than for 90\% porous "Zubko" grains, as the higher porosity reduces the dependence of the optical properties on grain size (Fig. \ref{fig:opacities}). Incorporating the lower-resolution results through the "double-resolution" technique selects the larger-grain solution branch for both dust compositions.

For a given dust mixture, the 40 au and 84 au rings exhibit similar parameter correlations. These correlations, however, differ depending on the assumed dust composition. In particular, highly porous "Zubko" grains yield optically thicker emission than compact "DSHARP" grains (Fig. \ref{fig:opticaldepth}), resulting in an anticorrelation between $T_\mathrm{dust}$ and $\Sigma_\mathrm{dust}$ that is absent for the "DSHARP" mixture.

\end{appendix}
\end{document}